\documentclass[a4paper,11pt]{article}
\ifdefined\XeTeXversion\else\pdfoutput=1\fi
\usepackage{jheppub}
\usepackage[T1]{fontenc}
\usepackage{lmodern}
\usepackage{microtype}
\usepackage{mathtools,bm,mathrsfs}
\usepackage{booktabs,array,enumitem,float,xcolor}
\usepackage{listings}
\numberwithin{equation}{section}
\newcommand{\dd}{\mathrm{d}}
\newcommand{\ii}{\mathrm{i}}
\newcommand{\Rea}{\operatorname{Re}}
\newcommand{\Ima}{\operatorname{Im}}
\newcommand{\Sch}{\operatorname{Sch}}
\newcommand{\sgn}{\operatorname{sgn}}
\newcommand{\arsinh}{\operatorname{arsinh}}
\newcommand{\PSL}{\mathrm{PSL}}
\newcommand{\CP}{\mathbb{CP}^1}
\newcommand{\cC}{\mathcal{C}}
\newcommand{\cN}{\mathcal{N}}
\newcommand{\detp}{{\det}'}

\title{Complex Saddles, Gauge Orbits, and Semiclassical Phases in Schwarzian Theory}

\author[a,b]{Alireza Behtash,}
\affiliation[a]{Stacks, 6841 Middleboro Dr, Raleigh, North Carolina 27612, USA}
\affiliation[b]{Department of Physics, North Carolina State University, Raleigh, NC 27695, USA}
\emailAdd{ali@stacksai.com}

\abstract{
We investigate complex saddles, fluctuation determinants,
and semiclassical phases of the Schwarzian path integral.
The singular Liouville configuration $\sigma_G=\log(\ii\sec\tau)$ is identified as a representative of the complexified M\"obius orbit of
the thermal saddle, regular in projective coordinates but singular in the Liouville parametrization. Imposing the winding constraint, we derive the exact
reduced fluctuation determinant $\detp_\zeta(g^2H_a)=4\pi^2/(1+c_a)^2$ along the family $f_a=a\tan(\tau/2)$, where $c_a=(a+a^{-1})/2$ and $\Rea a>0$. Its dependence on $a$ is canceled by the collective-coordinate and winding-constraint Jacobians, rendering the complete one-loop prefactor invariant under analytic continuation. We prove that each fixed pair of nonzero eigenvalues of the constrained Hessian converges to the corresponding
P\"oschl--Teller level $k^2/g^2$, $k\geq2$, as $a\to\ii$, with a nonvanishing linear correction in $c_a$ only for even $k$. Using the lower bound on the Schwarzian action, saturated by the thermal saddle, and explicit holomorphic gauge slices, we determine the intersection pairings of Lefschetz thimbles, assuming local gradient-flow existence. The thermal orbit has total intersection
number one, while higher-cover critical orbits have vanishing intersection numbers. Subject to completeness of the smooth thimble decomposition, the canonical integration cycle is homologous to the thermal thimble.
In gauge slices where the singular Liouville saddle represents the thermal orbit on the transported integration cycle, it contributes with intersection
number one and the same positive semiclassical weight as the thermal saddle without introducing an independent saddle sector or phase.
}

\begin{document}
\maketitle
\flushbottom

\section{Introduction}\label{sec:intro}

The Schwarzian theory constitutes a quantum mechanical system where the fundamental variable is a diffeomorphism of the thermal circle, defined modulo $\PSL(2,\mathbb R)$, and the action is the integrated Schwarzian derivative. This theory characterizes the low-energy behavior of quantum systems exhibiting approximate reparametrization symmetry that undergoes both explicit and spontaneous breaking. The most prominent example is the Sachdev--Ye--Kitaev (SYK) model which describes a system of $N$ Majorana fermions featuring random $q$-body interactions \cite{SachdevYe,Kitaev,MaldacenaStanford}. Under large-$N$ and low-temperature conditions, this model generates a reparametrization symmetry broken spontaneously by the conformal two-point function and explicitly by the dominant irrelevant operator. The resulting soft mode corresponds to a thermal circle diffeomorphism governed by the Schwarzian action \cite{Kitaev,MaldacenaStanford,KitaevSuh}. This same action describes boundary dynamics in Jackiw--Teitelboim (JT) gravity within nearly AdS$_2$ spacetimes \cite{Teitelboim,Jackiw,AlmheiriPolchinski,Jensen,MSY,EMV} and, through JT gravity, dictates the low-temperature thermodynamics of near-extremal black holes in higher dimensions \cite{IliesiuTuriaci}. This gravitational correspondence defines ``Schwarzian quantum gravity,'' as reviewed in Refs.~\cite{Sarosi,Rosenhaus,Trunin,MertensTuriaciReview}.

Furthermore, the Schwarzian theory represents a rare instance of an interacting path integral being exactly-solvable. The configuration space is the coset $\mathrm{Diff}(S^1)/\PSL(2,\mathbb R)$, representing a Virasoro group coadjoint orbit \cite{WittenCoadjoint,AlekseevShatashvili}. Stanford and Witten demonstrated that the natural measure of the orbit is symplectic, the action plays the role of the Hamiltonian for circle rotations, and the Duistermaat--Heckman theorem \cite{DuistermaatHeckman,AtiyahBott} renders the path integral one-loop exact around the thermal saddle, that is, the unique fixed point of rotation \cite{StanfordWitten}. Identical results emerge from Liouville quantum mechanics \cite{BAK,BAK2}, the conformal bootstrap of two-dimensional Liouville theory's Schwarzian limit \cite{MTV,Mertens}, functional-integral methods \cite{BelokurovShavgulidze}, canonical JT gravity quantization \cite{KitaevSuh2,Yang,IPVW}, and its BF formulation \cite{ValachYoumans}. Utilizing the dimensionless coupling $1/g^2=2\pi C/\beta$, the partition function is expressed as
\begin{equation}
Z(g)=\cN\,g^{-3}\,e^{\pi/g^2}=\int_0^\infty\dd E\,\rho(E)\,e^{-\beta E},\qquad \rho(E)\propto\sinh\!\big(2\pi\sqrt{2CE}\big).\label{eq:Zexact}
\end{equation}
The positivity of the density of states ensures a real, positive $Z$, consistent with the trace of $e^{-\beta H}$. In JT gravity, this density represents the leading term in a genus expansion of the double-scaled matrix integral \cite{SSS}.

In the context of semiclassical path integral approximations, complex-valued saddle points frequently emerge as necessary contributors alongside real configurations. The fundamental integration cycle is representable as a summation of Lefschetz thimbles, or in more common words, steepest-descent manifolds associated with the critical points of a holomorphically extended action. The relevance of a complex saddle is determined by whether its corresponding thimble possesses a non-vanishing coefficient or intersection number \cite{Pham,WittenCS,WittenNewLook,HMW}. This formal structure underpins diverse areas of theoretical physics, including resurgent analysis in both quantum mechanics and field theory \cite{DunneUnsal,CDU,ABS}, the study of exact complex solutions to holomorphic equations of motion \cite{BDSSU,BDSSUlong,HTA,TanizakiKoike}, the mitigation of numerical sign problems \cite{Cristoforetti,Alexandru}, and the utilization of complex metrics within quantum gravity \cite{GibbonsHawking,FLT,KontsevichSegal,WittenMetrics}. Notably, in quantum systems characterized by harmonic minima, complex or singular trajectories can introduce actions containing hidden topological angles, resulting in destructive interference between distinct saddles \cite{HTA,BDSSU,BDSSUlong}.

Exactly solvable models provide a rigorous testing ground for these methodologies, as any valid complex saddle must be consistent with established solutions. In Schwarzian theory, a potential complex saddle is identified in the Liouville variable $\sigma=\log\phi'$ \cite{BAK}. In this representation, the action is equivalent to Liouville quantum mechanics, the measure is flat, and the diffeomorphism winding number is maintained via a Lagrange multiplier. If this constraint is disregarded, the resulting Liouville equation, $\sigma''+e^{2\sigma}=0$, admits only complex periodic solutions due to the `wrong sign'. The primary solution, $\sigma_G=\log(\ii\sec\tau)$, yields an action of $-\pi/g^2$ (identical to the thermal saddle); we refer to it as the singular Liouville saddle.\footnote{It may be contended that this represents a ``bion'' configuration \cite{BDSSUlong}, given that the complexified Liouville potential generates both barriers and wells. The singular periodic solution might then be classified as a valid instanton-anti-instanton solution. Nevertheless, the term bion is specifically maintained for instances in which the real potential similarly exhibits these phenomena.
}

The term $e^{\sigma_G}$ exhibits poles on the thermal circle, leading to logarithmic singularities in $\sigma_G$ that render its winding number sensitive to contour definitions. For instance, a uniform shift in the contour causes the winding to vanish. In the absence of constraints, the fluctuation operator around $\sigma_G$ is a singular P\"oschl--Teller operator with zero modes of divergent norm. As a result, treating $\sigma_G$ as an isolated saddle calls for regularized normalizations that produce negative finite parts. These can create a complex phase in the partition function if individual square roots are assigned in isolation. A net phase requires a contour and branch prescription. We develop this unconstrained framework in Section~\ref{sec:phases} as a diagnostic tool to pinpoint the origin of such phases. Our larger goal remains to calculate the contribution of this configuration to Eq.~\eqref{eq:Zexact} while strictly enforcing the winding constraint.

The singular Liouville saddle is situated on the complexified gauge orbit of the thermal saddle. Its uniformizing variable, $f_\ii=\ii\tan(\tau/2)$, is generated by applying a M\"obius transformation $f\mapsto\ii f$ (an element of the complexified gauge group $\PSL(2,\mathbb C)$) to the thermal loop $f_{\rm th}=\tan(\tau/2)$. While $f_\ii$ remains regular in projective coordinates and maps to the thermal loop in a projective three-point slice, the Liouville variable $\sigma_G$ becomes singular because $f_\ii$ traverses $f=\pm\ii$, where $\sigma=\log\phi'$ ceases to be defined. Thus, $\sigma_G$ lies outside the space of smooth periodic Liouville fields.

We formalize this relationship using the family of loops (or maps) $f_a=a\tan(\tau/2)$, where $a=e^{\ii\theta}$ interpolates between the thermal configuration ($\theta=0$) and the singular Liouville saddle ($\theta=\pi/2$). For $\Rea a>0$, every member constitutes a stationary point on the $2\pi$-winding constraint surface with an action of $-\pi/g^2$. The Lagrange multiplier associated with the winding constraint, given by $-\cos\theta/g^2$, vanishes at the $\theta=\pi/2$ endpoint. This explains why the unconstrained Liouville equation selects the singular Liouville saddle at that specific point. At $\theta=\pi/2$, the poles of $\phi_a'$ intersect the real axis, the relation $\phi=2\arctan f$ becomes invalid, and the winding number undergoes a discontinuous jump from $+2\pi$ to $-2\pi$. A uniform contour shift assigns a zero winding number to the singular Liouville saddle, reflecting a specific contour choice for a singular integral rather than an average over winding sectors.

The fluctuations $\delta\sigma$ tangent to the constraint manifold can be expressed as $\mathcal D_a\varepsilon=\varepsilon'+\sigma_a'\varepsilon$. Along $f_a$, the quadratic action remains constant at $\int\dd\tau\,(\varepsilon''^2-\varepsilon'^2)/2g^2$, matching the action of the thermal saddle. This factorization demonstrates that the constrained Hessian maintains exactly two zero modes for all cases where $\Rea a>0$.

Our primary goal is to compute the exact continuum determinant of the
constrained Hessian along a one-complex-parameter
family of stationary points on the complexified
M\"obius orbit of the thermal saddle, given by
\begin{equation}
\detp_\zeta\big(g^2H_a\big)=\frac{4\pi^2}{(1+c_a)^2},\qquad \zeta_{H_a}(0)=-3,\qquad c_a=\frac{a+a^{-1}}2,\qquad \Rea a>0.\label{eq:mainresult}
\end{equation}
Derived for real $a>0$ via a Schur-complement identity and zero mode monodromy, this expression is extended to $\Rea a>0$ through a relative Fredholm determinant on a constant operator domain (Section~\ref{sec:det}). The $a$-dependence in Eq.~\eqref{eq:mainresult} is canceled by the zero mode Jacobian and the winding-constraint norm, ensuring the normalized Faddeev--Popov prefactor $Q(a)=2/(\pi g^6)$ remains a positive constant across the family. It is essential to distinguish between three concepts, namely the exact partition function \eqref{eq:Zexact} known from localization \cite{StanfordWitten}, the orbit-specific one-loop prefactor described by Eq.~\eqref{eq:mainresult} together with the constancy of $Q(a)$, and the self-adjoint P\"oschl--Teller operator at $a=\ii$, which operates on a distinct domain. As $\theta\to\pi/2$, the ratio $\detp H_a/\detp H_1$ approaches $4$, matching the ratio between the zeta-regularized P\"oschl--Teller and thermal determinants. Furthermore, a Fourier argument shows that each fixed eigenvalue pair converges to the corresponding P\"oschl--Teller value, even levels linearly in $c_a$ and odd levels with a vanishing linear term (Section~\ref{sec:fixedlevel}). 

The final section addresses the intersection number of the singular Liouville saddle. According to Picard--Lefschetz theory, a critical point $\rho$ located off the integration cycle has a zero intersection number if its height $h(\rho) = -\Rea S$ is at least equal to the maximum height on the cycle. Schwarzian theory satisfies this, because real field actions are bounded below by the thermal value, yielding $\sup h=\pi/g^2$ on the real cycle, while all complex critical points have $h\ge\pi/g^2$. We distinguish two claims. Section~\ref{sec:intnumbers} establishes the coefficients for all smooth internal critical points within explicit holomorphic gauge slices. In a four-component slice, $\sigma_G$ is a Gribov copy\footnote{Gribov copies are distinct gauge-equivalent configurations that satisfy the same gauge-fixing
condition. Geometrically, they arise when a gauge orbit intersects a gauge slice more than once. In the present context, this ambiguity occurs
for the complexified M\"obius group $\PSL(2,\mathbb C)$, although the canonical real integration cycle intersects each real gauge
orbit exactly once.} with a coefficient of zero, as its component is isolated from the real cycle. Conversely, in the image of the slice under $f\mapsto\ii f$, $\sigma_G$ is the orbit representative with a coefficient of one. A separate completeness assumption posits that these thimbles fully span the gauge-fixed integration cycle. This assumption accounts for boundary cycles and asymptotic behavior. Only under this condition is the cycle homologous to a single thimble. Thus, while a configuration with singular Liouville coordinates can represent the thermal orbit, it does not constitute a distinct new sector.

Furthermore, we expound the points at which the unconstrained $\sigma_G$ analysis diverges from the constrained approach. Neglecting the (Lagrange) multiplier eliminates a gauge zero mode. At the singular Liouville saddle, both the constraint norm and a single zero mode norm go to zero, though their ratio remains non-vanishing. The $g^{-3}$ scaling observed in Eq.~\eqref{eq:Zexact} is determined by the value $\zeta(0)=-3$. A phase shift of $e^{\pm\ii\pi\zeta(0)/2}$ would require a further rotation of either the coupling or the operator, which cannot be achieved by the analytic continuation along the orbit. Our conclusions regarding the semiclassical phase
apply to the thermal saddle and its complexified M\"obius orbit in the standard Schwarzian theory. Alternative mechanisms or systems, including the inverse Laplace transform applied to $\rho(E)$ or fermionic Schwarzian theories within JT supergravity and SYK systems \cite{CaminitiHerderschee,StanfordWittenRMT,TuriaciWitten,YouLudwigXu,FidkowskiKitaev1,FidkowskiKitaev2}, might exhibit distinct anomalies or phases.

The most familiar calculation in the literature is found in Appendix~C of~ \cite{BAK2}, where Gaussian perturbations around the finite-temperature Liouville saddle on a $\pi$-length interval are regularized by an operator approaching $-\partial_\tau^2+2\sec^2\tau$. Our methodology diverges by maintaining the periodic winding constraint and tracking the complete complex M\"obius manifold. Throughout this work, we restrict ourselves to the
winding-one sector of Schwarzian theory. Higher-winding
sectors arise naturally in the BF formulation on a
punctured disk, where they correspond to exceptional
Virasoro coadjoint orbits \cite{ValachYoumans}.

The paper is organized as follows. The Liouville variable and the associated winding constraint are presented in Section~\ref{sec:liouville}. The family of stationary points is derived in Section~\ref{sec:orbit}, followed by an investigation of the fluctuation operator and the fixed-level endpoint limit in Section~\ref{sec:fluct}. Section~\ref{sec:oneloop} evaluates the prefactor and determinant, whereas Section~\ref{sec:PL} addresses the thimble decomposition. The significance of $\zeta(0)$ and the unconstrained analysis are examined in Section~\ref{sec:phases}, with concluding remarks in Section~\ref{sec:disc}. Appendix~\ref{app:numerics} details the numerical techniques and benchmark data.

\section{The Schwarzian theory in the Liouville variable}\label{sec:liouville}

\subsection{Action and measure}

Let $u$ represent an Euclidean temporal coordinate on the interval $[0,\beta)$, and let $\tilde\phi(u)$ be a bosonic field that corresponds to an orientation-preserving diffeomorphism of the thermal circle, subject to the periodicity $\tilde\phi(u+\beta)=\tilde\phi(u)+\beta$. Following \cite{MaldacenaStanford,MSY}, the Schwarzian action with coupling $C$ is defined by
\begin{equation}
S=-C\int_0^\beta\dd u\,\Sch\!\Big(\tan\frac{\pi\tilde\phi}{\beta},u\Big),\qquad \Sch(F,u)=\frac{F'''}{F'}-\frac32\Big(\frac{F''}{F'}\Big)^2.\label{eq:Sch_u}
\end{equation}
Rescaling to an angular coordinate $\tau=2\pi u/\beta$ and a corresponding field $\phi=2\pi\tilde\phi/\beta$ leads to a nice simplification. Given that the Schwarzian derivative transforms under linear coordinate shifts as $\Sch(F,u)=(\dd\tau/\dd u)^2\,\Sch(F,\tau)$, the action is reformulated as
\begin{equation}
S[\phi]=-\frac1{g^2}\int_{-\pi}^{\pi}\dd\tau\,\Sch\!\Big(\tan\frac{\phi}{2},\tau\Big),\qquad \frac1{g^2}=\frac{2\pi C}{\beta},\label{eq:Sch}
\end{equation}
where the integration domain $\tau\in[-\pi,\pi]$ is selected based on the periodicity of the Schwarzian derivative. The field now adheres to $\phi(\tau+2\pi)=\phi(\tau)+2\pi$, with the semiclassical limit defined by $g\to0$ (or $\beta\ll C$). The associated partition function is given by
\begin{equation}
Z(g)=\int\frac{\mathcal D\mu[\phi]}{\mathrm{vol}\,\PSL(2,\mathbb R)}\,e^{-S[\phi]},\qquad \mathcal D\mu[\phi]=\prod_\tau\frac{\dd\phi(\tau)}{\phi'(\tau)}.\label{eq:Z}
\end{equation}
The $\PSL(2,\mathbb R)$ symmetry group acts via M\"obius transformations on the uniformizing variable $f=\tan(\phi/2)$, specifically $f\mapsto(m_{11}f+m_{12})/(m_{21}f+m_{22})$. This invariance requires dividing out the group volume. As noted in \cite{StanfordWitten,BAK}, the measure $\mathcal D\mu$ corresponds to the symplectic measure on the quotient space $\mathrm{Diff}(S^1)/\PSL(2,\mathbb R)$ when expressed in terms of $\phi$.

The relationship between the Schwarzian of $\tan(\phi/2)$ and that of $\phi$ is derived through the chain rule
\begin{equation}
\Sch(F\circ\phi,\tau)=\Sch(F,\phi)\,\phi'^2+\Sch(\phi,\tau).\label{eq:chain}
\end{equation}
For the specific case $F(x)=\tan(x/2)$, the derivatives yield $F''/F'=\tan(x/2)$ and $F'''/F'=\tfrac12\sec^2(x/2)+\tan^2(x/2)$, leading to the constant value $\Sch(F,x)=\tfrac12$. Hence,
\begin{equation}
\Sch\!\Big(\tan\frac\phi2,\tau\Big)=\Sch(\phi,\tau)+\frac12\phi'^2.\label{eq:Schtan}
\end{equation}
Notably, for the thermal saddle point $\phi=\tau$, the Schwarzian derivative is $\tfrac12$, resulting in an action of $-\pi/g^2$.

Adopting the approach of Ref.~\cite{BAK}, we define $\phi'=e^{\sigma}$. Substituting the identities $\phi''/\phi'=\sigma'$ and $\phi'''/\phi'=\sigma''+\sigma'^2$ into the Schwarzian $\Sch(\phi,\tau)=\sigma''-\tfrac12\sigma'^2$ allows Eq.~\eqref{eq:Schtan} to be rewritten as
\begin{equation}
\Sch\!\Big(\tan\frac\phi2,\tau\Big)=\sigma''-\frac12\sigma'^2+\frac12e^{2\sigma},\qquad S=\frac1{2g^2}\int_{-\pi}^{\pi}\dd\tau\,\big(\sigma'^2-e^{2\sigma}\big).\label{eq:Liouville}
\end{equation}
The periodicity of $\sigma$ ensures the vanishing of the total derivative $\sigma''$. This result identifies the system as Liouville quantum mechanics featuring an attractive exponential potential. While $\sigma$ is a real periodic function for physical diffeomorphisms ($\phi'>0$), for complex configurations, $\sigma=\log\phi'$ remains periodic provided $\phi'$ is non-vanishing and the map $\tau\mapsto\phi'(\tau)$ possesses a zero winding number relative to the origin.

The integration measure exhibits a straightforward transformation under this change of variables. By parameterizing $\phi$ through its boundary value $\phi_0=\phi(-\pi)$ and the field $\sigma$, we have
\begin{equation}
\phi(\tau)=\phi_0+\int_{-\pi}^{\tau}\dd\tau'\,e^{\sigma(\tau')}.
\end{equation}
This transformation is more transparent in a discrete framework where $\tau_j=-\pi+j\epsilon$. Defining $\sigma_j$ such that $\phi_{j+1}=\phi_j+\epsilon\,e^{\sigma_j}$, the measure $\prod_{j}\dd\phi_j/\phi'_j$ is evaluated alongside the periodicity constraint $\int\dd\phi_N\,\delta(\phi_N-\phi_0-2\pi)$. Given a constant $\phi_0$, the Jacobian matrix associated with the triangular transformation from $\phi_j$ to $\sigma_j$ is defined by $\prod_j\epsilon\,e^{\sigma_j}$. This expression exactly cancels the $\prod_j 1/\phi'_j$ term. As the system approaches the continuum limit where $N\to\infty$, the periodic boundary conditions are expressed through the requirement that $\epsilon\sum_je^{\sigma_j}=2\pi$. This leads to the following relation.
\begin{equation}
\prod_\tau\frac{\dd\phi(\tau)}{\phi'(\tau)}=\dd\phi_0\,\mathcal D\sigma\;\delta\big(\cC[\sigma]-2\pi\big),\qquad \cC[\sigma]=\int_{-\pi}^{\pi}\dd\tau\,e^{\sigma(\tau)}.\label{eq:measure}
\end{equation}
The analytical advantages of the Liouville formulation arise from the flatness of the measure $\mathcal D\sigma$ \cite{BAK}, a characteristic that is likewise vital for the bosonization of Virasoro coadjoint orbits discussed in \cite{ACY}. The functional $\cC[\sigma]$ describes the net change of $\phi$ across the circle. This restriction is crucial because it preserves
the unit-winding condition of the original diffeomorphism field in the Liouville representation. The lattice computation determines Eq.~\eqref{eq:measure} up to a field-independent constant. In the continuum it is a formal identity and a rigorous finite measure for the real theory has been constructed in \cite{BLW}, and its Brownian-bridge form shows that a common flat $\mathcal D\sigma$ at different couplings needs justification. We use Eq.~\eqref{eq:measure} only at the Gaussian level and to push it forward by finite-dimensional group elements. Passing to a holomorphic infinite-dimensional volume form and an absolutely convergent complex field integral would require an additional construction.

\subsection{Equations of motion and the singular Liouville saddle}
Stationary points of the action subject to the constraint $\cC=2\pi$ correspond to the extrema of the functional $S-\mu(\cC-2\pi)$, in which $\mu$ represents a Lagrange multiplier. According to Eq.~\eqref{eq:Liouville}, the respective first variations are expressed as
\begin{equation}
\delta S=-\frac1{g^2}\int\dd\tau\,\big(\sigma''+e^{2\sigma}\big)\delta\sigma,\qquad \delta\cC=\int\dd\tau\,e^{\sigma}\delta\sigma,
\end{equation}
leading to the following equations of motion
\begin{equation}
\sigma''+e^{2\sigma}+g^2\mu\,e^{\sigma}=0,\qquad \cC[\sigma]=2\pi.\label{eq:eom}
\end{equation}
The thermal saddle point is identified as $\sigma=0$. This configuration satisfies the constraint, while the equations of motion require that the multiplier be $g^2\mu=-1$, setting $\mu=-1/g^2$. If one interprets $\tau$ as time and $\sigma$ as spatial coordinate of a particle, Eq.~\eqref{eq:eom} characterizes dynamics in the potential $V(\sigma)=\tfrac12e^{2\sigma}+g^2\mu\,e^{\sigma}$. While the first term  tends to drive $\sigma$ toward $-\infty$, the term with $\mu$ provides a balancing force, meaning that non-vanishing values of $\mu$ are required for constant solutions.

Alternatively, one might seek saddle points of the Liouville action \eqref{eq:Liouville} without the Lagrange term, evaluating the constraint only a posteriori. This approach effectively sets $\mu=0$ in Eq.~\eqref{eq:eom}, resulting in the Liouville equation $\sigma''+e^{2\sigma}=0$. By multiplying this expression by $\sigma'$, one obtains the first integral $\sigma'^2+e^{2\sigma}=\omega^2$. For $\omega\neq0$ the general solution is
\begin{equation}
e^{\sigma(\tau)}=\frac{\omega}{\cosh\omega(\tau-\tau_0)},
\end{equation}
where $\omega$ and $\tau_0$ are complex constants. For $\omega=0$, integrating the first-order equation
$\sigma'^2=-e^{2\sigma}$ gives
$e^\sigma=\pm\ii/(\tau-\tau_*)$, where $\tau_*$ is
a complex integration constant. Since this solution
cannot satisfy the periodicity condition for any
choice of $\tau_*$, we restrict our attention to
$\omega\neq0$. In the case of real $\omega$, the resulting solution is real-valued and tends to zero as $|\tau|$ increases. The requirement that $e^\sigma$ maintains a $2\pi$ periodicity forces $\omega$ to take the form $\ii n$ for any non-zero integer $n$, which produces the expression $e^{\sigma}=\ii n\sec n(\tau-\tau_0)$. We restrict our focus to the specific instance where $|n|=1$.

The field $\sigma$ can exhibit multivalued properties even when $e^\sigma$ is periodic. By setting $\tau_0=\ii y$ with $y\in\mathbb{R}\setminus\{0\}$, the poles associated with $\sec(\tau-\tau_0)$ are shifted from the real axis, thereby guaranteeing that $e^\sigma$ is both non-vanishing and smooth along the circle. When $y$ is a large positive value, the relation $\sec(\tau-\ii y)\simeq2e^{-y}e^{-\ii\tau}$ indicates that the transformation $\tau\mapsto e^{\sigma(\tau)}$ performs a single clockwise rotation around the origin. This specific winding number remains constant as $y\rightarrow0^+$ because $e^\sigma$ stays non-zero and finite on the real axis for every $y>0$. Conversely, the limit $y\to-\infty$ results in a winding number of $+1$ for $y<0$. Accordingly, $\sigma$ undergoes a change of $\mp2\pi\ii$ along the circle. The winding integral $\cC(y)=\int_{-\pi}^{\pi}\ii\sec(\tau-\ii y)\,\dd\tau$ remains constant on the half-lines $y>0$ and $y<0$ because the integrand is both periodic and holomorphic within the region traversed by the contour. Furthermore, the limit $|y|\to\infty$ yields $\cC=0$. These solutions are therefore excluded from the space of periodic $\sigma$ and entail a winding of $0$. The remaining solutions require real $\tau_0$, which can be set to zero via a rotation of the circle. We thus consider the singular Liouville saddle
\begin{equation}
\sigma_G=\log(\ii\sec\tau),\qquad \sigma_G'=\tan\tau,\qquad e^{2\sigma_G}=-\sec^2\tau.\label{eq:ghost}
\end{equation}

The complex solution~\eqref{eq:ghost} has simple poles for $e^{\sigma_G}$ at $\tau=\pm\pi/2$ on the thermal circle. The two poles divide the thermal circle into two intervals on which $\sec\tau$ has opposite signs. Choosing the principal branch of the logarithm, we have
\begin{equation}
\sigma_G=
\begin{cases}
-\log|\cos\tau|+\ii\pi/2, & \cos\tau>0,\\
-\log|\cos\tau|-\ii\pi/2, & \cos\tau<0.
\end{cases}
\end{equation}
Thus, the imaginary parts of $\sigma_G$ on the two
intervals differ by $\pi$, while its real part
diverges logarithmically at the poles.. The integrand of the action is $2\sec^2\tau-1$. The integral of $\sec^2\tau$ over the circle is interpreted via its Hadamard finite part \cite{Hadamard}. This finite part, which corresponds to the variation of the antiderivative $\tan\tau$ after removing divergent terms at the poles, is zero. One therefore finds $S[\sigma_G]=-\pi/g^2$, matching the action of the thermal saddle.\footnote{We can understand this equality without employing
a finite-part prescription. The configuration
$f_\ii=\ii\tan(\tau/2)$ is related to the thermal
configuration $f_{\rm th}=\tan(\tau/2)$ by the
complex M\"obius transformation $f\mapsto\ii f$.
By M\"obius invariance of the Schwarzian derivative,
we have
\begin{equation}
\label{eq:mobinv}
\Sch(f_\ii,\tau)=\Sch(f_{\rm th},\tau)=\frac12.
\end{equation}
Thus, the classical actions of the two configurations
are identical, even though the Liouville field
$\sigma_G$ is singular. We discuss this relation
in more detail in Section~\ref{sec:orbit}.}

\begin{figure}[t]
\centering
\includegraphics[width=\textwidth]{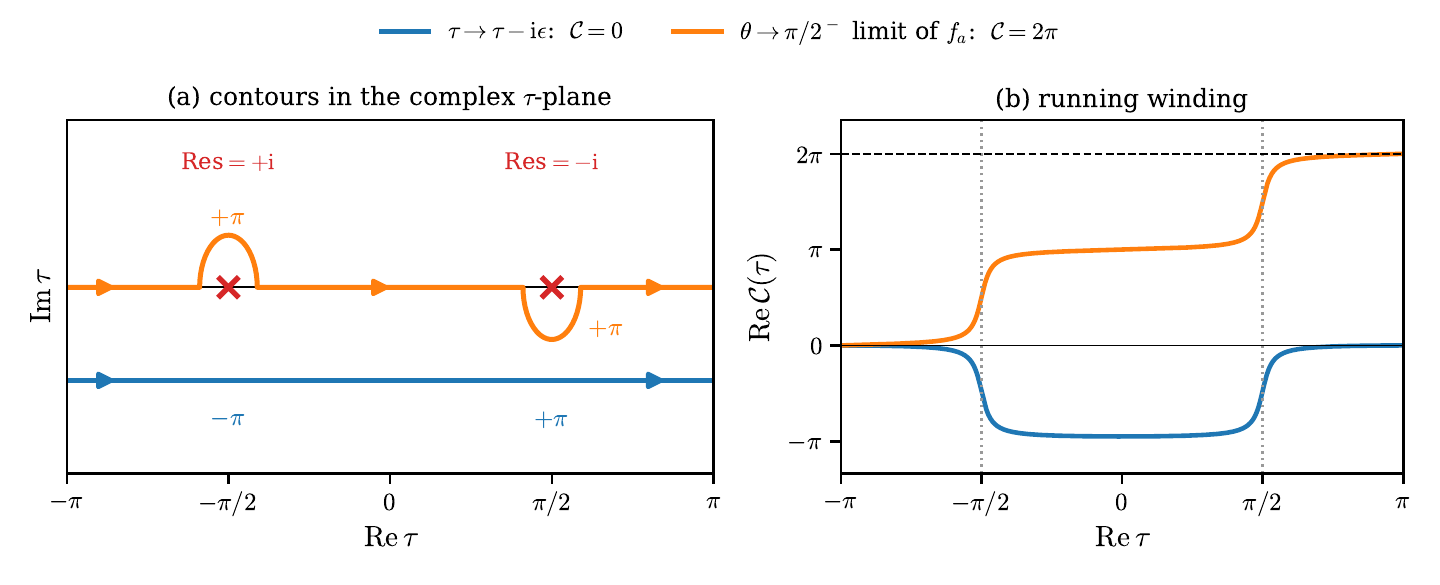}
\caption{Prescription dependence of the winding $\cC[\sigma_G]=\int\ii\sec\tau\,\dd\tau$. (a) The integrand has simple poles on the thermal circle at $\tau=\mp\pi/2$ with residues $\pm\ii$. Passing below (above) a pole adds $+\ii\pi$ ($-\ii\pi$) times its residue to the principal value, which is zero. Under the uniform shift $\tau\to\tau-\ii\epsilon$ (blue), the two half-residue terms are $-\pi$ and $+\pi$ and cancel, so $\cC=0$. The contour passing above $-\pi/2$ and below $+\pi/2$ (orange) is the $\theta\to\pi/2^-$ limit of the family $f_a$, $a=e^{\ii\theta}$ (Fig.~\ref{fig:poles}). There, both terms equal $+\pi$ and $\cC=2\pi$. The mirror contour gives $-2\pi$, which is the $\theta\to\pi/2^+$ limit. (b) Real part of the running integral $\cC(\tau)=\int_{-\pi}^{\tau}e^{\sigma}\,\dd\tau'$. The blue curve uses $e^{\sigma_G(\tau-\ii\epsilon)}$ and the orange curve uses $e^{\sigma_a}$ at $\theta=0.95\,\pi/2$. Here $\epsilon=\operatorname{arcsinh}\cot\theta$ is chosen to match the distance of the poles of $e^{\sigma_a}$ from the real axis.}
\label{fig:winding}
\end{figure}

The existence of poles further complicates the determination of the winding integral $\cC[\sigma_G]=\int\ii\sec\tau\,\dd\tau$. Because the antiderivative $\log|\sec\tau+\tan\tau|$ yields equivalent values at the boundaries $\tau=\pm\pi$, the Cauchy principal value vanishes. Likewise, a uniform downward displacement of the integration path into the complex plane ($\tau\to\tau-\ii\epsilon$) leads to $\cC[\sigma_G]=0$, as the half-residue effects originating from the poles effectively cancel one another (Fig.~\ref{fig:winding}). This regularization implies that $\sigma_G$ does not satisfy the required physical condition $\cC=2\pi$. While varying mathematical prescriptions produce distinct results, resolving this uncertainty requires a prior investigation into the underlying geometric origins of these singularities.

Given that the actions are identical, it is proposed that a symmetry relates $\sigma_G$ to the thermal saddle point. Validating this connection requires proving that both the action and the measure remain invariant under complexified M\"obius transformations. Moreover, one must characterize a continuous trajectory of constrained stationary points that could bridge these two specific configurations.

\section{The complexified orbit of the thermal saddle}\label{sec:orbit}

\subsection{Complexified M\"obius symmetry}

The functional action defined in Eq.~\eqref{eq:Sch} and the corresponding integration measure $\prod_\tau\dd\phi/\phi'$ exhibit invariance under the transformation $f\mapsto M\cdot f$ for $M\in\PSL(2,\mathbb R)$. These symmetries extend to $M\in\PSL(2,\mathbb C)$ as relations between holomorphic field functionals. Regarding the action, applying the chain rule from Eq.~\eqref{eq:chain} to the composition $M\circ f$ yields $\Sch(M\circ f,\tau)=\Sch(M,f)\,f'^2+\Sch(f,\tau)$. We can readily show that direct differentiation  gives rise to a zero Schwarzian derivative for the fractional linear transformation \cite{OvsienkoTabachnikov}. This algebraic property of the entries of $M$ remains valid for both real and complex values. For the measure, the equality $\dd f/f'=\dd\phi/\phi'$ holds because $\dd f=\tfrac12(1+f^2)\,\dd\phi$. Given $\tilde f=M\cdot f$, it follows that at any point $\tau$
\begin{equation}
\frac{\dd\tilde f}{\tilde f'}=\frac{M'(f)\,\dd f}{M'(f)\,f'}=\frac{\dd f}{f'},
\end{equation}
for every holomorphic $M$. Therefore, the holomorphic extension of the integrand in Eq.~\eqref{eq:Z} is invariant under $\PSL(2,\mathbb C)$.

The complexified configuration space is describable via $f$. A real field corresponds to a degree-one mapping $f=\tan(\phi/2)$ from $S^1$ to $\mathbb{RP}^1=\mathbb R\cup\{\infty\}$, containing a non-vanishing derivative in all affine coordinates, and the space $\mathrm{Diff}^+(S^1)/\PSL(2,\mathbb R)$ consists of such mappings modulo real M\"obius transformations. Its complexification constitutes a neighborhood of this real manifold within the space of smooth loops $f:S^1\to\CP$ sharing these properties,\footnote{Here,
we refer to smoothness and the non-vanishing derivative in local projective coordinates, rather than the degree-one condition. Note that $\pi_1(\mathbb{RP}^1)=\mathbb Z$, whereas $\pi_1(\mathbb{CP}^1)=0$. Hence, the integer winding number of a real projective
loop does not extend to arbitrary complex projective
loops.} modulo $\PSL(2,\mathbb C)$. The Schwarzian $\Sch(f,\tau)$ is well-defined for all such loops, as its value does not depend on the specific affine coordinate of $\CP$ utilized.

Any $\PSL(2,\mathbb C)$ transformation of a critical point yields another critical point with the same action. Thus, critical points of the holomorphically continued action form $\PSL(2,\mathbb C)$ orbits. We eliminate this redundancy by fixing the images of three distinct points on the thermal circle. This construction follows from the fact that a M\"obius transformation is uniquely determined by its action on three distinct points of $\CP$. Specifically, we impose
\begin{equation}
f(0)=0,\qquad f(\pi/2)=1,\qquad f(-\pi/2)=-1.
\label{eq:gauge}
\end{equation}
These conditions define the holomorphic gauge
slice $Y_3$. Every M\"obius orbit for which
$f(0)$, $f(\pi/2)$, and $f(-\pi/2)$ are pairwise
distinct intersects $Y_3$ exactly once.

This construction fixes the global projective
symmetry by three-point normalization. Constructing a thimble decomposition on this quotient, with a single thimble per critical point orbit, requires additional considerations. In the framework of Ref.~\cite{WittenCS}, reduction via the complexified gauge group calls for a moment map and a semistability condition, alongside orbit closedness and transverse non-degeneracy, with results contingent upon the integration cycle. In Section~\ref{sec:PL}, these general procedures are bypassed by performing the decomposition on explicit holomorphic slices that intersect each real orbit exactly once.

\subsection{A family of constrained critical points}

Let $M_a=\mathrm{diag}(a^{1/2},a^{-1/2})$ be diagonal $\PSL(2,\mathbb C)$ elements acting as $f\mapsto af$. Applying these to the thermal saddle $f_{\rm th}=\tan(\tau/2)$ produces
\begin{equation}
f_a=a\tan\frac\tau2,\qquad \phi_a=2\arctan\Big(a\tan\frac\tau2\Big).\label{eq:fa}
\end{equation}
The derivative $\phi_a'=a\sec^2(\tau/2)/(1+a^2\tan^2(\tau/2))$ can be expressed as
\begin{equation}
\phi_a'=\frac{a}{\Theta_a(\tau)},\qquad \Theta_a(\tau)=\cos^2\frac\tau2+a^2\sin^2\frac\tau2=A+B\cos\tau,\qquad A=\frac{1+a^2}2,\quad B=\frac{1-a^2}2.\label{eq:family}
\end{equation}
The associated Liouville field is $\sigma_a=\log a-\log \Theta_a$. As $\tau$ traverses the circle, $\Theta_a(\tau)$ traces a linear path from $\Theta_a(0)=1$ to $\Theta_a(\pi)=a^2$ and back. This path intersects the origin only if $a^2\le0$. Thus, for $\Rea a\neq0$, $\phi_a'$ remains non-zero on the circle with a vanishing winding number around the origin, rendering $\sigma_a$ smooth and periodic. While $a=1$ yields the thermal saddle, $a=\ii$ results in $A=0$, $B=1$, $\Theta_\ii=\cos\tau$, and $\sigma_\ii=\log(\ii\sec\tau)=\sigma_G$. Thus, the singular Liouville saddle belongs to this family. Since $f_a(0)=0$ and $f_a(\pm\pi/2)=\pm a$, these values are distinct for $a\neq0$ (including $a=\ii$), and the transformation $f\mapsto f/a$ maps $f_a$ to the gauge in Eq.~\eqref{eq:gauge}. Under this gauge, all family members, including the singular Liouville saddle, reduce to the thermal saddle $f_{\rm th}$. Two essential identities are $A^2-B^2=a^2$ and the definition of the parameter
\begin{equation}
c_a=\frac{A}{a}=\frac{a+a^{-1}}2,\qquad c_{e^{\ii\theta}}=\cos\theta,\qquad c_{e^{s}}=\cosh s.\label{eq:ca}
\end{equation}

The action, multiplier, and winding of a constrained critical point are now determined. M\"obius invariance implies that due to \eqref{eq:mobinv}, every family member shares the action
\begin{equation}
S[\sigma_a]=-\frac{\pi}{g^2}.\label{eq:Sa}
\end{equation}
To find the multiplier, we calculate $\sigma_a'=-\Theta_a'/\Theta_a=B\sin\tau/\Theta_a$ and
\begin{equation}
\sigma_a''=\frac{B\cos\tau}{\Theta_a}+\frac{B^2\sin^2\tau}{\Theta_a^2},\qquad e^{2\sigma_a}=\frac{a^2}{\Theta_a^2}.
\end{equation}
Scaling the sum by $e^{-\sigma_a}=\Theta_a/a$ gives
\begin{equation}
\begin{aligned}
\big(\sigma_a''+e^{2\sigma_a}\big)e^{-\sigma_a}&=\frac{B\cos\tau\,(A+B\cos\tau)+B^2(1-\cos^2\tau)+a^2}{a\,\Theta_a}\\
&=\frac{AB\cos\tau+A^2}{a\,\Theta_a}=\frac{A}{a}=c_a,
\end{aligned}\label{eq:multcalc}
\end{equation}
utilizing $B^2+a^2=A^2$. Comparing this to Eq.~\eqref{eq:eom} shows $\sigma_a$ satisfies the equation of motion with
\begin{equation}
g^2\mu_a=-c_a,\qquad g^2\mu_{e^{\ii\theta}}=-\cos\theta.\label{eq:mua}
\end{equation}
The winding $\cC[\sigma_a]=\int e^{\sigma_a}=\int\phi_a'$ represents the total change of $\phi_a$ along the branch in Eq.~\eqref{eq:fa}. As $x=\tan(\tau/2)$ spans the real line, $\arctan(ax)$ is analytic for $\Rea a\neq0$ because the path avoids branch points at $\pm\ii$. In this case, $\arctan(ax)\to\pm\tfrac\pi2\sgn(\Rea a)$ as $x\to\pm\infty$, leading to
\begin{equation}
\cC[\sigma_a]=2\pi\,\sgn(\Rea a).\label{eq:Ca}
\end{equation}
In Appendix~\ref{app:numerics}, we verify Eqs.~\eqref{eq:Sa} and \eqref{eq:Ca} by numerically evaluating the action and winding integrals.

The family for $0\le\theta<\pi/2$ lies on the constraint surface and consists of critical points of the constrained action, all equaling the action of the thermal saddle. The multiplier is $-\cos\theta/g^2$. For this family, it vanishes only at the boundary point $\theta=\pi/2$, so the multiplier-free equation $\sigma''+e^{2\sigma}=0$ selects $\sigma_\ii$.

\begin{figure}[t]
\centering
\includegraphics[width=0.72\textwidth]{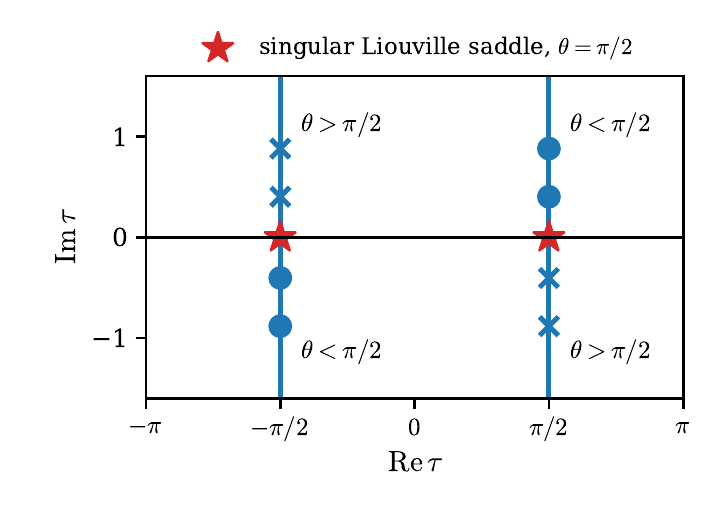}
\caption{Poles $\tau_\pm(\theta)$ of $\phi_a'=e^{\sigma_a}$ for $a=e^{\ii\theta}$. Points represent $\theta=\pi/4,3\pi/8$ and crosses represent $\theta=5\pi/8,3\pi/4$. Poles intersect the real axis at $\theta=\pi/2$ (star symbols), with winding $\cC[\sigma_a]$ shifting from $+2\pi$ to $-2\pi$ after the crossing.}
\label{fig:poles}
\end{figure}

The real parameters $a=e^s$ provide a comparison. Belonging to $\PSL(2,\mathbb R)$, $f_{e^s}$ is a gauge equivalent of the thermal saddle representing the same physical state. Nevertheless, $\sigma_{e^s}$ is not constant, as its associated coefficient $-\cosh s/g^2$ changes along the real orbit. Therefore, the vanishing of this multiplier at a specific location within the complexified orbit represents an artifact of the coordinate system in the Liouville representation. In the case where $a=e^{\ii\theta}$, the singularities of $\phi_a'$ are located at the zeros of $\Theta_a$, which forces $\cos\tau=-A/B=-\ii\cot\theta$. By substituting $\tau=\pi/2+\ii y$, it follows that $\cos\tau=-\ii\sinh y$, thereby yielding $y=\arsinh\cot\theta$. Given the even symmetry inherent in the $\cos\tau$ function, these poles are identified as
\begin{equation} \tau_\pm(\theta)=\pm\Big(\frac\pi2+\ii\arsinh\cot\theta\Big).\label{eq:poles} \end{equation}
In the interval $0<\theta<\pi/2$, the singularity near $+\pi/2$ resides within the upper half-plane, whereas the singularity adjacent to $-\pi/2$ is located in the lower half-plane. As $\theta$ increases, they approach and reach the real axis at $\theta=\pi/2$, crossing to opposite sides thereafter, as illustrated in Fig.~\ref{fig:poles}.

\begin{figure}[t] \centering \includegraphics[width=\textwidth]{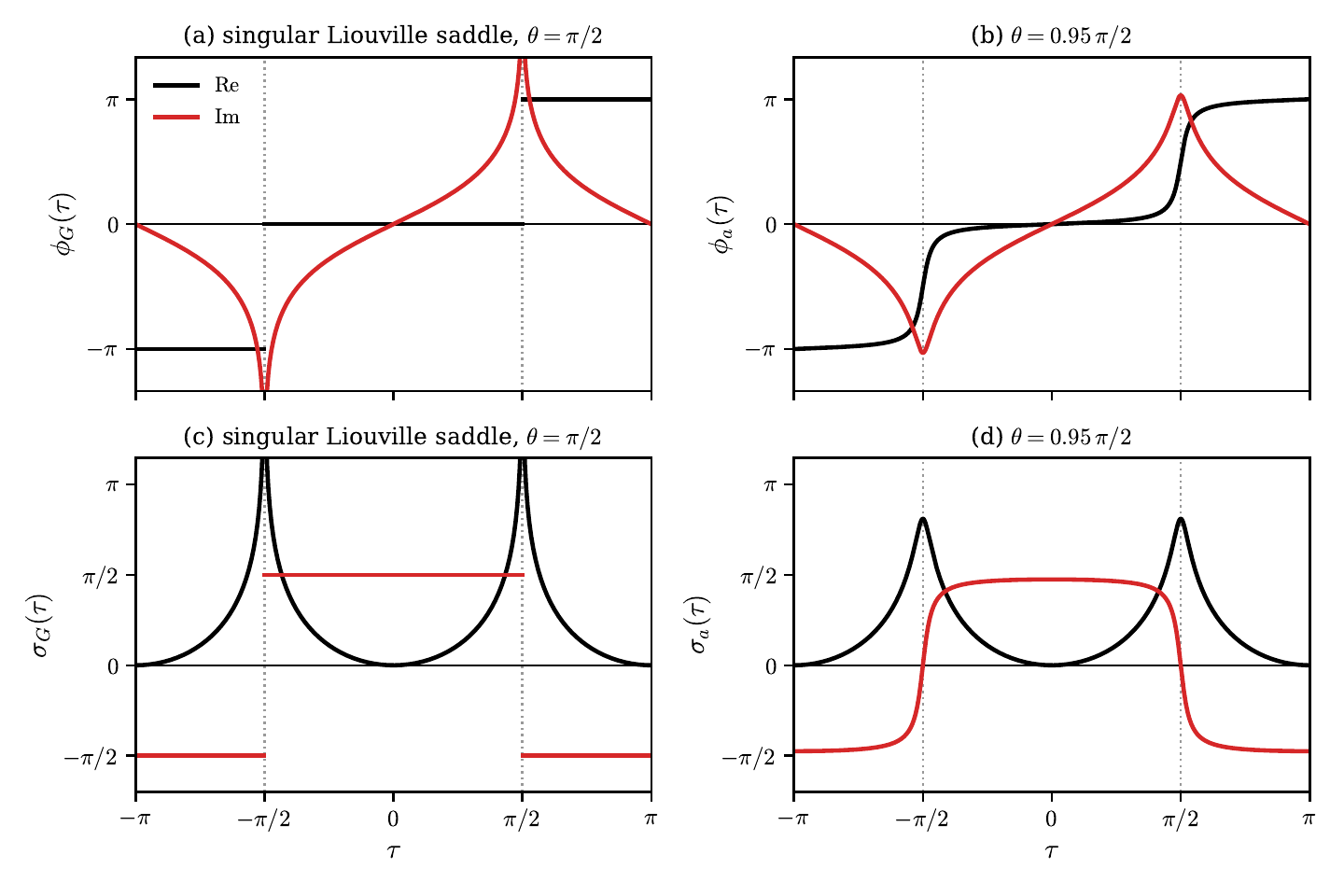} \caption{Real and imaginary parts of $\phi_a$ and $\sigma_a$ along the thermal circle. Panels (a) and (c) show the singular Liouville saddle $\sigma_G$ in the $\theta\to\pi/2^-$ limit. Panels (b) and (d) show the family at $\theta=0.95\,\pi/2$, where fields are smooth and periodic with unit winding.}
\label{fig:saddle}
\end{figure}

At $\theta=\pi/2$, the integral $\int\ii\sec\tau\,\dd\tau$ encounters two simple poles. In the vicinity of $\pm\pi/2$, $\text{ Res}(\ii\sec\tau)=\mp \ii$. Due to the equivalence of $\log|\sec\tau+\tan\tau|$ at the boundaries $\tau=\pm\pi$, the principal value integral is zero. Integration paths traversing beneath or over a pole characterized by residue $r$ introduce contributions of $\pm\ii\pi r$. When considering the limit $\theta\to\pi/2^-$, the trajectory moves beneath the $+\pi/2$ singularity and over the $-\pi/2$ singularity, resulting in 
\begin{equation} \cC[\sigma_\ii]\big|_{\theta\to\pi/2^-}=0+\ii\pi(-\ii)-\ii\pi(\ii)=2\pi. \end{equation} 
This result is consistent with the $\epsilon\to0^+$ behavior of the regularized path $\tau\to(1-\ii\epsilon)\tau$. For non-zero $\epsilon$, this specific contour produces $2\pi-2\arctan(\sinh\pi\epsilon)$. In contrast, the $\theta\to\pi/2^+$ limit involves passing the poles on the inverse sides, which yields $-2\pi$. A global shift defined by $\tau\to\tau-\ii\epsilon$ traverses beneath both singularities, leading to a cancellation of the half-residue terms. This is the contour prescription utilized in the multiplier-free analysis. We see that the winding integral at the singular
configuration depends on how we approach the poles.
In Fig.~\ref{fig:saddle}, we illustrate the limiting
configuration as $\theta\to\pi/2^-$ together with
a nearby smooth member of the M\"obius family.

The fundamental geometric structure is described by the expression $e^{\ii\phi}=(1+\ii f)/(1-\ii f)$, which determines $\phi \pmod{2\pi}$ for all values excluding $f=\pm\ii$. These specific coordinates remain invariant during rotations of the form $\phi\mapsto\phi+\alpha$. Consequently, the definition of the angular variable $\phi$ along a closed path is contingent upon the path not intersecting $f=\pm\ii$, because at these locations, $e^{\sigma}=\phi'$ develops poles, while $\sigma$ exhibits logarithmic singularities. For $\sigma=\log\phi'$ to maintain periodicity, it is further required that the origin is not enclosed by the winding of $\phi'$. Paths that bypass $\pm\ii$ are characterized by an integer winding $n=\Delta\phi/2\pi$, so maps with a physical degree of one correspond to $n=1$. The loop $f_a$ has $n=1$ for $0\le\theta<\pi/2$ and $n=-1$ for $\pi/2<\theta\le\pi$. At $\theta=\pi/2$, the loop $f_\ii=\ii\tan(\tau/2)$ passes through $f=\pm\ii$ at $\tau=\pm\pi/2$. The map from the circle to $\CP$ remains smooth, and the full projective loop is regular for all these comparisons. The poles and multivaluedness of $\sigma_\ii$ are artifacts of the Liouville parametrization, outside of whose domain $\sigma_\ii$ lies.

\section{Fluctuations along the orbit}\label{sec:fluct}

\subsection{The constrained Hessian}

The second-order variation of the functional $S-\mu(\cC-2\pi)$ in the vicinity of a solution to Eq.~\eqref{eq:eom} gives
\begin{equation}
\delta^2\big(S-\mu\,\cC\big)=\frac1{2g^2}\int\dd\tau\,\Big(\delta\sigma'^2-2e^{2\sigma}\delta\sigma^2-g^2\mu\,e^{\sigma}\delta\sigma^2\Big).
\end{equation}
Evaluating this at $\sigma_a$, where the condition $g^2\mu_a=-c_a$ holds, and utilizing integration by parts, one obtains the quadratic form $\tfrac12(\delta\sigma,H_a\delta\sigma)$. The associated operator $H_a$ is defined as
\begin{equation}
H_a=\frac1{g^2}\big(-\partial_\tau^2+V_a\big),\qquad V_a=-2e^{2\sigma_a}+c_a\,e^{\sigma_a}.\label{eq:hessian}
\end{equation}
The fluctuation $\delta\sigma$ is required to be periodic and must reside in the subspace tangent to the constraint manifold. Given that $\delta\cC=(w_a,\delta\sigma)$ with the constraint condition defined as $w_a=e^{\sigma_a}$, the resulting tangent space $T_a$ is
\begin{equation}
T_a=\{\delta\sigma\,|\,(w_a,\delta\sigma)=0\}.
\end{equation}
In this context and throughout the subsequent analysis,
we use the symmetric complex bilinear form
\begin{equation}
(u,v)=\int_{-\pi}^{\pi}\dd\tau\,u(\tau)v(\tau).
\label{eq:pairing}
\end{equation}
This form is the natural complexification of the
real $L^2$ scalar product.\footnote{Unlike the usual
scalar product on a complex Hilbert space, which
is sesquilinear,
$\langle u,v\rangle=\int\dd\tau\,\bar u v$,
the symmetric complex bilinear form $(u,v)$ is linear in both arguments and involves no complex conjugation. This is not positive definite and
$(u,u)=0$ does not necessarily mean $u=0$. Moreover, for fields depending holomorphically on $a$, the bilinear form preserves this
holomorphic dependence, whereas the sesquilinear
form generally introduces dependence on $\bar a$.}
For a complex symmetric matrix $H$, Gaussian integration of $e^{-\frac12 x^{\mathsf T}Hx}$ along the associated steepest-descent cycle gives a factor proportional to $(\det H)^{-1/2}$, with the branch and orientation fixed by analytic continuation from real positive-definite $H$
\cite{WittenNewLook,BDSSUlong,TanizakiKoike}.
Throughout this work, orthogonality, transposes, and bilinear norms are understood with respect to Eq.~\eqref{eq:pairing}, unless otherwise stated.

The spectral properties of $H_a$ restricted to $T_a$ are determined via the constrained eigenvalue equations
\begin{equation}
H_au+\nu\,w_a=\lambda\,u,\qquad (w_a,u)=0,\label{eq:constrained}
\end{equation}
in which the parameter $\nu$ is a Lagrange multiplier ensuring the fluctuation satisfies the constraint. The zero modes found below are null directions of this operator, while the direction normal to the constraint is removed before the Gaussian is formed. For the thermal saddle point, the potential simplifies to $V_1=-1$ and the constraint condition reduces to $w_1=1$. The eigenfunctions for the operator $-\partial_\tau^2-1$ are given by $e^{\ii n\tau}$ with corresponding eigenvalues $n^2-1$. The constraint requires the removal of the constant mode, such that the spectrum on $T_1$ consists of values $(n^2-1)/g^2$ for $|n|\ge1$. In this spectrum, the $n=\pm1$ modes constitute zero modes, while the subsequent eigenvalues $3,8,15,\dots$ (measured in $1/g^2$ units) are positive and exhibit double degeneracy.

\subsection{Zero modes and their norms}

The zero modes of $H_a$ originate from the operation of $\mathfrak{sl}(2)$ Lie algebra on $f$. An infinitesimal shift $\delta f=X(f)$ induces a change in $\phi=2\arctan f$ defined by $\delta\phi=2X(f)/(1+f^2)$, which subsequently modifies $\sigma=\log\phi'$ via $\delta\sigma=(\delta\phi)'/\phi'$. Utilizing the basis elements $X_0=1+f^2$, $X_1=f$, and $X_2=1-f^2$, one observes that the rotational generator $X_0$ yields $\delta\phi=2$. This translates $\phi_0$ while leaving $\sigma$ invariant. The dilatation operator $X_1$ results in $\delta\phi=2f/(1+f^2)=\sin\phi$, implying $\delta\sigma=(\sin\phi)'/\phi'=\cos\phi$. Furthermore, the $X_2$ generator produces $\delta\phi=2\cos\phi$ and $\delta\sigma=-2\sin\phi$. Evaluating these at $\sigma_a$ using the identities $\cos\phi_a=(1-f_a^2)/(1+f_a^2)$ and $\sin\phi_a=2f_a/(1+f_a^2)$, where $f_a=a\tan(\tau/2)$, leads to the following expressions
\begin{equation}
\xi_1=\cos\phi_a=\frac{E_a}{\Theta_a},\qquad \xi_2=-2\sin\phi_a=-\frac{2a\sin\tau}{\Theta_a},\qquad E_a=B+A\cos\tau.\label{eq:zeromodes}
\end{equation}
In the limit $a=1$, these recover the previously identified $n=\pm1$ modes, namely $\cos\tau$ and $-2\sin\tau$. For the case $a=\ii$, the expressions yield $\sec\tau$ and $-2\ii\tan\tau$.

The mechanism by which $\xi_{1,2}$ satisfy Eq.~\eqref{eq:constrained} at $\lambda=0$ is theoretically significant. Let $\sigma_t$ denote the transformation of $\sigma_a$ under a one-parameter subgroup stemming from $X_1$ or $X_2$, characterized by a multiplier $c_t$. Each $\sigma_t$ satisfies the differential equation $\sigma_t''+e^{2\sigma_t}-c_te^{\sigma_t}=0$ under the constraint $\cC[\sigma_t]=2\pi$. Taking the derivative of these relations at $t=0$ yields
\begin{equation}
g^2H_a\,\xi=-\dot c\;w_a,\qquad (w_a,\xi)=0,
\end{equation}
where $\dot c=\dd c_t/\dd t$ at the origin. This corresponds to Eq.~\eqref{eq:constrained} with $\lambda=0$ and a Lagrange multiplier $\nu=\dot c/g^2$. For dilatations, the mapping $a\mapsto ae^t$ implies $\dot c=(a-a^{-1})/2$, a value that vanishes only at the thermal saddle point within this family. Consequently, the zero modes of the constrained system satisfy $(-\partial_\tau^2+V_a)\xi=0$ only modulo a term proportional to $w_a$, where $\nu$ accounts for the variation of $c_a$ along the group orbit.

The calculation of the one-loop prefactor calls for the determination of the norms for the zero modes and the constraint condition. These calculations are reducible to two fundamental integrals
\begin{equation}
I_1=\int_{-\pi}^{\pi}\frac{\dd\tau}{A+B\cos\tau}=\frac{2\pi}{a},\qquad I_2=\int_{-\pi}^{\pi}\frac{\dd\tau}{(A+B\cos\tau)^2}=-\frac{\partial I_1}{\partial A}=\frac{2\pi A}{a^3}.\label{eq:I12}
\end{equation}
For real parameters satisfying $A>|B|$, $I_1$ evaluates to the standard $2\pi/\sqrt{A^2-B^2}$ with $\sqrt{A^2-B^2}=a$. Given that $\Theta_a$ remains non-vanishing on the real axis, both sides maintain analyticity for complex $a$ where $\Rea a>0$, ensuring the identity still holds. The expression for $I_2$ is derived by differentiating with respect to $A$ at a constant $B$, utilizing the relation $\partial a/\partial A=A/a$.

The norm of the constraint is given by 
\begin{equation}
    (w_a,w_a)=a^2I_2=2\pi c_a,
\end{equation}
where we have used \eqref{eq:I12}. To evaluate the norm of $\xi_1$, we employ the relation $E_a=(A/B)\Theta_a-a^2/B$, derived from $A^2-B^2=a^2$, which yields 
\begin{equation}
(\xi_1,\xi_1)=\frac1{B^2}\Big(A^2\cdot2\pi-2Aa^2I_1+a^4I_2\Big)=\frac{2\pi A(A-a)}{B^2}=\frac{2\pi A}{A+a}=\frac{2\pi c_a}{1+c_a},
\end{equation}
applying the identity $B^2=(A-a)(A+a)$. For $\xi_2$, we utilize $\cos\tau=(\Theta_a-A)/B$ to expand the integrand $\sin^2\tau/\Theta_a^2$ as $1/\Theta_a^2-(\Theta_a-A)^2/(B^2\Theta_a^2)$. Term-wise integration and substitution of $c_a$ via $a^2/B^2=1/(c_a^2-1)$ results in
\begin{equation}
\int_{-\pi}^{\pi}\dd\tau\,\frac{\sin^2\tau}{\Theta_a^2}=\frac{2\pi}{a^2}\Big(c_a-\frac{1-2c_a+c_a^3}{c_a^2-1}\Big)=\frac{2\pi}{a^2}\Big(c_a-\frac{c_a^2+c_a-1}{c_a+1}\Big)=\frac{2\pi}{a^2(1+c_a)}.
\end{equation}
The cross term $(\xi_1,\xi_2)$ vanishes due to the odd parity of its integrand. Finally, piecing everything together, we get
\begin{equation}
(w_a,w_a)=2\pi c_a,\qquad (\xi_1,\xi_1)=\frac{2\pi c_a}{1+c_a},\qquad (\xi_2,\xi_2)=\frac{8\pi}{1+c_a},\qquad (\xi_1,\xi_2)=0.\label{eq:gram}
\end{equation}
Note that at the point $a=1$, these values simplify to $2\pi$, $\pi$, and $4\pi$, corresponding to the norms of $1$, $\cos\tau$, and $-2\sin\tau$, respectively. 

\subsection{Factorization of the Hessian}\label{sec:factor}

Variations tangential to the constraint manifold are derivable via circle reparametrizations. Define $h_t(\tau)=\tau+t\,\varepsilon(\tau)$, where $\varepsilon$ denotes a periodic function. The mapping $\phi_a\circ h_t$ preserves the winding number of $\phi_a$. To first order in $t$, this induces a shift in $\phi_a$ by $t\,\varepsilon\phi_a'$ and in $\sigma_a=\log\phi_a'$ by $t\,\mathcal D_a\varepsilon$. The operator is defined as
\begin{equation}
\mathcal D_a\varepsilon=\frac{(\varepsilon\phi_a')'}{\phi_a'}=\varepsilon'+\sigma_a'\varepsilon,\qquad \mathcal D_a^{\mathsf T}=-\partial_\tau+\sigma_a'.\label{eq:Dop}
\end{equation}
Here, $\mathcal D_a^{\mathsf T}$ represents the adjoint relative to the bilinear form in Eq.~\eqref{eq:pairing}. Given that $w_a'=\sigma_a'w_a$, the following relations hold
\begin{equation}
w_a\,\mathcal D_a\varepsilon=(w_a\varepsilon)',\qquad \mathcal D_a^{\mathsf T}w_a=0.\label{eq:Dw}
\end{equation}
The initial identity implies $(w_a, \mathcal D_a\varepsilon)=0$ for all periodic $\varepsilon$, indicating that the image of $\mathcal D_a$ lies within $T_a$. Surjectivity onto $T_a$ is also established, as for any $u\in T_a$, the periodic function $\varepsilon=w_a^{-1}\int_{-\pi}^{\tau}w_au\,\dd\tau'$ satisfies $\mathcal D_a\varepsilon=u$. The null space of $\mathcal D_a$ comprises solutions to $(w_a\varepsilon)'=0$, generated by $\psi_a=w_a^{-1}=\Theta_a/a$. Hence $\mathcal D_a$ constitutes a bijection from periodic functions modulo $\psi_a$ to $T_a$. Specifically, for $\Rea a>0$, the sequence
\begin{equation}
0\longrightarrow\mathrm{span}\{\psi_a\}\longrightarrow C^\infty(S^1)\xrightarrow{\ \mathcal D_a\ }T_a\longrightarrow0\label{eq:exact}
\end{equation}
is exact, implying $T_a\cong C^\infty(S^1)/\mathrm{span}\{\psi_a\}$. Each fluctuation obeying the linearized winding constraint originates from an infinitesimal reparametrization, unique up to a $\psi_a$ multiple. Because $w_a\psi_a=1$, this reparametrization results in a constant shift of $\phi$, leaving the variable $\phi_0$ isolated in Eq.~\eqref{eq:measure} as the only redundancy. At $a=1$, we have $\mathcal D_1=\partial_\tau$
and $\psi_1=1$. The exact sequence then reduces to the familiar statement that every smooth periodic function with zero mean admits a periodic antiderivative, unique up to an additive constant. Conversely, at $a=\ii$, singularities appear in $w_a$ and $\sigma_a'$ on the circle, causing $\mathcal D_a$ to map smooth functions to singular ones, thereby terminating the sequence. This failure represents the infinitesimal manifestation of the Liouville variable breakdown discussed in Section~\ref{sec:orbit}.

The quadratic action in terms of $\varepsilon$ follows
directly from M\"obius symmetry inherent in the action. Since
$f_a=M_a\circ f_{\rm th}$, we have
\begin{equation}
S[f_a\circ h]
=S[M_a\circ f_{\rm th}\circ h]
=S[f_{\rm th}\circ h]
\end{equation}
for any circle reparametrization $h$. This means that when we
parametrize the fluctuations by reparametrizations
of $f_a$, the action is independent of $a$.

This fact can determine the constrained Hessian in the following way. Let us
consider a curve $\sigma(t)$ on the constraint surface
with $\sigma(0)=\sigma_a$ and $\dot\sigma(0)=u$.
Since $\cC[\sigma(t)]=2\pi$ along the curve, we can
compute the second derivative of the action using
$S-\mu_a\cC$. The first variation of this functional
vanishes at $\sigma_a$, and hence
\begin{equation}
\left.\frac{\dd^2 S[\sigma(t)]}{\dd t^2}
\right|_{t=0}=(u,H_au).
\end{equation}
We now take $h_t(\tau)=\tau+t\varepsilon(\tau)$
and $\sigma(t)=\log(\phi_a\circ h_t)'$, for which
$u=\mathcal D_a\varepsilon$. By M\"obius symmetry,
it suffices to expand the action around the thermal
saddle. We find
\begin{equation}
S[f_{\rm th}\circ h_t]=-\frac{\pi}{g^2} +\frac{t^2}{2g^2}\int\dd\tau\,(\varepsilon''^2-\varepsilon'^2)+O(t^3).
\end{equation}
Comparing the second derivatives and integrating by parts, we obtain
\begin{equation}
(\mathcal D_a\varepsilon, g^2H_a\mathcal D_a\varepsilon) =(\varepsilon, (\partial_\tau^4+\partial_\tau^2)\varepsilon).
\end{equation}
Since this equality holds for arbitrary smooth periodic $\varepsilon$, and both operators are symmetric with respect to the bilinear form, we arrive at the identity
\begin{equation}
\mathcal D_a^{\mathsf T}(g^2H_a)\mathcal D_a =\partial_\tau^4+\partial_\tau^2. \label{eq:factor}
\end{equation}
We note that the right-hand operator annihilates $\psi_a$ (a linear combination of $1$ and $\cos\tau$), which is consistent with $\mathcal D_a\psi_a=0$.

The constrained eigenvalue problem \eqref{eq:constrained} can be reformulated using $\varepsilon$. A function $u\in T_a$ is a solution if $(v,H_au-\lambda u)=0$ for all $v\in T_a$, as functions orthogonal to $T_a$ are multiples of $w_a$. Substituting $u=\mathcal D_a\varepsilon$ and $v=\mathcal D_a\chi$, Eq.~\eqref{eq:factor} transforms this into
\begin{equation}
(\partial_\tau^4+\partial_\tau^2)\varepsilon=g^2\lambda\,\mathcal G_a\varepsilon,\qquad \mathcal G_a=\mathcal D_a^{\mathsf T}\mathcal D_a= \partial_\tau^2+\sigma_a'^2-\sigma_a'',\label{eq:geneig}
\end{equation}
for $\varepsilon$ modulo $\psi_a$. The constrained spectrum of $H_a$ corresponds to the spectrum of this generalized eigenvalue problem. The left-hand differential operator remains invariant across the family, while the $a$-dependence is localized in the Schr\"odinger operator $\mathcal G_a$.

We now have two immediate implications here. First, regarding zero modes, $\lambda=0$ in Eq.~\eqref{eq:geneig} forces $\varepsilon\in\mathrm{span}\{1,\cos\tau,\sin\tau\}$, which is two-dimensional modulo $\psi_a$.\footnote{In fact, there are three M\"obius zero modes in the reparametrization representation but only two in the Liouville representation, because the change of variables $\sigma=\log\phi'$ eliminates sensitivity to the constant shift of $\phi$ obviously.} Thus, the constrained Hessian entails exactly two zero modes for any $\Rea a>0$, generated by $X_1$ and $X_2$, where $\varepsilon=\delta\phi/\phi_a'$ corresponds to
\begin{equation}
\varepsilon_1=\sin\tau,\qquad \varepsilon_2=\frac{2E_a}a,\qquad \mathcal D_a\varepsilon_1=\xi_1,\qquad \mathcal D_a\varepsilon_2=\xi_2.\label{eq:epsmodes}
\end{equation}
Conversely, $X_0$ yields $\varepsilon_0=2\psi_a$, leaving $\sigma$ invariant. The zero eigenvalue is semisimple and a solution to $H_au+\nu w_a=\xi$ for a zero mode $\xi$ would require $(\xi', \xi)=0$ for both zero modes $\xi'$, which is impossible as the zero mode metric \eqref{eq:gram} is nondegenerate for $\Rea a>0$. Consequently, the algebraic multiplicity is also two, and no other eigenvalues vanish for $\Rea a>0$. Spectral continuity ensures a uniform gap on compact subsets of the right half-plane. We study the limit $a\to\ii$, involving the boundary $\Rea a=0$, in Section~\ref{sec:endpoint}.

Second, the Gaussian integral in the $\varepsilon$ variable features the quadratic action $(\varepsilon,(\partial_\tau^4+\partial_\tau^2)\varepsilon)/2g^2$ consistently across the family. This form is real and non-negative for real $\varepsilon$. Hence, the Gaussian integral on the cycle of real $\varepsilon$ matches that of the thermal saddle, with $a$-dependence arising solely from the Jacobian of the transformation $u=\mathcal D_a\varepsilon$, as detailed in Section~\ref{sec:oneloop}.

\subsection{Spectral flow}

Prior to evaluating the spectral properties across the family $a=e^{\ii\theta}$, we identify a governing symmetry. Since $\Theta_a(\tau)$ is a polynomial in $a$ with real coefficients, complex conjugation yields $\overline{\Theta_a(\tau)}=\Theta_{\bar a}(\tau)$ and $\overline{\sigma_a(\tau)}=\sigma_{\bar a}(\tau)$, as far as $\tau\in\mathbb R$. Under the condition $|a|=1$, it follows that $\bar a=a^{-1}$. A translation of $\tau$ by $\pi$ results in the exchange of $\cos^2(\tau/2)$ and $\sin^2(\tau/2)$, leading to the identities $\Theta_{1/a}(\tau)=a^{-2}\Theta_a(\tau+\pi)$ and $\sigma_{1/a}(\tau)=\sigma_a(\tau+\pi)$. Combined with the equality $c_{1/a}=c_a$, these relations imply
\begin{equation}
w_a(\tau+\pi)=\overline{w_a(\tau)},\qquad
V_a(\tau+\pi)=\overline{V_a(\tau)}.
\end{equation}
We therefore introduce the antilinear involution
\begin{equation}
(Ku)(\tau)=\overline{u(\tau+\pi)}.
\end{equation}
One can readily see that $K$ commutes with
$-\partial_\tau^2+V_a$ and leaves the constraint
vector $w_a$ invariant. Moreover,
$(w_a,Ku)=\overline{(w_a,u)}$, so $K$ preserves
the tangent space of the constraint.

If $u$ satisfies Eq.~\eqref{eq:constrained} with eigenvalue $\lambda$, then $Ku$ satisfies
the same equation with eigenvalue $\bar\lambda$. It follows that the eigenvalues are either real or occur in complex-conjugate pairs. This symmetry is analogous to that of $\mathcal{PT}$-symmetric Hamiltonians \cite{BenderBoettcher,BenderReview}, with the usual parity operation replaced here by a translation by half a period. As in such systems,
the symmetry does not guarantee a real spectrum. However, an isolated simple real eigenvalue cannot leave the real axis under a continuous variation
of $\theta$ without first colliding with another eigenvalue. 

The asymptotic behavior of eigenvalues for large $k$ is accessible through perturbation theory applied to $V_a$. The mean value of the potential over the domain is given by
\begin{equation}
\langle V_a\rangle=\frac1{2\pi}\int_{-\pi}^{\pi}\dd\tau\,V_a=\frac1{2\pi}\Big(-2(w_a,w_a)+c_a\cC[\sigma_a]\Big)=\frac{-4\pi c_a+2\pi c_a}{2\pi}=-c_a.
\label{eq:avg_pot}
\end{equation}
To leading order, the eigenvalues of
$-\partial_\tau^2+V_a$ near $k^2$ are shifted by
the average potential $\langle V_a\rangle$.
We can see how the higher-order corrections behave by expanding the potential in Fourier modes,
\begin{equation}
V_a(\tau)=\sum_{m\in\mathbb Z}V_m e^{\ii m\tau},
\qquad
V_m=\frac{1}{2\pi}\int_{-\pi}^{\pi}
\dd\tau\,V_a(\tau)e^{-\ii m\tau}.
\end{equation}
At second order in perturbation theory, the shift
of the diagonal matrix element associated with
the mode $k$ is given by
\begin{equation}
\Delta E_k^{(2)}
=\sum_{m\neq0,-2k}
\frac{V_mV_{-m}}{k^2-(k+m)^2}.
\end{equation}
Here, we exclude the two modes $\pm k$ from the
intermediate states, since they belong to the same
degenerate eigenspace. Pairing the contributions
from $m$ and $-m$ for $m\neq0,\pm2k$, we obtain
\begin{equation}
V_mV_{-m}
\left(
\frac{1}{k^2-(k+m)^2}
+\frac{1}{k^2-(k-m)^2}
\right)
=\frac{2V_mV_{-m}}{4k^2-m^2}.
\end{equation}
We see that the terms of order $k^{-1}$ cancel.
For fixed $\theta<\pi/2$, the Fourier coefficients
of $V_a$ decay exponentially, so the second-order
correction is of order $k^{-2}$. The remaining
unpaired term is exponentially small. Higher-order
terms are also of order $k^{-2}$ or smaller, since
the resolvent on the complement of the degenerate
eigenspace is of order $k^{-1}$.

The first-order perturbation matrix in the
degenerate eigenspace spanned by $e^{\pm\ii k\tau}$
is
\begin{equation}
\begin{pmatrix}
V_0 & V_{2k}\\
V_{-2k} & V_0
\end{pmatrix}.
\end{equation}
Since $V_{\pm2k}$ decay exponentially with $k$,
the first-order splitting of the two levels is exponentially small.

The constraint vector $w_a$ also has exponentially
decaying Fourier coefficients. Indeed, defining
$q_a=(a-1)/(a+1)$, one can write
\begin{equation}
w_a(\tau)=\sum_{m\in\mathbb Z}
q_a^{|m|}e^{\ii m\tau},
\qquad |q_a|<1
\end{equation}
for $\Rea a>0$. The finite-rank terms introduced
by the constraint projection therefore do not
modify the large-$k$ expansion at this order.
Combining these observations, we obtain
\begin{equation}
g^2\lambda_k(\theta)
=k^2-\cos\theta+O_\theta(k^{-2}),
\qquad k\to\infty,
\label{eq:asympt}
\end{equation}
where the expansion holds for both eigenvalues near $k^2$.

We remark that this expansion is derived at fixed
$\theta<\pi/2$. As we approach the singular limit
$\theta=\pi/2$, the Fourier coefficients decay
more slowly, and the remainder estimate need not
be uniform. One therefore cannot use
Eq.~\eqref{eq:asympt} alone to establish the
spectrum at $a=\ii$. We derive the complementary
fixed-frequency limit in
Section~\ref{sec:fixedlevel}.

\begin{figure}[t]
\centering
\includegraphics[width=0.72\textwidth]{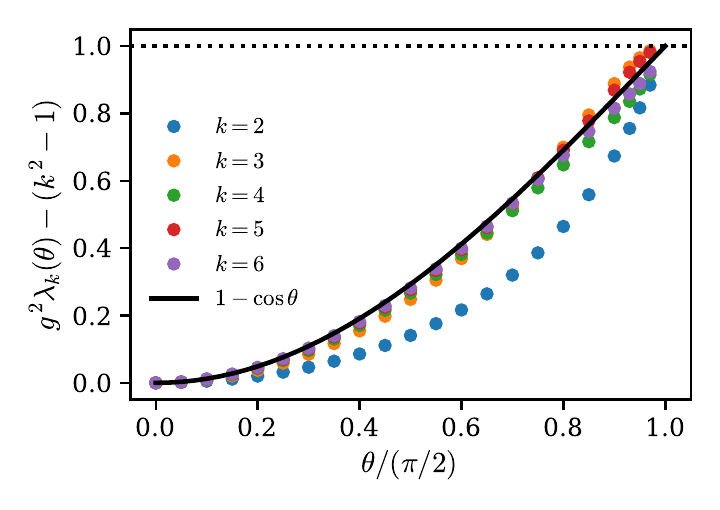}
\caption{Evolution of the constrained Hessian eigenvalues relative to the thermal spectrum $k^2-1$ along $a=e^{\ii\theta}$. The solid line represents the asymptotic expression Eq.~\eqref{eq:asympt}, while the dotted line indicates the value $1$ at $\theta=\pi/2$, corresponding to the exact P\"oschl--Teller spectrum $k^2$.}
\label{fig:flow}
\end{figure}

Numerical computation of the low-lying spectrum for Eq.~\eqref{eq:constrained} was performed along the path $a=e^{\ii\theta}$ using the Fourier discretization method detailed in Appendix~\ref{app:numerics}, with results tabulated in table~\ref{tab:flow}. The two vanishing modes discussed in Section~\ref{sec:factor} are recovered within the specified numerical precision. The nonzero eigenvalues appear in degenerate pairs, which holds exactly for all $\Rea a>0$, as shown in Section~\ref{sec:fixedlevel}. At the resolved angles they are, in addition, real and increase monotonically from $k^2-1$ toward $k^2$. Neither property is used below. In the context of a complex symmetric Hessian, eigenvalue signs define a Morse index only for real cases. However, the factorization in Eq.~\eqref{eq:factor} retains the essential data for the Gaussian integration. Fig.~\ref{fig:flow} illustrates the deviation $g^2\lambda_k-(k^2-1)$ alongside the asymptotic prediction of Eq.~\eqref{eq:asympt}. Higher-order levels demonstrate close agreement with $1-\cos\theta$ across the interval, while the $k=2$ level exhibits the most gradual convergence. As $\theta\to\pi/2$, the potential develops two localized sharp features with widths proportional to $\pi/2-\theta$, and therefore demands increased numerical resolution.

Eigenvalues vary along the orbit despite each configuration being related to the thermal saddle by a M\"obius transformation that preserves both action and measure. A similar phenomenon occurs for real gauge copies where $a=e^s$. In that regime, the operator is self-adjoint and real, with $c_a=\cosh s$, and $f_{e^s}$ represents a physical state identical to the thermal saddle. Nonetheless, at $s=1$, the primary nonzero eigenvalue is approximately 5\% lower than $3/g^2$, with higher modes also shifted downward. The Hessian spectrum for the Liouville variable is therefore gauge-dependent. This dependency is clarified by Eq.~\eqref{eq:geneig}, in the sense that while the quadratic form $(\varepsilon,(\partial_\tau^4+\partial_\tau^2)\varepsilon)$ remains invariant across the orbit, the flat bilinear form $(\mathcal D_a\varepsilon,\mathcal D_a\varepsilon)=(\varepsilon,\mathcal G_a\varepsilon)$ used to define eigenvalues depends on the base point. The gauge-invariant quantity is the complete one-loop prefactor, which integrates the determinant with the zero mode volume and the constraint norm.

\subsection{The boundary of the domain}\label{sec:endpoint}

As $a\to\ii$, the multiplier vanishes and the
differential expression of the Hessian becomes
\begin{equation}
g^2H_\ii=-\partial_\tau^2+\frac{2}{\cos^2\tau}.
\end{equation}
The potential has inverse-square singularities
at $\tau=\pm\pi/2$, which divide the thermal circle
into two intervals. Near either singularity,
writing $x=\tau\mp\pi/2$, we find two possible
asymptotic behaviors, $\psi\sim x^2$ and
$\psi\sim x^{-1}$. Only the former is square
integrable. Since the coefficient of the
inverse-square potential is $2>3/4$, both
singular endpoints are of limit-point type.
The operator on each interval is therefore
essentially self-adjoint, and no additional
boundary conditions are required at the singular
endpoints \cite{ReedSimon}. The self-adjoint
operator on the circle is the direct sum of
the operators on the two intervals.

On each interval, we recognize the
P\"oschl--Teller problem
\begin{equation}
-\psi''+\ell(\ell+1)\sec^2\tau\,\psi=E\psi,
\qquad \ell=1.
\end{equation}
The eigenfunctions on $|\tau|<\pi/2$ are
proportional to
$\cos^{\ell+1}\tau\,C_n^{(\ell+1)}(\sin\tau)$,
where $C_n^{(\ell+1)}$ are Gegenbauer polynomials
\cite{PoschlTeller}. The corresponding
eigenvalues are $E=(n+\ell+1)^2=(n+2)^2$,
with $n\geq0$. Since the two intervals are
related by a translation by $\pi$, we obtain
the spectrum
\begin{equation}
g^2\lambda_k=k^2,\qquad k\geq2,
\quad\text{with multiplicity two}.
\label{eq:PT}
\end{equation}
The same differential expression arises in
Appendix~C of Ref.~\cite{BAK2}, where a regularized
operator on an interval of length $\pi$ governs
the Gaussian fluctuations of the finite-temperature
Liouville saddle.

The spectrum \eqref{eq:PT} agrees with the
leading terms of Eq.~\eqref{eq:asympt} as
$\theta\to\pi/2$ and with the numerical results
in Table~\ref{tab:flow}. Since we have not
established a uniform remainder estimate in
Eq.~\eqref{eq:asympt} as $a\to\ii$, this
agreement is only a consistency check.
We prove the convergence of each fixed
eigenvalue pair in Section~\ref{sec:fixedlevel}.

One should distinguish the domain of the
self-adjoint P\"oschl--Teller operator from the
constrained fluctuation spaces at $\Rea a>0$.
For example, consider its ground state
$\psi_L=\cos^2\tau$ on $|\tau|<\pi/2$, extended
by zero on the other interval. We have
\begin{equation}
(w_\ii,\psi_L)
=\ii\int_{-\pi/2}^{\pi/2}\cos\tau\,\dd\tau
=2\ii\neq0.
\end{equation}
The same profile supported on both intervals,
on the other hand, satisfies the formal
limiting constraint because the contributions
from the two intervals cancel. Thus, not all
eigenfunctions of the endpoint operator obey
the formal constraint. This observation alone
does not rule out strong or norm resolvent
convergence after a suitable identification
of the operator spaces. In our Fourier analysis
we only focus on the convergence of each fixed eigenvalue
pair.

The zero modes and the constraint vector
also become singular as $a\to\ii$. From
Eq.~\eqref{eq:zeromodes}, we obtain
\begin{equation}
\xi_1=\sec\tau,\qquad
\xi_2=-2\ii\tan\tau,\qquad
w_\ii=\ii\sec\tau.
\end{equation}
All three functions behave as
$(\tau\mp\pi/2)^{-1}$ near the poles and
are therefore no longer in $L^2(S^1)$.
Nevertheless, we may define their bilinear
norms by analytic continuation from
$\Rea a>0$. Taking $c_a\to0$ in
Eq.~\eqref{eq:gram}, we find
\begin{equation}
(w_\ii,w_\ii)_{\rm reg}=0,\qquad
(\xi_1,\xi_1)_{\rm reg}=0,\qquad
(\xi_2,\xi_2)_{\rm reg}=8\pi.
\label{eq:endnorms}
\end{equation}
The same values follow from Hadamard finite-part
integration, using
$\mathrm{Fp}\int\sec^2\tau\,\dd\tau=0$
and
$\mathrm{Fp}\int\tan^2\tau\,\dd\tau=-2\pi$.

Although the bilinear norms of $w_a$ and
$\xi_1$ both vanish in the limit, their ratio
remains finite:
\begin{equation}
\lim_{a\to\ii}
\frac{(\xi_1,\xi_1)}{(w_a,w_a)}
=\lim_{a\to\ii}\frac{1}{1+c_a}=1.
\end{equation}
If one instead evaluates the two norms
separately at the singular configuration,
one encounters an indeterminate ratio.
We therefore keep the common analytic
continuation when computing the one-loop
prefactor, rather than assigning independent
regularized values to its individual factors.

\subsection{The endpoint limit at a fixed level}\label{sec:fixedlevel}

We now establish the convergence of each fixed eigenvalue
pair to the P\"oschl--Teller spectrum \eqref{eq:PT} by
reducing the generalized eigenvalue problem to two
independent half-line Fourier systems. We denote the
dimensionless eigenvalue by $E=g^2\lambda$ and define
\begin{equation}
\psi_a=c_a-d_a\cos\tau,\qquad
d_a=\frac{a-a^{-1}}{2}.
\end{equation}
Recall that $\psi_a=e^{-\sigma_a}$ and
$c_a^2-d_a^2=1$. Since $\sigma_a=-\log\psi_a$,
we have
\begin{equation}
(\sigma_a')^2-\sigma_a''
=\frac{\psi_a''}{\psi_a}.
\end{equation}
Using $\psi_a''=c_a-\psi_a$, we find that the
metric operator simplifies to
\begin{equation}
\mathcal G_a
=-\partial_\tau^2-1+\frac{c_a}{\psi_a}.
\label{eq:Gsimple}
\end{equation}

Let $\mathcal A=-\partial_\tau^2$. The generalized
eigenvalue problem \eqref{eq:geneig} becomes
\begin{equation}
\mathcal A(\mathcal A-1)\varepsilon
=E\left(\mathcal A-1+\frac{c_a}{\psi_a}\right)
\varepsilon.
\end{equation}
For $E\neq0$, rearranging this equation and multiplying
by $\psi_a$ gives
\begin{equation}
\psi_a(\mathcal A-1)(\mathcal A-E)\varepsilon
=Ec_a\,\varepsilon.
\label{eq:fourierpencil}
\end{equation}

The invariance under
$\varepsilon\to\varepsilon+t\psi_a$ allows us to
set the mean Fourier coefficient to zero,
$\varepsilon_0=0$, since the mean of $\psi_a$ is
$c_a$ and $\Rea c_a>0$ for $\Rea a>0$.
Expanding
\begin{equation}
\varepsilon(\tau)
=\sum_{n\in\mathbb Z}\varepsilon_n e^{\ii n\tau},
\qquad
F_n(E)=(n^2-1)(n^2-E),
\end{equation}
we obtain the three-term recurrence
\begin{equation}
c_aF_n(E)\varepsilon_n
-\frac{d_a}{2}F_{n-1}(E)\varepsilon_{n-1}
-\frac{d_a}{2}F_{n+1}(E)\varepsilon_{n+1}
=Ec_a\varepsilon_n.
\end{equation}
Since $F_{\pm1}(E)=0$ for all $E$, the equations
for the positive Fourier tail ($n\geq2$) and the
negative Fourier tail ($n\leq-2$) decouple and are
identical under $n\to-n$. The $n=0$ equation is
satisfied automatically, while the $n=\pm1$
equations determine the remaining low-frequency
coefficients,
\begin{equation}
\varepsilon_{\pm1}
=-\frac{d_aF_2(E)}{2Ec_a}\varepsilon_{\pm2}.
\end{equation}
Thus, for $Ec_a\neq0$, the low-frequency
coefficients are uniquely determined by the two
Fourier tails. Conversely, an eigenvector with
vanishing high-frequency components must be
trivial in the quotient by $\psi_a$.

For a single Fourier tail, let
$D=\mathrm{diag}(n^2)_{n\geq2}$ and let $T$
be the half-line matrix with entries $\tfrac12$
on its two off-diagonals. Multiplication by
$\psi_a$, restricted to the tail, is represented
by the operator
\begin{equation}
B_a=c_aI-d_aT.
\end{equation}
Setting $y=(D-I)\varepsilon_{\rm high}$, we
rewrite Eq.~\eqref{eq:fourierpencil} as
\begin{equation}
B_a(D-EI)y=Ec_a(D-I)^{-1}y.
\end{equation}
Multiplying by $B_a^{-1}$ and rearranging, we
obtain the compact-operator eigenvalue problem
\begin{equation}
K_*y=E^{-1}y,\qquad
K_*=D^{-1}\big(I+c_aB_a^{-1}(D-I)^{-1}\big).
\label{eq:Kstar}
\end{equation}
For each fixed $\Rea a>0$, this reduction is
reversible for nonzero eigenvalues. Indeed, a
nonzero eigenvector of $K_*$ belongs to the
domain of $D$, and
$\varepsilon_{\rm high}=(D-I)^{-1}y$ has the
regularity required by the original fourth-order eigenvalue equation. The remaining Fourier coefficients are then reconstructed from the $n=\pm1$ equations.

The invertibility of $B_a$ follows from the fact
that the spectrum of $T$ is contained in $[-1,1]$. The spectrum of $B_a$ is therefore contained in the line segment joining $c_a-d_a=a^{-1}$ and $c_a+d_a=a$, which lies entirely in the open right half-plane for $\Rea a>0$.

We can obtain the inverse of $B_a$ explicitly
by solving the corresponding discrete Green's
function equation. Indexing the Fourier tail
by $j=n-1\geq1$, the Green's function satisfies
\begin{equation}
c_aG_{j\ell}
-\frac{d_a}{2}(G_{j-1,\ell}+G_{j+1,\ell})
=\delta_{j\ell},
\qquad G_{0\ell}=0.
\end{equation}
Away from the source, the homogeneous recurrence
admits solutions proportional to $r^j$, where
\begin{equation}
c_a-\frac{d_a}{2}(r+r^{-1})=0.
\end{equation}
Using $c_a^2-d_a^2=1$, we identify the root
with magnitude less than one,
\begin{equation}
r_a=\frac{a-1}{a+1},\qquad |r_a|<1.
\end{equation}
The full-line Green's function is
$r_a^{|j-\ell|}$. Subtracting the contribution
of an image source at $-\ell$ to impose the
boundary condition at $j=0$, we obtain
\begin{equation}
\big(B_a^{-1}\big)_{j\ell}
=r_a^{|j-\ell|}-r_a^{j+\ell}.
\label{eq:Binv}
\end{equation}
This expression can also be verified directly
by multiplication with $B_a$. Since $|r_a|<1$,
every matrix element satisfies
\begin{equation}
\left|\big(B_a^{-1}\big)_{j\ell}\right|\leq2.
\end{equation}
Although the operator norm of $B_a^{-1}$ need
not remain bounded as $a\to\ii$, this uniform
bound on its matrix elements is sufficient
for our purposes.

From Eq.~\eqref{eq:Kstar}, we have
\begin{equation}
K_*-D^{-1}
=c_aD^{-1}B_a^{-1}(D-I)^{-1}.
\end{equation}
Using the bound on the matrix elements of
$B_a^{-1}$, we obtain the Hilbert--Schmidt estimate
\begin{equation}
\big\|K_*-D^{-1}\big\|_{\rm HS}
\leq
2|c_a|
\left(
\sum_{n\geq2}n^{-4}
\sum_{m\geq2}(m^2-1)^{-2}
\right)^{1/2}.
\end{equation}
Both sums converge, and consequently
\begin{equation}
\lim_{\substack{a\to\ii\\\Rea a>0}}
\big\|K_*-D^{-1}\big\|_{\rm HS}=0.
\end{equation}
Since convergence in Hilbert--Schmidt norm
implies convergence in operator norm, we can
now establish the fixed-level spectral limit.

For $\Rea a>0$, the nonzero dimensionless
eigenvalues of the constrained problem
\eqref{eq:constrained} are the reciprocals
of the nonzero eigenvalues of $K_*$. The
two Fourier tails are exchanged by
$\tau\to-\tau$ and give identical spectral
problems. Thus, each eigenvalue of the
single-tail problem contributes twice to
the full spectrum, with its algebraic
multiplicity doubled.

The limiting compact operator $D^{-1}$ has
simple nonzero eigenvalues $1/k^2$,
$k\geq2$. Let $\gamma_k$ be a sufficiently
small contour enclosing $1/k^2$ but no other
point of the spectrum of $D^{-1}$. The
corresponding Riesz projection is
\begin{equation}
\mathcal P_k(a)
=\frac{1}{2\pi\ii}
\oint_{\gamma_k}
(zI-K_*)^{-1}\,\dd z.
\end{equation}
Operator-norm convergence of $K_*$ to
$D^{-1}$ implies convergence of the associated
Riesz projections. In particular, the rank
of $\mathcal P_k(a)$ is still equal to one for $a$
sufficiently close to $\ii$. Hence, for
each fixed $k\geq2$, precisely one eigenvalue
of $K_*$, counted with algebraic multiplicity,
converges to $1/k^2$ on each Fourier tail.
Taking the reciprocals and restoring the
factor of $g^2$, we obtain
\begin{equation}
\lim_{\substack{a\to\ii\\\Rea a>0}}
g^2\lambda_k(a)=k^2,
\qquad k\geq2.
\end{equation}
Each limiting level is approached by two eigenvalues, one from each Fourier tail. This establishes the convergence to
Eq.~\eqref{eq:PT} on a level-by-level basis.

We can also determine the rate at which each level approaches its limiting value. Writing
\begin{equation}
K_*=D^{-1}+\Delta K_a,\qquad
\Delta K_a=c_aD^{-1}B_a^{-1}(D-I)^{-1},
\end{equation}
we have $\|\Delta K_a\|_{\rm HS}=O(|c_a|)$. Since $1/k^2$ is an isolated simple eigenvalue of $D^{-1}$ on a single Fourier tail,
first-order perturbation theory gives
\begin{equation}
\kappa_k(a)
=\frac{1}{k^2}
+\frac{c_a(B_a^{-1})_{jj}}{k^2(k^2-1)}
+O_k(|c_a|^2),
\qquad j=k-1,
\end{equation}
where $\kappa_k(a)$ denotes the corresponding
eigenvalue of $K_*$. From Eq.~\eqref{eq:Binv},
we have
\begin{equation}
(B_a^{-1})_{jj}=1-r_a^{2j}.
\end{equation}
Moreover, the identity
\begin{equation}
r_a^2=\frac{c_a-1}{c_a+1}
\end{equation}
implies that, for fixed $j$,
\begin{equation}
1-r_a^{2j}=1-(-1)^j+O_j(|c_a|)
\end{equation}
as $c_a\to0$. We therefore obtain
\begin{equation}
\kappa_k(a)
=\frac{1}{k^2}
+\frac{1-(-1)^{k-1}}{k^2(k^2-1)}c_a
+O_k(|c_a|^2).
\end{equation}
Taking the reciprocal and using
$g^2\lambda_k=\kappa_k^{-1}$ yields
\begin{equation}
g^2\lambda_k
=k^2-\frac{k^2}{k^2-1}
\Big(1-(-1)^{k-1}\Big)c_a
+O_k(|c_a|^2).
\label{eq:endpointasympt}
\end{equation}
In particular,
\begin{equation}
g^2\lambda_k=
\begin{cases}
\displaystyle
k^2-\frac{2k^2}{k^2-1}c_a+O_k(|c_a|^2),
& k\ \text{even},\\[6pt]
k^2+O_k(|c_a|^2),
& k\ \text{odd}.
\end{cases}
\end{equation}
Thus, the even levels approach $k^2$ linearly
in $c_a$, whereas the linear correction vanishes for the odd levels. This explains the faster convergence of the $k=3,5$ levels observed in Table~\ref{tab:flow}. Neither reality nor monotonicity of the spectrum throughout the parameter domain is required for this argument.

Finally, one should distinguish the
operator-norm convergence of the auxiliary compact operator $K_*$ from convergence of the original constrained Hessian. As discussed
in Section~\ref{sec:endpoint}, the domain of the endpoint P\"oschl--Teller operator contains eigenfunctions that do not satisfy the formal limiting constraint. Furthermore, the constraint vector and the two gauge zero
modes do not belong to $L^2(S^1)$ at $a=\ii$. The transformations relating the Fourier representation of the eigenvalue problem to the original constrained
Hessian need not remain regular in this limit. Our argument therefore establishes convergence of each fixed eigenvalue pair without assuming strong or norm resolvent convergence of the original operators.
\begin{figure}[t]
\centering
\includegraphics[width=0.75\textwidth]
{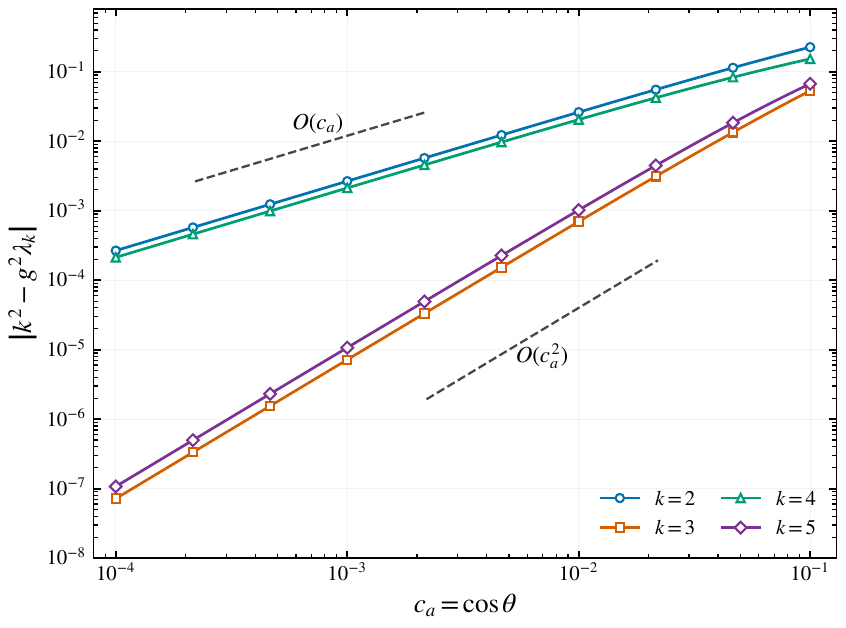}
\caption{Convergence of the fixed-level eigenvalues
to the P\"oschl--Teller spectrum as $c_a\to0^+$. The dashed lines indicate the reference scaling
behaviors $O(c_a)$ and $O(c_a^2)$. The numerical results confirm the linear convergence
of even levels and the quadratic convergence of odd levels, consistent with Eq.~\eqref{eq:endpointasympt}.
The eigenvalues are computed using the half-line
Fourier representation \eqref{eq:Kstar}.}
\label{fig:endpointconvergence}
\end{figure}

\section{The one-loop prefactor along the orbit}\label{sec:oneloop}

\subsection{Collective coordinates}
We proceed to construct the one-loop component associated with the $\sigma_a$ orbit, employing the conventional collective-coordinate methodology for addressing zero modes \cite{GervaisSakita,Coleman} in conjunction with the measure defined in Eq.~\eqref{eq:measure}. The local geometry surrounding the orbit is represented via group coordinates $\alpha^0, \alpha^1, \alpha^2$ corresponding to $X_0, X_1, X_2$, complemented by a fluctuation $\eta$ oriented transversely to said orbit. This integration process comprises three distinct parts.

The first part involves integration over the orbit itself. The rotational coordinate exclusively shifts $\phi_0$, such that $\delta\phi_0=2\,\dd\alpha^0$, whereas $\alpha^1$ and $\alpha^2$ displace $\sigma$ along the directions of $\xi_1$ and $\xi_2$. Utilizing an orthonormal basis for the subspace spanned by $\xi_{1,2}$, the flat measure $\mathcal D\sigma$ constrained to these orientations is expressed as $(\det G_a)^{1/2}\,\dd\alpha^1\dd\alpha^2$, where $G_a$ represents the overlap matrix of the zero modes $(\xi_i,\xi_j)$. This represents the metric induced by the flat measure onto the orbit, specifically the moduli-space metric pertaining to the collective coordinates, with $(\det G_a)^{1/2}$ serving as the Jacobian for the zero modes. In finite-dimensional contexts, $G_a$ is identified as the Gram matrix of the $\xi_i$ vectors. Thus, the measure on the orbit is $2(\det G_a)^{1/2}\,\dd^3\alpha$. In the vicinity of any reference point, the $\alpha^j$ parameters function as canonical group coordinates. Thus, $\dd^3\alpha$ corresponds to the Haar measure, the integral of which cancels out the $\mathrm{vol}\,\PSL(2,\mathbb R)$ term in Eq.~\eqref{eq:Z}, leaving a constant that does not depend on the specific base point.

The second part addresses the delta function associated with the constraint. Close to $\sigma_a$, the expansion $\cC[\sigma_a+\delta\sigma]-2\pi=(w_a,\delta\sigma)+O(\delta\sigma^2)$ holds. By expressing the $\delta\sigma$ component parallel to $w_a$ as $t\,w_a/(w_a,w_a)^{1/2}$, the delta function is reformulated as $\delta\big((w_a,w_a)^{1/2}t\big)=(w_a,w_a)^{-1/2}\delta(t)$, thereby confining the residual fluctuations to the subspace $T_a$.

The last part involves the Gaussian integration of fluctuations within $T_a$ that are orthogonal to the zero modes. Given the quadratic structure $\frac12(\eta,H_a\eta)$, this yields $(\detp H_a)^{-1/2}$, where $\detp$ stands for the zeta-regularized determinant defined on $T_a$ following the exclusion of the two zero modes \cite{RaySinger,Hawking}. By incorporating these three components with the factor $e^{-S[\sigma_a]}=e^{\pi/g^2}$, the contribution of the orbit evaluated at the reference point $\sigma_a$ is determined to be
\begin{equation}
Z_{\text{1-loop}}=\cN'\,e^{\pi/g^2}\,Q(a)^{1/2},\qquad Q(a)=\frac{\det G_a}{(w_a,w_a)\,\detp H_a},\label{eq:Q}
\end{equation}
where $\cN'$ entails the various numerical factors and remains invariant with respect to $a$. The coupling parameter $g$ enters the final result exclusively through $\detp H_a$, whereas both $(w_a,w_a)$ and $\det G_a$ are independent of the coupling constant.

Several conventions governing Eq.~\eqref{eq:Q} are established as follows. We utilize the real basis $X_0,X_1,X_2$ of $\mathfrak{sl}(2, \mathbb R)$ as generators, with $\dd^3\alpha$ representing the Haar measure normalized via these canonical coordinates. Under the transformation $X_j\to\kappa_jX_j$, $\det G_a$ scales by $\kappa_1^2\kappa_2^2$, the rotation Jacobian by $\kappa_0$, and the Haar measure by $(\kappa_0\kappa_1\kappa_2)^{-1}$. Hence, only their collective product remains physically relevant, rendering $Q$ a normalized prefactor rather than an absolute observable, since the absolute normalization is absorbed into $\cN'$ alongside the measure constant from Eq.~\eqref{eq:measure}. This construction follows standard procedures on the real slice. For a complex image $f_a$, the integration contour and the real gauge directions are the images under $M_a$ of those at the thermal saddle. Adopting a fixed complex basis of generators is valid provided the Haar factor and orientation undergo simultaneous continuation. For the full three-generator contraction, this is ensured by the property $\det\mathrm{Ad}_M=1$ for $M\in\PSL(2,\mathbb C)$. Alternatively, one may perform calculations for real $a>0$ and continue the resulting ratio, thereby avoiding the assignment of a real delta function to complex arguments. Similarly, the real Gaussian associated with the $\varepsilon$ variable in Section~\ref{sec:factor} is interpreted following the fixing or quotienting of the three real null directions on the image cycle. Finally, for the domain $\Rea a>0$, neither $\det G_a=16\pi^2c_a/(1+c_a)^2$ nor $(w_a,w_a)=2\pi c_a$ vanishes. The branch for $Q(a)^{1/2}$ is selected to be positive at $a=1$ and is continued through the simply connected region $\Rea a>0$, with the orientation of the Gaussian cycle transported accordingly.

\subsection{The determinant}\label{sec:det}
The primary objective is to establish a rigorous interpretation of the determinants. We utilize zeta-regularization, defined by $\detp H=\exp(-\zeta_H'(0))$, where $\zeta_H(s)=\sum_j\lambda_j^{-s}$ sums the non-zero eigenvalues according to their algebraic multiplicity and is determined via meromorphic continuation from the half-plane $\Rea s>\tfrac12$. In the case of real, positive $a$, the operators are self-adjoint and possess real non-zero eigenvalues.\footnote{For real \(a>0\), we define the complex power of each nonzero eigenvalue \(\lambda\) using the branch
\(-\pi+\epsilon<\arg\lambda<\pi+\epsilon\), with \(0<\epsilon\ll1\).
This places the cut just below the negative real axis. Positive
eigenvalues have argument zero, while the single negative eigenvalue
of the unconstrained fluctuation operator has argument \(+\pi\) and
contributes a minus sign to its reduced determinant.} For complex $a$, where eigenvalues may become complex or change order, local spectral cuts are avoided by defining complex-$a$ determinants through a relative Fredholm determinant on a fixed domain. This construction, detailed at the conclusion of this subsection, ensures the holomorphic continuation of real-$a$ zeta determinants across the region $\Rea a>0$, which is consistent with the thimble-based Gaussian integration discussed in Section~\ref{sec:fluct}. The determinant ratios within this framework can be expressed as products for numerical computation. By ordering non-zero eigenvalues $\lambda_j(a)$ by their real parts, Eq.~\eqref{eq:asympt} demonstrates that the ratio $\lambda_j(a)/\lambda_j(1)$ approaches one at a rate of $j^{-2}$, which guarantees the absolute convergence of $\prod_j\lambda_j(a)/\lambda_j(1)$. Thus, the difference $\zeta_{H_a}(s)-\zeta_{H_1}(s)$ is analytic at $s=0$ with a derivative equal to $-\sum_j\log\big(\lambda_j(a)/\lambda_j(1)\big)$. Because $\zeta_{H_a}(0)=\zeta_{H_1}(0)$ is subsequently verified, this product represents $\detp H_a/\detp H_1$, and it is the quantity evaluated numerically in Appendix~\ref{app:numerics}.

For the sake of simplicity, we introduce operators that do not contain the coupling constant. So, we define $L_a=g^2H_a=-\partial_\tau^2+V_a$ and characterize $\Pi_au=u-w_a(w_a,u)/(w_a,w_a)$ as the bilinear projection onto $T_a$. Given the smoothness of $V_a$ and $w_a$ on the circle for $\Rea a>0$, we define the following mappings.
\begin{equation}
L_a:H^2_{\rm per}\subset L^2(S^1)\to L^2(S^1),\qquad K_a=\Pi_aL_a\Pi_a:H^2_{\rm per}\cap T_a\subset T_a\to T_a,
\end{equation}
where $H^2_{\rm per}$ is the periodic Sobolev space and $T_a$ forms the closed subspace of $L^2(S^1)$ orthogonal to $w_a$. The continuation is facilitated by the boundedness of $\Pi_a$ on $L^2(S^1)$ and its preservation of $H^2_{\rm per}$, which keeps the domain invariant relative to $a$. This configuration is distinct from the self-adjoint P\"oschl--Teller operator domain at $a=\ii$ discussed in Section~\ref{sec:endpoint}. Applying $\Pi_a$ to Eq.~\eqref{eq:constrained} eliminates the multiplier, identifying the spectrum of $K_a$ as the constrained spectrum of $g^2H_a$, such that $\detp(g^2H_a)=\detp K_a$. Utilizing $d_a=(a-a^{-1})/2$ alongside $c_a$ ensures $c_a^2-d_a^2=1$ and $\Theta_a=a(c_a-d_a\cos\tau)$. The constraint condition and zero modes from Eq.~\eqref{eq:zeromodes} are expressed as
\begin{equation}
w_a=\frac1{c_a-d_a\cos\tau},\qquad \xi_1=\frac{c_a\cos\tau-d_a}{c_a-d_a\cos\tau},\qquad \xi_2=-\frac{2\sin\tau}{c_a-d_a\cos\tau}.\label{eq:cd}
\end{equation}
From Section~\ref{sec:fluct}, the zero mode derivation yields $g^2H_a\xi=-\dot c\,w_a$, with $\dot c$ representing the variation of $c_a$ under the subgroup generating $\xi$. It is important to note that dilatation changes $c_a$ by $d_a$, whereas for the $X_2$-generated subgroup, the multiplier $c(t)=c_a\cosh2t$ has a vanishing first variation at $f_a$, leading to
\begin{equation}
L_a\xi_1=-d_a\,w_a,\qquad L_a\xi_2=0.\label{eq:Lxi}
\end{equation}
Thus, $\xi_2$ is a zero mode for the unconstrained $L_a$, while $\xi_1$ only plays the role of a zero mode for the constrained $K_a$. These relations, combined with the zero mode count from Section~\ref{sec:factor}, form the primary inputs for the subsequent calculations.

The initial stage of the derivation connects the constrained and unconstrained determinants. Assuming $a$ is real and positive, the operators are self-adjoint. By introducing a large positive constant $\Lambda$ and defining $e_a=w_a/(w_a,w_a)^{1/2}$, we can decompose periodic functions into the span of $e_a$ and $T_a$. In this basis, $L_a+\Lambda$ assumes a block structure
\begin{equation}
L_a+\Lambda=\begin{pmatrix}\alpha+\Lambda&b^{\mathsf T}\\ b&K_a+\Lambda\end{pmatrix},\qquad \alpha=(e_a,L_ae_a),\qquad b=\Pi_aL_ae_a.
\end{equation}
\begin{figure}[t]
\centering
\includegraphics[width=\textwidth]{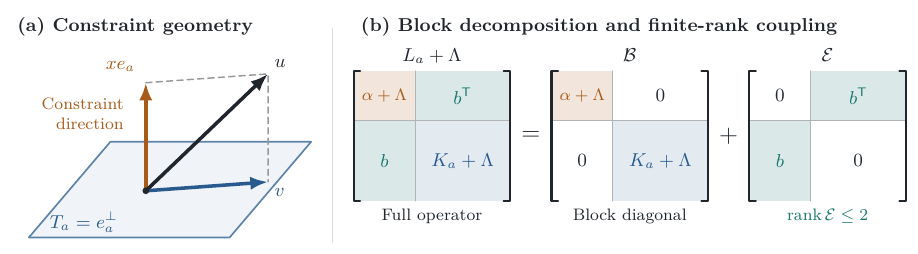}
\caption{Decomposition of the fluctuation space
and the corresponding Hessian.
(a) The normalized constraint vector $e_a$ defines the normal direction, while $T_a$ is the tangent space of the constraint surface.
The geometry is shown for real $a>0$.
(b) Decomposition of $L_a+\Lambda$ into the block-diagonal operator $\mathcal B$ and the finite-rank smoothing operator $\mathcal E$.
Since the image of $\mathcal E$ is contained
in $\mathrm{span}\{e_a,b\}$, the Fredholm
determinant reduces to a finite-dimensional
calculation.}
\label{fig:schur_complement}
\end{figure}
The decomposition of the fluctuation space and the corresponding block structure of the Hessian are illustrated in Fig.~\ref{fig:schur_complement}. The block-diagonal component $\mathcal B$ has a determinant $(\alpha+\Lambda)\det(K_a+\Lambda)$. The difference between $L_a+\Lambda$ and $\mathcal B$ is a rank (at most) 2 operator $\mathcal E$ with a smooth kernel. For finite-rank smoothing perturbations, the ratio of zeta-regularized determinants is equivalent to the Fredholm determinant\footnote{In the context of a trace-class operator \(A\) acting upon a Hilbert space, the Fredholm determinant is defined by the product \({\det}_{\rm F}(1+A)=\prod_j(1+\mu_j)\), in which \(\mu_j\) denotes the eigenvalues associated with \(A\). An alternative representation is given by the identity \({\det}_{\rm F}(1+A)=\exp\mathrm{Tr}\log(1+A)\). Due to the condition \(\sum_j|\mu_j|<\infty\), the convergence of this product is guaranteed, thereby removing the requirement for regularization. As a result, the quotient of two differential operator determinants, \(\det B/\det B_0\), may be expressed as \({\det}_{\rm F}\big(1+(B-B_0)B_0^{-1}\big)\), provided that the operator \((B-B_0)B_0^{-1}\) belongs to the trace class.} \cite{Forman,KirstenMcKane}
\begin{equation}
\frac{\det(\mathcal B+\mathcal E)}{\det\mathcal B}={\det}_{\rm F}\big(1+\mathcal B^{-1}\mathcal E\big).\label{eq:relative}
\end{equation}
This holds because for sufficiently large $\Lambda$, the operators $\mathcal B+t\mathcal E$ remain positive for $0\le t\le1$. The derivative of $\log\det(\mathcal B+t\mathcal E)$ is the standard trace $\mathrm{Tr}\big((\mathcal B+t\mathcal E)^{-1}\mathcal E\big)$, which is unaffected by regularization due to the finite rank of $\mathcal E$. Evaluating the resulting Fredholm determinant yields
\begin{equation}
\det(L_a+\Lambda)=\det(K_a+\Lambda)\Big[\alpha+\Lambda-\big(b,(K_a+\Lambda)^{-1}b\big)\Big].
\end{equation}
The term in brackets represents the Schur complement of $K_a+\Lambda$, which relates to the diagonal element of the inverse matrix. We, therefore, obtain the Schur-complement identity
\begin{equation}
\det(K_a+\Lambda)=\det(L_a+\Lambda)\,F_a(\Lambda),\qquad F_a(\Lambda)=\frac{\big(w_a,(L_a+\Lambda)^{-1}w_a\big)}{(w_a,w_a)}.\label{eq:projected}
\end{equation}
This identity is valid for all $\Lambda$ via meromorphic continuation, effectively imposing the winding constraint in the continuum through the projection $\Pi_a$.

The second stage involves calculating $\det(L_a+\Lambda)$ as $\Lambda\rightarrow0$, assuming $a \neq 1$. Since $\xi_2$ satisfies $L_au=0$, a second solution $\chi_a$ is derived
\begin{equation}
\chi_a=\frac{(c_a^2+d_a^2)\cos\tau+d_a^2\,\tau\sin\tau-2c_ad_a}{2(c_a-d_a\cos\tau)}.\label{eq:chi}
\end{equation}
This smooth function satisfies specific monodromy conditions
\begin{equation}
\xi_2\chi_a'-\xi_2'\chi_a=1,\qquad \chi_a(\tau+2\pi)=\chi_a(\tau)+\Delta_a\,\xi_2(\tau),\qquad \Delta_a=-\frac{\pi d_a^2}2.\label{eq:monodromy}
\end{equation}
The non-vanishing $\Delta_a$ implies that the periodic kernel of $L_a$ is uniquely spanned by $\xi_2$. The zero eigenvalue is semisimple\footnote{When the zero eigenvalue is semisimple, its algebraic multiplicity equals its geometric multiplicity, meaning there are no nontrivial Jordan blocks (generalized eigenvectors) associated with $\lambda = 0$.}. Applying the periodic Gel'fand--Yaglom formula \cite{GelfandYaglom,Forman,KirstenMcKane,DunneReview}, the determinant is related to the trace of the monodromy matrix $M_\Lambda$
\begin{equation}
\det(L_a+\Lambda)=\mathrm{tr}\,M_\Lambda-2.\label{eq:GY}
\end{equation}
As a normalization check, a constant potential $m^2$ gives $\mathrm{tr}\,M-2=4\sinh^2(\pi m)$, which is the zeta-regularized periodic determinant of $-\partial_\tau^2+m^2$ on the circle of length $2\pi$. This is the convention used for periodic zero modes in Refs.~\cite{KirstenMcKane,BarvinskyNesterov}. At $\Lambda=0$, $\mathrm{tr}\,M_0=2$, reflecting the presence of the zero mode. 

At $\Lambda=0$, we introduce the fundamental
solution matrix
\begin{equation}
Y_0(\tau)=
\begin{pmatrix}
\xi_2 & \chi_a\\
\xi_2' & \chi_a'
\end{pmatrix}.
\end{equation}
By the Wronskian normalization in Eq.~\eqref{eq:monodromy}, we have $\det Y_0=1$.
In the basis defined by these solutions, the monodromy matrix takes the form
\begin{equation}
M_0=
\begin{pmatrix}
1 & \Delta_a\\
0 & 1
\end{pmatrix},
\end{equation}
and hence $\mathrm{tr}\,M_0=2$.

To determine the first-order correction in $\Lambda$, we use variation of parameters. Writing the differential equation
$(L_a+\Lambda)u=0$ as a first-order system,
we find
\begin{equation}
\left.\frac{\partial M_\Lambda}
{\partial\Lambda}\right|_{\Lambda=0}
=M_0\int_{-\pi}^{\pi}\dd\tau\,
Y_0^{-1}
\begin{pmatrix}
0 & 0\\
1 & 0
\end{pmatrix}
Y_0.
\end{equation}
Using the Wronskian normalization once more,
we obtain
\begin{equation}
Y_0^{-1}
\begin{pmatrix}
0 & 0\\
1 & 0
\end{pmatrix}
Y_0
=
\begin{pmatrix}
-\xi_2\chi_a & -\chi_a^2\\
\xi_2^2 & \xi_2\chi_a
\end{pmatrix}.
\end{equation}
Multiplying by $M_0$ and taking the trace, the mixed terms cancel, leaving
\begin{equation}
\left.\frac{\partial}{\partial\Lambda}
\mathrm{tr}\,M_\Lambda\right|_{\Lambda=0}
=\Delta_a\int_{-\pi}^{\pi}\dd\tau\,\xi_2^2
=\Delta_a(\xi_2,\xi_2).
\end{equation}
Since $L_a$ has a simple zero eigenvalue for real $a>0$ with $a\neq1$, we have
\begin{equation}
\det(L_a+\Lambda)
=\Lambda\detp L_a+O(\Lambda^2).
\end{equation}
Combining this expansion with Eq.~\eqref{eq:GY}, we arrive at
\begin{equation}
\detp L_a
=\Delta_a(\xi_2,\xi_2)
=-\frac{4\pi^2d_a^2}{1+c_a}
=-4\pi^2(c_a-1).
\label{eq:detL}
\end{equation}
This result agrees with the McKane--Tarlie formula for reduced determinants with periodic boundary conditions \cite{McKaneTarlie}, see also Refs.~\cite{KirstenMcKane,BarvinskyNesterov}. The negative sign agrees with the single negative eigenvalue of the real unconstrained operator, continuing from the constant mode of the thermal saddle. Note that at $a=1$, $L_1$ possesses two zero modes, and its reduced determinant deviates from the $a \to 1$ limit of this expression.

The third stage expands $F_a(\Lambda)$ near $\Lambda=0$. The pole in the resolvent vanishes in $F_a$ because $w_a$ is orthogonal to $\xi_2$. Defining $R_a$ as the inverse of $L_a$ on the complement of $\xi_2$, we find $F_a(0)=0$ and determine the first-order term
\begin{equation}
F_a(\Lambda)=-\Lambda\,\frac{(\xi_1,\xi_1)}{d_a^2\,(w_a,w_a)}+O(\Lambda^2).
\end{equation}
Combining this with the formula for $\detp L_a$ in the Schur-complement identity yields
\begin{equation}
\det(K_a+\Lambda)=\Lambda^2\,\frac{\pi\,(\xi_1,\xi_1)(\xi_2,\xi_2)}{2\,(w_a,w_a)}+O(\Lambda^3).
\end{equation}
Since $K_a$ has two zero modes, the $\Lambda^2$ coefficient represents its reduced determinant
\begin{equation}
\detp\big(g^2H_a\big)=\detp K_a=\frac\pi2\,\frac{\det G_a}{(w_a,w_a)}=\frac{4\pi^2}{(1+c_a)^2}.\label{eq:detK}
\end{equation}

To extend Eq.~\eqref{eq:detK} to $a\in\mathbb C$ without choosing spectral cuts, we use a fixed domain. Because the domain of $K_a$, defined as $H^2_{\rm per}\cap T_a$, changes with the parameter $a$, the projected operator is extended to the entirety of $H^2_{\rm per}$. This extension incorporates the bilinear projections $P_{w_a}u=w_a(w_a,u)/(w_a,w_a)$ and $P_{\xi,a}$ onto $\mathrm{span}\{\xi_1,\xi_2\}$, where we formulate the latter using the Gram matrix $G_a$.
\begin{equation}
\widehat K_a=\Pi_aL_a\Pi_a+P_{w_a}+P_{\xi,a}:\ H^2_{\rm per}\subset L^2(S^1)\to L^2(S^1).\label{eq:Khat}
\end{equation}
This construction ensures the domain is invariant with respect to $a$. The resulting family is holomorphic for $\Rea a>0$, provided $(w_a,w_a)\neq0$ and $\det G_a\neq0$. Given that $K_a$ is symmetric with respect to the bilinear form, any eigenvectors associated with non-zero eigenvalues are bilinear-orthogonal to $\xi_1,\xi_2$. Consequently, $\widehat K_a$ inherits the non-zero spectrum of $K_a$, augmented by unit eigenvalues corresponding to $w_a$, $\xi_1$, and $\xi_2$. Since the zero eigenvalue of $K_a$ is semisimple with a multiplicity of two (refer to Section~\ref{sec:factor}), $\widehat K_a$ is injective. As a Fredholm operator with zero index, it is necessarily invertible. The operator difference $\widehat K_a-\widehat K_1$ comprises the bounded multiplication operator $V_a-V_1$ and a finite-rank component, while $\widehat K_1^{-1}$ is trace class as an operator on $L^2$, and its map from $L^2$ into $H^2_{\rm per}$ is bounded. We establish the relation
\begin{equation}
\detp K_a=\detp K_1\;{\det}_{\rm F}\Big(1+\big(\widehat K_a-\widehat K_1\big)\widehat K_1^{-1}\Big).\label{eq:fixeddomain}
\end{equation}
For real values of $a>0$, this expression is consistent with the zeta-regularized determinant, a result derived from the variation argument following Eq.~\eqref{eq:relative} applied to the bounded perturbation, where $\mathrm{Tr}\big(\delta\widehat K\,\widehat K^{-1}\big)$ constitutes a standard trace. The right-hand side of Eq.~\eqref{eq:fixeddomain} remains holomorphic and non-vanishing for $\Rea a>0$, maintaining its validity even when non-real eigenvalues undergo reordering or intersect local spectral cuts. Because $4\pi^2/(1+c_a)^2$ is holomorphic in this region and matches the determinant for real $a>0$, Eq.~\eqref{eq:detK} is valid for all $\Rea a>0$. Notably, the count of zero modes is preserved throughout this continuation, contrasting with the behavior of $L_a$ near $a=1$. The ordinary differential equation analysis in Appendix~\ref{app:numerics} provides direct verification of Eq.~\eqref{eq:detK} for $a\in\mathbb C$, including the off-axis phase components.

The zeta function at the origin is determined by this same operator. For the smooth Laplace-type operator $L_a$ on the circle, the heat trace lacks a $t^0$ coefficient. Since this property is invariant under smoothing finite-rank modifications, it applies to $\widehat K_a$ as well. Invertibility then dictates that $\zeta_{\widehat K_a}(0)=0$. By excluding the three unit eigenvalues, it follows that
\begin{equation}
\zeta_{K_a}(0)=-3\qquad(\Rea a>0).\label{eq:zeta0}
\end{equation}
This yields the relationship $\detp(K_a/g^2)=g^6\detp K_a$, or equivalently, $\detp H_a=g^6\detp K_a$. Normalization relative to the $a=1$ state results in
\begin{equation}
\begin{aligned}
\frac{\detp H_a}{\detp H_1}&=\frac{4}{(1+c_a)^2},\\
\frac{\detp H_{e^{\ii\theta}}}{\detp H_1}&=\frac4{(1+\cos\theta)^2}.
\end{aligned}\label{eq:detratio}
\end{equation}
As a result, the prefactor $Q(a)$ is shown to be constant over the entire family, with
\begin{equation}
Q(a)=\frac{2}{\pi g^6}=Q(1)\qquad(\Rea a>0).\label{eq:Qconst}
\end{equation}

Adhering to the conventions detailed in Section~\ref{sec:oneloop}, the positive branch of $Q(a)^{1/2}$ established at $a=1$ extends as a uniform positive constant across the simply connected region defined by $\Rea a>0$. In the amplitude \eqref{eq:Q}, $Q^{1/2}$ multiplies an independent normalization $\cN'$, and $Q$ by itself is not an absolute observable. For $a\in \mathbb{R}$, $\sigma_{e^s}$ represents a gauge transformation of the thermal saddle, making the constancy of $Q(a)$ a necessary consistency requirement. The ratio in Eq.~\eqref{eq:detratio} correctly reflects the eigenvalue shift for real gauge copies. The use of the symmetric complex bilinear form is
essential to our holomorphic construction.
Replacing it with a sesquilinear form would introduce dependence on $\bar a$ through complex conjugation. In particular, the Hermitian adjoint $\mathcal D_a^\dagger=-\partial_\tau+\overline{\sigma_a'}$ differs from the transpose
$\mathcal D_a^{\mathsf T}$, and the factorization
\eqref{eq:factor} would no longer hold in general.

We would like to mention that the factorization \eqref{eq:factor} also has an exact finite-dimensional counterpart, which checks the $a$-dependence in Eq.~\eqref{eq:detratio} without zeta regularization. On an odd Fourier grid of $N\ge5$ points, with the bilinear form replaced by the trapezoidal rule $(\cdot,\cdot)_N$, let $\lambda_j(a)$ be the nonzero eigenvalues of the discretized generalized problem $P_N\varepsilon=\lambda\,\mathcal G_{a,N}\varepsilon$ modulo $\psi_{a,N}$, where $P_N$ and $\mathcal G_{a,N}$ discretize $\partial_\tau^4+\partial_\tau^2$ and $\mathcal G_a$. Appendix~\ref{app:discrete} shows that
\begin{equation}
\frac{\prod_{\lambda_j\neq0}\lambda_j(a)}{\prod_{\lambda_j\neq0}\lambda_j(1)}=\frac{\det G_{a,N}}{2\pi\,(w_{a,N},w_{a,N})_N},\label{eq:discreteid}
\end{equation}
where $G_{a,N}$ is the Gram matrix of the discrete zero modes. The identity is exact at every resolution under nondegeneracy conditions that exclude the isotropic point $3c_a^2=1$, where $(\psi_a,\psi_a)=0$. As in the continuum, the $a$-dependence enters only through $\det G_a/(w_a,w_a)$, and the factor $(\psi_a,\psi_a)$ cancels. The right-hand side is a trapezoidal quadrature and converges spectrally to $4/(1+c_a)^2$ as $N\to\infty$. Independently, the values of $Q(a)/Q(1)$ obtained from the discretized constrained Hessian are listed in table~\ref{tab:Q} and match Eq.~\eqref{eq:Qconst} to within $10^{-5}$.

\subsection{The limit \texorpdfstring{$\theta\to\pi/2$}{theta to pi/2} and the P\"oschl--Teller operator}\label{sec:ptlimit}
In the limit where $\theta \to \pi/2$, the right-hand side of Eq. \eqref{eq:detratio} approaches $4$, while Eq. \eqref{eq:detK} goes to $4\pi^2$. This limiting value of $\detp(g^2H_a)$ within the family is designated as the continued reduced determinant. It should be noted that the derivation presented in Section~\ref{sec:det} excludes the specific point $a=\ii$. This exclusion arises because $(w_a,w_a)$ and $(\xi_1,\xi_1)$ vanish at this coordinates, and the potential $V_a$ exhibits singularity on the real axis. One must distinguish this continued reduced determinant from the determinant associated with the self-adjoint P\"oschl--Teller operator discussed in Section~\ref{sec:endpoint}, as the latter operates on a distinct functional space and remains both unconstrained and invertible. Nevertheless, numerical comparisons between the two are possible. At the thermal saddle point, the $g^2H_1$ spectrum is characterized by $k^2-1$ for $k\ge2$, with a multiplicity of two for each eigenvalue. By utilizing the expansion
\begin{equation}
(k^2-1)^{-s}=k^{-2s}\Big(1-s\log\big(1-k^{-2}\big)+O(s^2)\Big)
\end{equation}
and applying the telescoping product $\prod_{k=2}^{K}(1-k^{-2})=(K+1)/(2K)$, which implies $\sum_{k\ge2}\log(1-k^{-2})=-\log2$, one arrives at the following expression for the zeta function
\begin{equation}
\zeta_{\rm th}(s)=2\sum_{k\ge2}(k^2-1)^{-s}=2\big(\zeta_R(2s)-1\big)+2s\log2+O(s^2),\label{eq:zetath}
\end{equation}
where $\zeta_R$ denotes the Riemann zeta function. Given that $\zeta_R(0)=-1/2$ and $\zeta_R'(0)=-\tfrac12\log2\pi$, it follows that $\zeta_{\rm th}(0)=-3$ and $\zeta_{\rm th}'(0)=-2\log\pi$. Hence $\detp(g^2H_1)=\pi^2$, consistent with Eq. \eqref{eq:detK} evaluated at $a=1$. For the self-adjoint P\"oschl--Teller operator $g^2H_{\rm PT}=-\partial_\tau^2+2\sec^2\tau$, the spectrum follows Eq. \eqref{eq:PT}, yielding $\zeta_{\rm PT}(s)=2(\zeta_R(2s)-1)$, $\zeta_{\rm PT}(0)=-3$, and $\det(g^2H_{\rm PT})=e^{-4\zeta_R'(0)}=4\pi^2$. The resulting ratio of these determinants is $4$, matching the limit found in Eq. \eqref{eq:detratio}. Because $\zeta_{\rm PT}(0)=\zeta_{\rm th}(0)$, this ratio remains invariant regardless of operator normalization and corresponds to the absolutely convergent product
\begin{equation}
\prod_{k\ge2}\Big(\frac{k^2}{k^2-1}\Big)^2=\bigg(\prod_{k\ge2}\Big(1-\frac1{k^2}\Big)\bigg)^{-2}=4.
\end{equation}

The equality of the limiting determinants is
weaker than the convergence of individual eigenvalues shown in Section~\ref{sec:fixedlevel}. The latter shows that each fixed nonzero eigenvalue pair of the constrained Hessian converges to the
corresponding P\"oschl--Teller level in Eq.~\eqref{eq:PT}.
Nevertheless, spectral convergence does not by itself warrant the convergence of the underlying operators. In particular, as discussed in Section~\ref{sec:endpoint}, the natural self-adjoint domain of the P\"oschl--Teller operator contains eigenfunctions that do not satisfy the formal
limiting winding constraint. Furthermore, the constraint vector and the gauge zero modes do not belong to $L^2(S^1)$ at $a=\ii$. 

For the semiclassical path integral, however,
the construction of a constrained Liouville Hessian directly at $a=\ii$ is unnecessary. The configuration $f_\ii$ remains regular in
projective coordinates, and its Gaussian integration cycle is the image of the thermal Gaussian cycle under a M\"obius map.
The singularity of the Liouville representation does not obstruct this construction. The one-loop prefactor for the canonical contribution at the proposed saddle is accordingly defined by the limit of $Q(a)^{1/2}$ along the family. According to Eq. \eqref{eq:Qconst}, this value matches the prefactor of the thermal saddle and is both positive and real. Regarding the components of Eq. \eqref{eq:Q}, this limit integrates the vanishing norm of the constraint with the vanishing norm of $\xi_1$ via their finite ratio, while simultaneously relating the determinant to the finite norm of $\xi_2$.

Furthermore, these findings have implications for the enumeration of saddles. The singular Liouville saddle (and its conjugate) $\sigma_{\pm\ii}$ and the thermal saddle all occupy the same $\PSL(2,\mathbb C)$ orbit. Within the gauge defined by Eq. \eqref{eq:gauge}, all three correspond to the identical point $f_{\rm th}$ in the holomorphic quotient. In what follows, we aim to calculate the Picard--Lefschetz intersection numbers on explicit holomorphic gauge slices. 

\section{Thimble decomposition and the intersection number of \texorpdfstring{$\sigma_G$}{sigma\_G}}\label{sec:PL}

We now determine the role of $\sigma_G$ and the other complex critical points in the decomposition of $Z$ into Lefschetz thimbles. Unlike the analytic continuation of Liouville correlators \cite{HMW}, where no critical point maximizes $|e^{-S}|$ on the real cycle and complex, multivalued configurations must be included, here the real cycle contains the thermal saddle as the global maximum of $|e^{-S}|$, and every complex critical point lies at least as high. Following Refs.~\cite{BDSSUlong,TanizakiKoike}, we apply finite-dimensional Picard--Lefschetz theory \cite{Pham,WittenCS,WittenNewLook} on a holomorphic gauge slice (Section~\ref{sec:slice}). The height bound (Sections~\ref{sec:bound} and~\ref{sec:critset}) then fixes the intersection numbers of all smooth critical points (Section~\ref{sec:intnumbers}). The stronger statement that the real cycle is homologous to a single thimble also requires the completeness assumption of Section~\ref{sec:slice}.

\subsection{Thimbles on a holomorphic gauge slice}\label{sec:slice}

We first specify the ambient space. We take the space of smooth immersed loops $f:S^1\to\CP$, restricted to the open subset in which $f(0)$ and $f(\pm\pi/2)$ are distinct, and to the connected component containing the real degree-one loops. These choices need not contain the same higher covers. In the full space of immersions, the normalized tangent lift of a $k$-fold great circle traces $k$ turns in $UT(S^2)\simeq\mathrm{SO}(3)$ and has class $k$ mod $2$, so the component of the real loops already excludes even covers, and even covers also have singular configurations with vanishing $f'$ in the gauge slice $Y_3$. Odd covers admitted by this subset obey the height exclusion derived below. 

Consider a gauge slice $Y$ determined by three holomorphic constraints $\chi_j(f)=0$ that remain real for real loops, assuming $Y$ intersects each $\PSL(2,\mathbb R)$ orbit of real degree-one loops exactly once. The three-point gauge $Y_3$ defined by Eq.~\eqref{eq:gauge} is one such example, as $\PSL(2,\mathbb R)$ acts simply transitively on positively ordered triples within $\mathbb{RP}^1$. The Faddeev--Popov method transforms Eq.~\eqref{eq:Z} into
\begin{equation}
Z=\int_{\Gamma_Y}\Omega_Y,\qquad \Gamma_Y=\Gamma_{\mathbb R}\cap Y,\qquad \Omega_Y=e^{-S}\,\mathcal D\mu\;\delta(\chi)\,\Delta_{\rm FP},\label{eq:ZY}
\end{equation}
where $\Gamma_{\mathbb R}$ denotes the manifold of real degree-one loops and $\Delta_{\rm FP}=\det\big(\delta\chi_j/\delta\alpha^k\big)$ represents the determinant of variations along the generators $X_0$, $X_1$, and $X_2$. On the real integration cycle, the product $\delta(\chi)\Delta_{\rm FP}$ restricts the integration to the gauge slice and accounts for the Jacobian associated with the elimination of the gauge directions. On the complexification $Y_{\mathbb C}$, $\Omega_Y$ is defined by contracting the holomorphic form $e^{-S}\mathcal D\mu$ with the three generators, restricted to $Y_{\mathbb C}$, which recovers Eq.~\eqref{eq:ZY} on $\Gamma_Y$. The form $\Omega_Y$ stays being holomorphic on $Y_{\mathbb C}$ provided $\Delta_{\rm FP}\neq0$, indicating the slice is transverse to $\PSL(2,\mathbb C)$ orbits. Because $S$ is $\PSL(2,\mathbb C)$-invariant, its differential vanishes in orbit directions, so at transverse points, these directions and $TY_{\mathbb C}$ collectively span the tangent space. Hence, the critical points of $S|_Y$ correspond to the intersections of $Y_{\mathbb C}$ with the critical orbits of $S$.

Defining the height $h=-\Rea S$, so that $|e^{-S}|=e^{h}$, the thimble $J_\rho$ for a nondegenerate critical point $\rho$ of $S|_Y$ comprises the set of points accessible from $\rho$ via the downward gradient flow of $h$ relative to a K\"ahler metric on $Y_{\mathbb C}$. Conversely, the dual cycle $K_\rho$ consists of points reached by upward flow. For slices defined by real conditions, such as $Y_3$, a K\"ahler metric $g$ is selected so that complex conjugation $f\mapsto\bar f$ acts as an isometry. On the images $M_aY_3$ we use the pushforward metric $(M_a^{-1})^*g$, for which $M_a\colon Y_3\to M_aY_3$ is an isometry. Along flow lines, $\Ima S$ remains constant while $h$ varies monotonically. For each nondegenerate critical point $\rho$ we define the oriented intersection number
\begin{equation}
n_\rho=\langle\Gamma_Y,K_\rho\rangle,\label{eq:nrho}
\end{equation}
where $\langle\cdot,\cdot\rangle$ denotes the intersection pairing \cite{Pham,WittenCS}. When $K_\rho$ and $\Gamma_Y$ intersect transversely
at finitely many points, the intersection number in Eq.~\eqref{eq:nrho} can be computed directly without assuming completeness of the thimble decomposition. Given that all elements of $K_\rho$ excluding $\rho$ itself are characterized by $h>h(\rho)$, the requirement that $h(\rho)\ge\sup_{\Gamma_Y}h$ ensures these elements remain external to $\Gamma_Y$, leading to the inclusion
\begin{equation}
K_\rho\cap\Gamma_Y\subset\{\rho\}\cap\Gamma_Y.\label{eq:Kbound}
\end{equation}
It follows that $n_\rho$ vanishes for any critical point located outside $\Gamma_Y$. Utilizing this fact requires determining the maximum value of $h$ on the real cycle alongside the $h$ values for every complex critical point. The Stokes phenomena modify the intersection numbers induced by the metric  exclusively come from flow lines that connect a pair of critical points.

In general, the integration cycle in Picard--Lefschetz theory is treated as a specific union of thimbles, which we refer to as the completeness assumption in our case here. It asserts that, in the relative homology in which $\int\Omega_Y$ converges, the integration cycle decomposes as
\begin{equation}
[\Gamma_Y]=\sum_\rho n_\rho\,[J_\rho],\label{eq:PLdecomp}
\end{equation}
where the sum runs over the critical points and $n_\rho$ is given by Eq.~\eqref{eq:nrho}.

For finite-dimensional systems, Eq.~\eqref{eq:PLdecomp} represents a established theorem \cite{Pham,WittenCS}, which is contingent upon certain criteria. The critical points must be isolated and non-degenerate, and the homology must be defined relative to ``good regions'' in which $h<-T$ for large $T$, and behavior at infinity must be sufficiently tame to guarantee flow completeness. No such theorem is available for the infinite-dimensional and noncompact manifold $Y_{\mathbb C}$, where only a conjectural framework for exponential integrals has been proposed \cite{KSHolomorphicFloer}. Under the completeness assumption, the contributions arising from configurations where $f'$ vanishes, degenerations of the projective normalization,
or other noncompact ends of the complexified field space are excluded. Establishing completeness would therefore require control of the gradient flows and the relative homology in these regions. Finitely many critical orbits, a lower bound on the action, and one-loop exactness of the integral cannot by themselves exclude such contributions. A proof would require a nonlinear regularization, which goes beyond the scope of this paper. We only address quadratic fluctuations using a finite-dimensional identity in Appendix~\ref{app:discrete}.

\subsection{A bound on the real cycle}\label{sec:bound}

We recall that the domain of the real cycle, the action is constrained from below by its magnitude at the thermal saddle point,
\begin{equation}
\int_{-\pi}^{\pi}\dd\tau\,\Sch\Big(\tan\frac\phi2,\tau\Big)\le\pi,\qquad\text{implying}\qquad S[\phi]\ge-\frac\pi{g^2},\label{eq:bound}
\end{equation}
applicable to any real $\phi$ satisfying $\phi'>0$ and the periodicity condition $\phi(\tau+2\pi)=\phi(\tau)+2\pi$. The lower bound is reached exclusively when $\tan(\phi/2)$ forms a $\PSL(2,\mathbb R)$ transformation of $\tan(\tau/2)$. This follows from the Schwarzian inequality on the circle \cite{Tabachnikov}, cf. Ref.~\cite{Losev} for the real minimization problem in the probabilistic setting. It reflects the energy positivity associated with the $\mathrm{Diff}(S^1)/\PSL(2,\mathbb R)$ coadjoint orbit \cite{WittenCoadjoint}. Defining $U=\tfrac12\Sch(\tan(\phi/2),\tau)$, one introduces the functions
\begin{equation}
y_1=\frac{\sin(\phi/2)}{\sqrt{\phi'}},\qquad y_2=\frac{\cos(\phi/2)}{\sqrt{\phi'}}
\end{equation}
which possess a constant Wronskian $y_1'y_2-y_1y_2'=\tfrac12$ and a quotient $y_1/y_2=\tan(\phi/2)$. As a consequence, these functions satisfy Hill's equation $y''+Uy=0$. Given that $\phi$ advances by $2\pi$ per period, $y_j$ are antiperiodic, $y_j(\tau+2\pi)=-y_j(\tau)$, and $y_2$ vanishes exactly once in each interval. According to the oscillation theorem for Hill's equation \cite{MagnusWinkler}, antiperiodic eigenvalues of $-\partial_\tau^2-U$ are ordered as $\lambda'_1\le\lambda'_2<\lambda'_3\le\cdots$, where eigenfunctions for $\lambda'_{2m+1}$ and $\lambda'_{2m+2}$ exhibit $2m+1$ zeros per period. The single zero of $y_2$ identifies the zero eigenvalue as either $\lambda'_1$ or $\lambda'_2$, that is to say that the two-dimensional nature of the eigenspace implies $\lambda'_1=\lambda'_2=0$. Thus, $-\partial_\tau^2-U$ is a non-negative operator for antiperiodic functions. Summing the quadratic forms evaluated at $\cos(\tau/2)$ and $\sin(\tau/2)$ yields $\int\dd\tau\,(\tfrac14-U)\ge0$, recovering Eq.~\eqref{eq:bound}. Minimization occurs only if both test functions are zero modes, implying $U=\tfrac14$ and $\Sch(\tan(\phi/2),\tau)=\Sch(\tan(\tau/2),\tau)$. This indicates the functions are related by a M\"obius transformation, which remains real and orientation-preserving due to the functions' reality and degree-one property.

Expressed via the Liouville variable, Eq.~\eqref{eq:bound} asserts that $\tfrac12\int\dd\tau\,(\sigma'^2-e^{2\sigma})\ge-\pi$ for any real periodic $\sigma$ where $\cC[\sigma]=2\pi$. Equality is restricted to the real gauge equivalents $\sigma_{e^s}$ discussed in Section~\ref{sec:orbit} and their translations $\sigma_{e^s}(\tau-\tau_0)$. On the gauge-fixed real cycle, the relation
\begin{equation}
\sup_{\Gamma_Y}h=\frac\pi{g^2}
\end{equation}
holds, where the supremum is realized solely by the thermal orbit representative $f_{\rm th}$.

\subsection{The complex critical points}\label{sec:critset}

The initial objective is the categorization of all critical points within the complex loop space. The equation of motion for the Schwarzian action is simply given by $\partial_\tau\text{Sch}(f,\tau)=0$. For any loop possessing a non-vanishing derivative, a tangent vector is represented by $\delta f=\varepsilon f'$ utilizing a periodic function $\varepsilon$. Under such variation, $\delta\text{Sch}=\varepsilon\,\text{Sch}'+2\varepsilon'\text{Sch}+\varepsilon'''$, which integrates to $-\int d\tau\,\varepsilon\,\text{Sch}'$. Therefore, a critical loop satisfies $\text{Sch}(f,\tau)=2U$ for some constant $U \in \mathbb{C}$, where $f$ constitutes the ratio of two independent solutions to $y''+Uy=0$. When $U\neq0$, this yields $f=M\cdot e^{2i\sqrt U\tau}$ for $M\in\text{PSL}(2,\mathbb C)$, a form that is periodic exclusively when $2\sqrt U=k$ for some nonzero integer $k$. Conversely, $U=0$ produces the aperiodic loop $f=M\cdot\tau$. Given that $e^{ik\tau}$ is a M\"obius transformation of $\tan(k\tau/2)$, these critical points are organized into the following orbits:
\begin{equation}
\mathcal O_k=\text{PSL}(2,\mathbb C)\cdot\tan\frac{k\tau}2,\qquad S\big|_{\mathcal O_k}=-\frac{\pi k^2}{g^2},\qquad h\big|_{\mathcal O_k}=\frac{\pi k^2}{g^2},\qquad k=1,2,3,\dots.\label{eq:Ok}
\end{equation}
The $\mathcal O_1$ orbit encompasses the thermal saddle, its associated real gauge copies, the $f_a$ family, the proposed saddle $f_i$ along with its partner $f_{-i}$, and the orientation-reversed loop $f_{-1}=-\tan(\tau/2)$. Each element therein shares $h=\pi/g^2$, whereas orbits characterized by $k\ge2$ exhibit $h>\pi/g^2$. For $k>1$, the quadratic operator transverse to the orbit, in reparametrization variables, is $\partial_\tau^4+k^2\partial_\tau^2$, with kernel spanned by $1,\cos k\tau,\sin k\tau$. These critical points are therefore nondegenerate wherever the slice is transverse to the orbit, as for $k=1$ in Eq.~\eqref{eq:factor}.

\begin{figure}[t]
\centering
\includegraphics[width=0.62\textwidth]{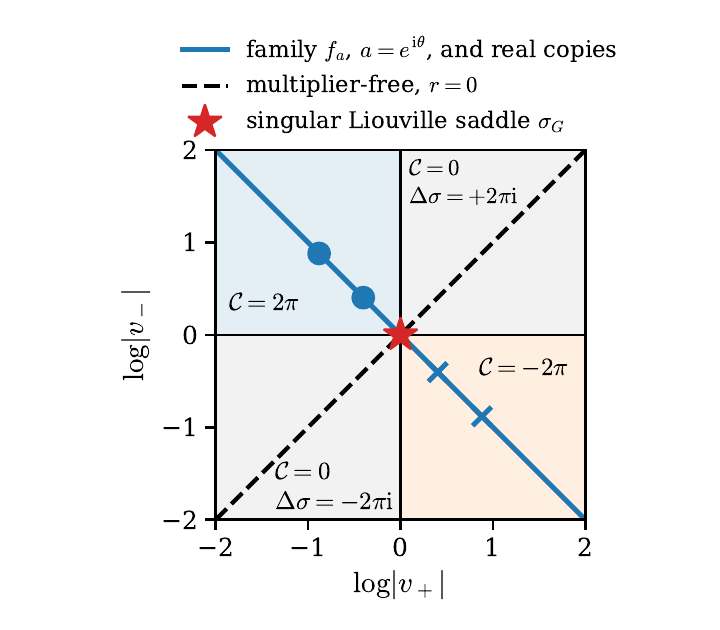}
\caption{The four sectors of the critical quadric from Eq.~\eqref{eq:quadric}, categorized by the moduli of roots $v_\pm$ of $pv^2+rv+q$, including the winding $\mathcal{C}$ from Eq.~\eqref{eq:Cregions} and the circular change $\Delta\sigma$. The physical critical set $U_+$ occupies the upper left quadrant, while $U_-$ is in the lower right. The $a=e^{i\theta}$ family, with $|v_+|=\tan(\theta/2)$ and $|v_-|=\cot(\theta/2)$, traverses the antidiagonal from the thermal saddle $f_{\rm th}$ ($\theta\to0$) to the orientation reversal $f_{-1}$ ($\theta\to\pi$). The dots stand for $\theta=\pi/4,3\pi/8$ and crosses denote $\theta=5\pi/8,3\pi/4$, matching Fig.~\ref{fig:poles}. Real gauge copies of $f_{\rm th}$, where $q=\bar p$, also reside on the $U_+$ antidiagonal. Multiplier-free solutions ($r=0$) are located on the diagonal. The singular Liouville saddle (star) sits at the corner defined by Eq.~\eqref{eq:corner}, where the four sectors and two lines intersect.}
\label{fig:regions}
\end{figure}

In terms of the Liouville variable, this critical set exhibits a configuration that elucidates the singular properties of $\sigma_G$. Defining $e^{i\phi}=(1+if)/(1-if)$, the action of $\text{PSL}(2,\mathbb C)$ via M\"obius transformations extends to $e^{i\phi}$. For the expression $e^{i\phi}=(\alpha v+\beta)/(\gamma v+\delta)$, where $v=e^{i\tau}$ and $\alpha\delta-\beta\gamma=1$, it follows that $\phi'=v/\big((\alpha v+\beta)(\gamma v+\delta)\big)$. Thus, every element in $\mathcal O_1$ satisfies
\begin{equation}
e^{-\sigma}=\frac1{\phi'}=r+p\,e^{i\tau}+q\,e^{-i\tau},\qquad r^2-4pq=1,\label{eq:quadric}
\end{equation}
with the parameters $r=\alpha\delta+\beta\gamma$, $p=\alpha\gamma$, and $q=\beta\delta$. The $X_0$ rotations introduce a phase to $e^{i\phi}$, keeping $(r,p,q)$ invariant while shifting $\phi_0$. Real gauge copies of the thermal saddle correspond to $q=\bar p$ and $r=(1+4|p|^2)^{1/2}$. The $f_a$ family is defined by $r=c_a$ and $p=q=-d_a/2$, while the singular Liouville saddle is identified by $r=0$ and $p=q=-i/2$. Setting $P=e^{-\sigma}$, one derives $P''=r-P$ and $P'^2=r^2-1-(P-r)^2$, leading to the equation of motion
\begin{equation}
\sigma''+e^{2\sigma}=\frac{P'^2-PP''+1}{P^2}=r\,e^{\sigma},\qquad g^2\mu=-r.\label{eq:mur}
\end{equation}
The multiplier corresponds to the coordinate $r$ on the quadric defined in Eq.~\eqref{eq:quadric}, which is consistent with Eq.~\eqref{eq:mua}. The winding numbers are determined through the residue theorem. For $p\neq0$, the roots of $pv^2+rv+q$ are $v_\pm=(-r\pm1)/(2p)$, with residues of $1/(pv^2+rv+q)$ at $v_\pm$ being $\pm1$. We define $n_\pm$ as unity if $|v_\pm|<1$ and zero otherwise, so that
\begin{equation}
\mathcal{C}=\oint\frac{dv}{i\,(pv^2+rv+q)}=2\pi\,(n_+-n_-),\label{eq:Cregions}
\end{equation}
the curve $\tau\mapsto\phi'$ possesses a winding number of $1-n_+-n_-$ around the origin, implying that periodicity of $\sigma$ requires $n_++n_-=1$. The quadric is consequently partitioned into four distinct sectors, as shown in Fig.~\ref{fig:regions}. In $U_+$, where $(n_+,n_-)=(1,0)$, the field $\sigma$ is periodic with $\mathcal{C}=2\pi$. This sector represents the total set of constrained critical points from Section~\ref{sec:liouville}. The sector $U_-=U_++i\pi$, defined by $(0,1)$, also features a periodic field but with $\mathcal{C}=-2\pi$. In the $(1,1)$ and $(0,0)$ sectors, winding is absent and $\sigma$ undergoes a shift of $\mp2\pi i$ per cycle. These areas contain the multiplier-free solutions $e^\sigma=i\sec(\tau-iy)$ noted in Section~\ref{sec:liouville}, forming the curve $r=0$, $pq=-\tfrac14$. The boundaries of these four sectors intersect where both roots reside on the unit circle
\begin{equation}
|v_+|=|v_-|=1\iff \text{Re}\,r=0,\qquad q=-\bar p,\qquad 4|p|^2=1+|r|^2,\label{eq:corner}
\end{equation}
representing the image of the $\text{Re}\,a=0$ line of the family, including its $\tau$-shifted images. The singular Liouville saddle is the specific point in this junction point or \emph {corner} where $r=0$. It represents the unique location, modulo $\tau$-shifts, where the physical critical set $U_+$ boundary meets the multiplier-free curve. Consequently, $\sigma_G$ acts simultaneously as the limit for constrained critical points (winding $1$), their orientation reversals (winding $-1$), and multiplier-free solutions (winding $0$). Therefore, in the context of Liouville theory, $\sigma_G$ sits at a corner of the domain of the Liouville variable. This representation also yields copies $U_++2\pi in$ of the constrained set, maintaining identical actions and mapping to the same loops $f$.

\subsection{Intersection numbers}\label{sec:intnumbers}

We learned in Section~\ref{sec:bound} and from Eq.~\eqref{eq:Ok} that every stationary point satisfies $h\ge\pi/g^2=\sup_{\Gamma_Y}h$. Equation~\eqref{eq:Kbound} implies that $n_\rho=0$ for all critical points situated away from the real cycle, while $f_{\rm th}$ is the unique critical point located on $\Gamma_Y$. At this point, the tangent space of $\Gamma_Y$ corresponds to the domain of real fluctuations perpendicular to the gauge orbit. The positive definiteness of the Hessian on these fluctuations is established by the spectrum $(n^2-1)/g^2\ge3/g^2$ for $|n|\ge2$ from Section~\ref{sec:fluct}, indicating that $h$ attains a nondegenerate maximum on $\Gamma_Y$ at $f_{\rm th}$. Given that complex conjugation acts as a metric isometry and the Hessian remains real and positive definite on $T_{f_{\rm th}}\Gamma_Y$, the descending and ascending directions of $h$ at $f_{\rm th}$ are $T_{f_{\rm th}}\Gamma_Y$ and $\ii\,T_{f_{\rm th}}\Gamma_Y$, respectively. Thus, in the vicinity of $f_{\rm th}$, the cycle $K_{f_{\rm th}}$ is tangent to $\ii\,T_{f_{\rm th}}\Gamma_Y$ and intersects $\Gamma_Y$ transversally only at $f_{\rm th}$, and by Eq.~\eqref{eq:Kbound} there are no further intersections. With compatible orientations of the real integration
cycle and the dual thimble, the transverse intersection at the thermal saddle contributes $+1$. Since the height bound excludes any further intersections, we obtain $n_{\rm th}=1$.

\begin{figure}[t]
\centering
\includegraphics[width=\textwidth]{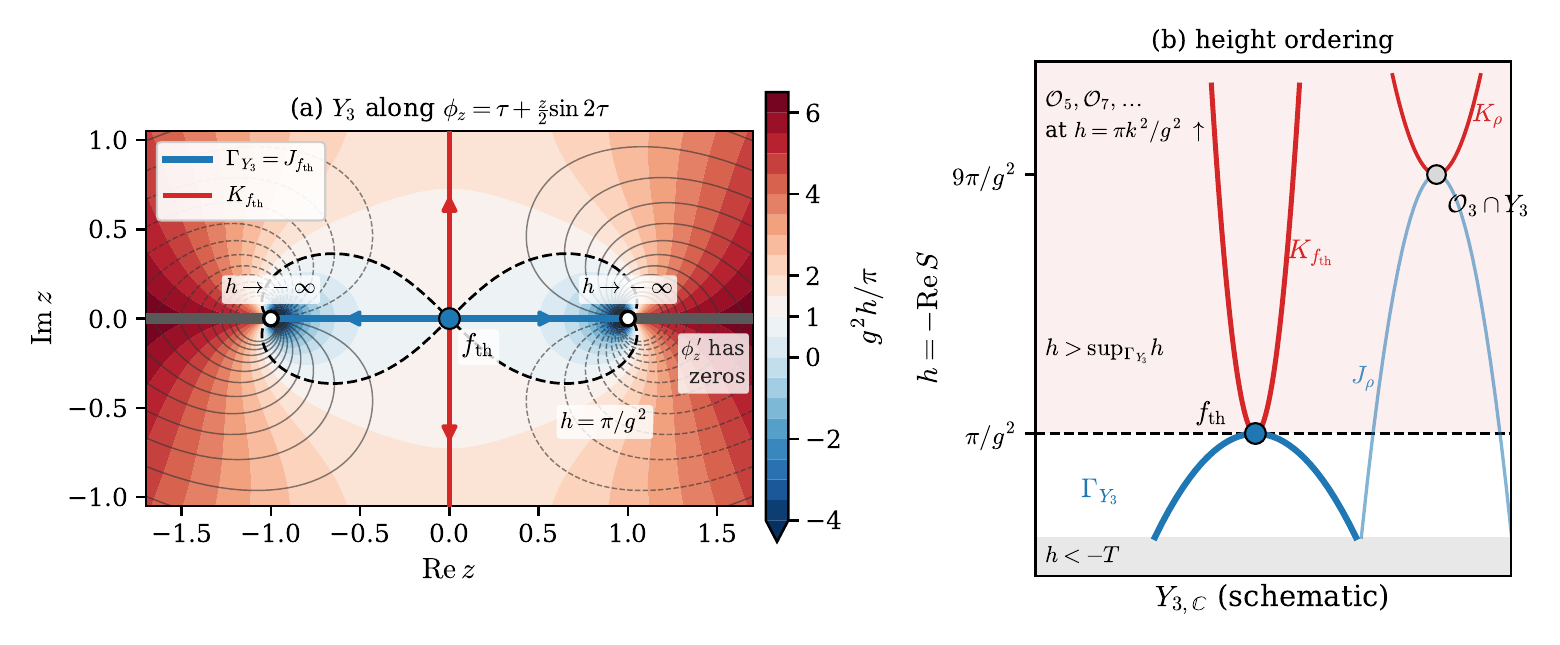}
\caption{Thimble structure at the thermal saddle in the gauge slice $Y_3$. (a) Exact height on the complex line of loops $f=\tan(\phi_z/2)$ with $\phi_z=\tau+\tfrac z2\sin2\tau$, which lies in $Y_{3,\mathbb C}$ for every $z$ and on which $g^2S/\pi=-1-\tfrac{z^2}{2}-4\big(1-(1-z^2)^{-1/2}\big)$. Thin curves are level sets of $\Ima S$, that is, gradient lines of $h$ for the flat metric in $z$. The segment $-1<z<1$ is the intersection with $\Gamma_{Y_3}$. On this contour, $h$ decreases monotonically from its maximum $\pi/g^2$ at $f_{\rm th}$ ($z=0$) to $-\infty$ at $z=\pm1$, where $\phi_z'$ acquires zeros. Within this line the segment is the descending manifold of $f_{\rm th}$, and the ascending direction is the imaginary axis, as in Section~\ref{sec:intnumbers}. Gray rays mark loops on which $\phi_z'$ vanishes somewhere on the circle, which are excluded from the ambient space. The dashed curve is the level set $h=\pi/g^2=\sup_{\Gamma_{Y_3}}h$. The action restricted to this line has two further stationary points at $z=\pm\ii(4^{2/3}-1)^{1/2}\simeq\pm1.23\,\ii$, outside the frame. They are artifacts of the restriction and not critical points of $S$. (b) Schematic of the height ordering behind Eq.~\eqref{eq:Kbound}. The real cycle lies in $h\le\pi/g^2$ and reaches this level only at $f_{\rm th}$, while the ascending cycle $K_\rho$ of every critical point lies in $h\ge h(\rho)\ge\pi/g^2$, so only $K_{f_{\rm th}}$ meets $\Gamma_{Y_3}$. The gray band indicates the region $h<-T$ relative to which homology is defined.}
\label{fig:thimbleline}
\end{figure}

In the infinite-dimensional configuration space of the Schwarzian theory, the argument given above assumes the local existence of the gradient flows near the thermal saddle. This assumption is distinct from the global completeness of the thimble decomposition, which is discussed below. The known one-loop exactness of the Schwarzian integral \cite{StanfordWitten} provides an independent consistency check. In Fig.~\ref{fig:thimbleline} we show the local
intersection geometry on a complex line through $f_{\rm th}$ in $Y_3$, as well as the height bound underlying Eq.~\eqref{eq:Kbound}.

At real coupling, the intersection numbers under consideration remain intact under Stokes phenomena. The fact that $h$ is constant over $\mathcal O_1$ forbids the nonconstant connecting gradient trajectories among copies of equivalent height. Any potential trajectories originating from $\mathcal O_k$ ($k\ge2$) and terminating at $\mathcal O_1$ necessarily proceed from higher to lower heights, forming Stokes rays. These tranjectories affect only the
descending thimbles of critical points with greater $h$, whose intersection numbers vanish. The intersection number associated with $\sigma_G$ depends on the choice of gauge slice and integration cycle. We distinguish
three cases below. 

Over the gauge slice $Y_3$, the intersection between orbit $\mathcal O_1$ and the slice occurs exactly once. Given $f=M\cdot f_{\rm th}$, the unique nature of $M(0)$, $M(1)$, and $M(-1)$ in conjunction with Eq.~\eqref{eq:gauge} forces $M=1$. Consequently, $f_{\rm th}=M_\ii^{-1}\cdot f_\ii$ represents the orbit, a characteristic likewise exhibited by $f_{-\ii}$, $f_{-1}$, the $U_++2\pi\ii n$ images within the Liouville variable, and all additional elements of $\mathcal O_1$. In this specific slice, $\sigma_G$ is denoted by the critical point $f_{\rm th}$ with an intersection number of $1$. While orbits $\mathcal O_k$ for odd $k\ge3$ also cross $Y_3$ due to the fact that $\tan(k\tau/2)$ produces three unique values at $\tau=0,\pm\pi/2$, their respective critical points entail a vanishing intersection number in light of Eq.~\eqref{eq:Kbound}.

\begin{figure}[t]
\centering
\includegraphics[width=0.92\textwidth]{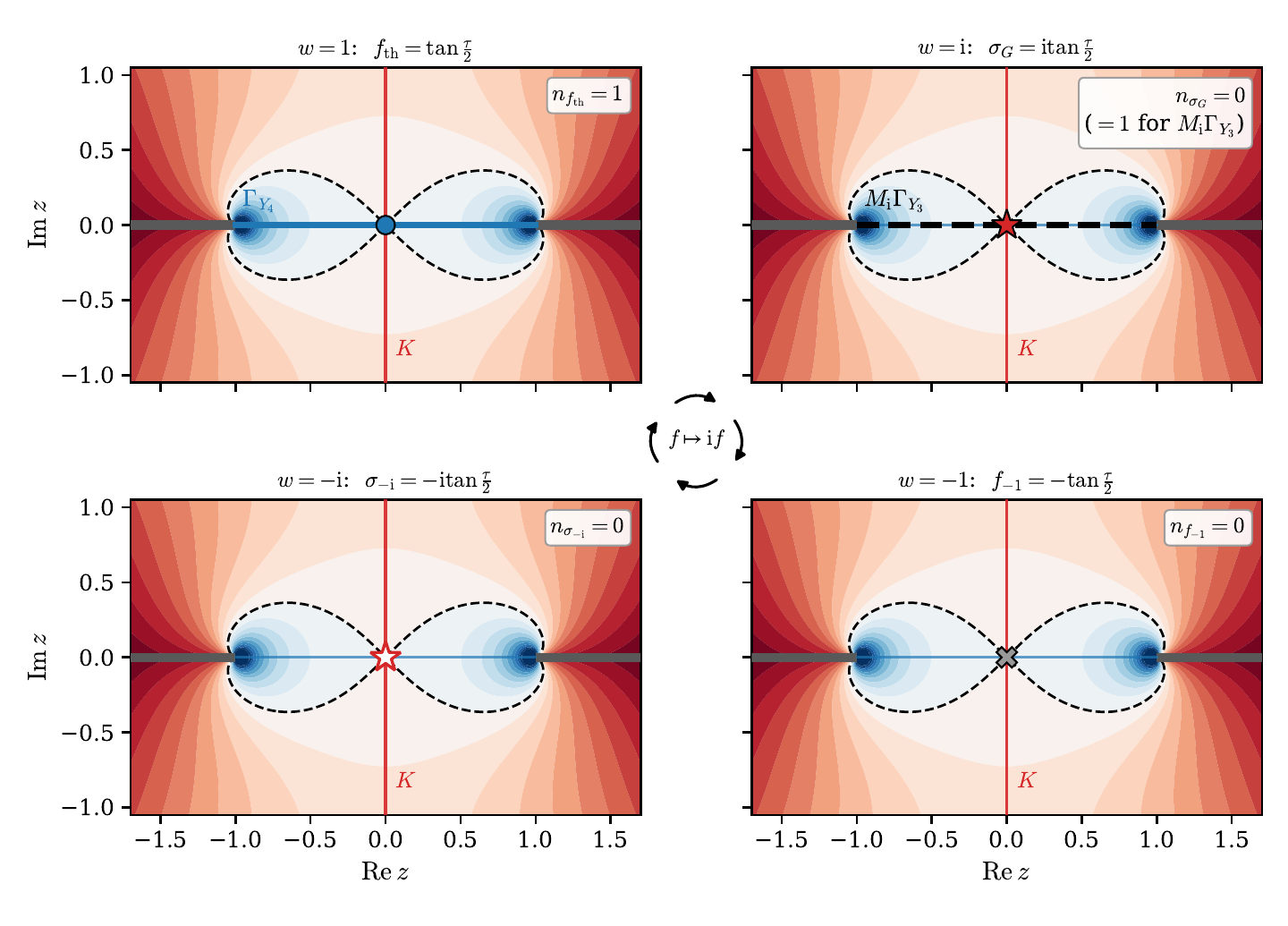}
\caption{The four components $f(0)=0$, $f(\pm\pi/2)=\pm w$, $w^4=1$, of the slice $Y_4$ in Eq.~\eqref{eq:Y4}, each parametrized by the line $f=w\tan(\phi_z/2)$ of Fig.~\ref{fig:thimbleline}(a), with the same coloring. Because $S$ is $\PSL(2,\mathbb C)$-invariant and the metric on each component is the pushforward by $M_w$, the height landscape, the descending segment (blue), and the ascending direction $K$ (red) are identical in all components, and $f\mapsto\ii f$ maps each component to the next one clockwise. The critical points are $f_{\rm th}$, $\sigma_G$, $f_{-1}$, and $\sigma_{-\ii}$. The real cycle lies only in the $w=1$ component, which gives the coefficients of Eq.~\eqref{eq:nY4}. Choosing instead the image cycle $M_\ii\Gamma_{Y_3}$ (dashed) on the $w=\ii$ component gives $n_{\sigma_G}=1$ and $n_{f_{\rm th}}=0$ for the same integral.}
\label{fig:thimbleY4}
\end{figure}

An alternative slice where $\sigma_G$ is treated as an independent critical point is
\begin{equation}
Y_4:\qquad f(0)=0,\qquad f(\tfrac\pi2)+f(-\tfrac\pi2)=0,\qquad f(\tfrac\pi2)^4=1.\label{eq:Y4}
\end{equation}
The final discrete constraint implies that $Y_4$ is composed of four disjoint slices defined by $f(0)=0$ and $f(\pm\pi/2)=\pm w$ for $w^4=1$, each representing a M\"obius transformation $M_wY_3$ of the $Y_3$ gauge. For real, degree-one, orientation-preserving loops, $Y_4$ and $Y_3$ are equivalent. A real loop in $Y_4$ requires $f(\pi/2)=\pm1$, but the value $-1$ alters the cyclic order of $f(-\pi/2)$, $f(0)$, and $f(\pi/2)$, appearing only in orientation-reversed cases. Thus, the real cycle resides in the $w=1$ component. The complexified $Y_4$ intersects $\mathcal O_1$ at four locations, one per component. If $M(0)=0$ and $M(-1)=-M(1)$, then $M$ is diagonal ($M(f)=wf$), and the final constraint implies $w^4=1$. These points are
\begin{equation}
\mathcal O_1\cap Y_4=\{f_w=w\tan(\tau/2)\,|\,w^4=1\}=\{f_{\rm th},\ \sigma_G,\ f_{-1},\ \sigma_{-\ii}\}.
\end{equation}
Evaluating $\delta f=\epsilon^0(1+f^2)+\epsilon^1f+\epsilon^2(1-f^2)$ at $f=0,\pm w$ shows that the Faddeev--Popov determinant at $f_w$ is $\Delta_{\rm FP}=16w^6=16w^2\neq0$. These four points form isolated, nondegenerate, transverse intersections of $S|_{Y_4}$, all characterized by $S=-\pi/g^2$. The transformation $f\mapsto\ii f$ preserves $Y_4$ and $\Omega_{Y_4}$ while cyclically permuting the points according to $f_{\rm th}\to\sigma_G\to f_{-1}\to\sigma_{-\ii}\to f_{\rm th}$. Only $f_{\rm th}$ lies on the real cycle, as $f_{\pm\ii}$ are complex and $f_{-1}$ has a degree of $-1$. The intersection numbers are
\begin{equation}
n_{f_{\rm th}}=1,\qquad n_{\sigma_G}=n_{\sigma_{-\ii}}=n_{f_{-1}}=0.\label{eq:nY4}
\end{equation}
The three zeros follow already from the disconnectedness of $Y_4$, because the components containing $\sigma_{\pm\ii}$ and $f_{-1}$ do not meet the real cycle, so their ascending cycles cannot intersect it, independently of the height argument. They do not express interference between saddles in a single domain. The assignment depends on the integration cycle. In $Y_4$, the image cycle $M_\ii\Gamma_{Y_3}$ on the $w=\ii$ component yields $n_{\sigma_G}=1$ and $n_{f_{\rm th}}=0$ for the same integral. The four components and both choices of cycle are shown in Fig.~\ref{fig:thimbleY4}.

Finally, consider $Y'=M_\ii Y_3=\{f(0)=0,\ f(\pm\pi/2)=\pm\ii\}$, which passes through $\sigma_G$. No real degree-one loop lies in this slice. Since $M_\ii$ is a biholomorphism from $Y_3$ to $Y'$ that maps the integration form, the metric and the orientation of $Y_3$ to those of $Y'$, the integral in Eq.~\eqref{eq:ZY} becomes $Z=\int_{M_\ii\Gamma_{Y_3}}\Omega_{Y'}$ whenever the left-hand side is defined. In this slice, $\sigma_G$ is the unique critical point of $S|_{Y'}$ on $\mathcal O_1$, the regular projective representative $f_\ii$ of the orbit. Using the pushforward metric, its cycles are $J_{\sigma_G}=M_\ii J_{f_{\rm th}}$ and $K_{\sigma_G}=M_\ii K_{f_{\rm th}}$, so that
\begin{equation}
n_{\sigma_G}=\langle M_\ii\Gamma_{Y_3},M_\ii K_{f_{\rm th}}\rangle=\langle\Gamma_{Y_3},K_{f_{\rm th}}\rangle=1.\label{eq:nYprime}
\end{equation}
The orbits $\mathcal O_k$ with odd $k\ge3$ also intersect $Y'$, with coefficient zero by Eq.~\eqref{eq:Kbound} applied to $M_\ii\Gamma_{Y_3}$.

Together, these results fix the intersection numbers \eqref{eq:nrho} of all smooth interior critical points in the three slices. They hold in the ambient space of Section~\ref{sec:PL}, with a K\"ahler metric for which complex conjugation is an isometry on real slices and its pushforward by $M_a$ on $M_aY_3$, and with orientations induced from the real section. In $Y_3$ with the real cycle $\Gamma_{Y_3}$, the thermal saddle has $n_{f_{\rm th}}=1$ and every other critical point, including those on $\mathcal O_k$ with odd $k\ge3$, has $n_\rho=0$. In $Y_4$ with the real cycle on the $w=1$ component, Eq.~\eqref{eq:nY4} holds, and its three zeros follow from disconnectedness alone. In $Y'=M_\ii Y_3$ with the image cycle $M_\ii\Gamma_{Y_3}$, the singular Liouville saddle has $n_{\sigma_G}=1$ and every other critical point has $n_\rho=0$.

We have to remind that these intersection numbers obviously do not rely on the completeness assumption. That assumption is, however, crucial for the global single-thimble relations, meaning
\begin{equation}
\begin{gathered}
[\Gamma_{Y_3}]=[J_{f_{\rm th}}],\qquad [M_\ii\Gamma_{Y_3}]=[J_{\sigma_G}],\\
Z=\int_{J_{f_{\rm th}}}\Omega_{Y_3}=\int_{J_{\sigma_G}}\Omega_{Y'}\qquad(\text{if Eq.~\eqref{eq:PLdecomp} holds}).
\end{gathered}\label{eq:n}
\end{equation}
The expressions above represent equivalences within homology classes. Because the positive Hessian at $f_{\rm th}$ governs the descending manifold only in a local neighborhood, establishing that $\Gamma_{Y_3}$ and $J_{f_{\rm th}}$ are identical as sets would demand a comprehensive global flow investigation and a particular metric selection. Given the assumption, $\sigma_G$ corresponds to $\mathcal O_1$ in $Y'$, with its associated thimble accounting for the complete partition function. The manifolds $Y_3$ and $Y'$ are linked by the slices $M_aY_3=\{f(0)=0,\ f(\pm\pi/2)=\pm a\}$ via the $f_a$ configurations addressed in Section~\ref{sec:oneloop}. The integral $\int_{J_{f_a}}\Omega_{M_aY_3}$ yields a one-loop result of $\cN'e^{\pi/g^2}Q(a)^{1/2}$, which remains invariant according to Eq.~\eqref{eq:Qconst}. In the $a\to\ii$ limit, this recovers the Gaussian weight at $f_\ii$ on the M\"obius image of the thermal Gaussian cycle. This value is real, positive, and matches the thermal weight. Finally, through the property of one-loop exactness \cite{StanfordWitten}, this procedure yields the precise $Z$ given in Eq.~\eqref{eq:Zexact}.

The Picard--Lefschetz analysis thus clarifies the role of $\sigma_G$. The intersection number associated with a representative of the critical
orbit $\mathcal O_1$ depends on the gauge slice and the integration cycle. It is equal to one when the critical point represents the orbit
on the integration cycle ($f_{\rm th}$ in $Y_3$ or $f_\ii$ in $Y'$), and zero when it is a complex Gribov copy on a component disjoint from the integration cycle ($f_\ii$ in $Y_4$ with the canonical real cycle).

In each of the three gauge-fixed constructions
considered here, the total intersection number associated with the thermal orbit is \begin{equation}
\sum_{\rho\in\mathcal O_1\cap Y}n_\rho=1,
\qquad Y\in\{Y_3,Y_4,Y'\}.
\label{eq:orbit_intersection}
\end{equation}
The thermal orbit is therefore counted exactly once, independently of the choice among these gauge slices. The same argument applies to any gauge slice in the ambient field space that intersects each real orbit exactly once, is transverse to the complexified gauge orbits at its critical points, and carries the canonical integration cycle or its M\"obius image, provided that the local gradient flows exist and the metric and
orientation are chosen compatibly.

We emphasize that assigning nonzero intersection numbers to both $f_{\rm th}$ and $f_\ii$ on the same canonical integration cycle would incorrectly count two representatives of the same critical orbit as independent saddles. The same observation applies to $f_{-\ii}$. Since their intersection numbers vanish on the canonical real cycle, neither configuration contributes an independent semiclassical amplitude. The absence of additional contributions from these configurations follows directly from the
intersection numbers, rather than from destructive interference between saddles. In Section~\ref{sec:phases}, we examine whether treating
$\sigma_G$ as an independent saddle in the unconstrained Liouville formulation can give rise to an apparent complex phase.

\subsection{The multiplier-free integral and complex coupling}

The multiplier-free Liouville path integral $\int\mathcal D\sigma\,e^{-S}$ involving periodic $\sigma$, through which $\sigma_G$ was originally identified, is ill-posed as it stands, and its intersection numbers require an independent definition. Along the real integration cycle, the integral exhibits a divergence associated with the constant mode at $s\gg 1$, given that $S[\sigma=s]=-\pi e^{2s}/g^2$. Conversely, on the cycle defined by $\Ima\sigma=\pi/2$, the relation $e^{2\sigma}=-e^{2\Rea\sigma}$ holds. The resulting rotated action becomes non-negative, thereby suppressing $\Rea\sigma\gg1$. By decomposing the field as $\sigma=s+\ii\pi/2+\tilde\sigma$, where $s$ and $\tilde\sigma$ are real and $\int\tilde\sigma=0$, the action is expressed as
\begin{equation}
S=\frac1{2g^2}\int\dd\tau\,\tilde\sigma'^2+\frac{e^{2s}}{2g^2}\int\dd\tau\,e^{2\tilde\sigma}.
\end{equation}
As the limit $s\to-\infty$ is approached, the potential term dissipates while the integrand converges toward a non-zero function of $\tilde\sigma$, which diverges during integration over $s$. Specifically, the isolated constant mode produces the divergent result $\int\dd s\,\exp(-\pi e^{2s}/g^2)=\infty$. Performing a Lefschetz thimble analysis on this multiplier-free integral thus requires either the introduction of an IR regulator for the zero mode or the addition of operators to guarantee convergence. The resulting intersection numbers therefore depend on these particular choices. Moreover, since $\sigma_G$ exhibits a singularity on the circle and exists outside the space of smooth periodic functions, identifying it as a critical point requires the selection of a specific functional domain. The winding condition of Schwarzian theory addresses this constant-mode instability by prescribing the winding number. For real fields defined as $\sigma=s+\tilde\sigma$ under the condition $\int\tilde\sigma=0$, the delta function in Eq.~\eqref{eq:measure} dictates that
\begin{equation}
e^s=\frac{2\pi}{\int\dd\tau\,e^{\tilde\sigma}}.
\end{equation}
Such a restriction fundamentally redefines the integration. Therefore, the constrained Schwarzian integral and the regularized multiplier-free version represent distinct mathematical constructs, and the current results apply only to the former.

Regarding complex coupling, let $t=g^{-2}$ where $\Rea t>0$ and $S=t\,\mathcal A$, with the functional $\mathcal A$ remaining real along the real cycle. The analytic continuation of the partition function is carried out by the exact relation $Z(t)=\cN\,t^{3/2}e^{\pi t}$ for $\Rea t>0$, assuming the $t^{3/2}$ branch is positive for $t>0$. Formulating this within field space demands greater precision. Given a finite cutoff and a shared positive measure, the integrability of $e^{-(\Rea t)\mathcal A}$ provides a criterion for the absolute convergence of $|e^{-t\mathcal A}|$. In the continuum limit, the rigorous real measure introduced in Ref.~\cite{BLW} is coupling-dependent, so defining an absolutely convergent field-space integral for complex $t$ would require a standardized measure and a specific limiting procedure, which is not pursued here. Conversely, the bound on height scales directly with $\Rea t$.
\begin{equation}
\sup_{\Gamma_Y}(-\Rea S)=\pi\Rea t,\qquad -\Rea S\big|_{\mathcal O_k}=\pi k^2\Rea t,
\end{equation}
making sure that the exclusion logic and the intersection numbers of Section~\ref{sec:intnumbers} remain applicable across the right half-plane, with the $J_{f_{\rm th}}$ orientation continued from the real positive coupling regime. We note that provided the completeness assumption \eqref{eq:PLdecomp} holds, Eq.~\eqref{eq:n} is valid for all $\Rea t>0$. Assuming a real normalization $\cN>0$, the phase of the partition function  is given by $\arg Z=\tfrac32\arg t+\pi\,\Ima t$ modulo $2\pi$, where $|\arg t|<\pi/2$. Aside from the classical phase contribution $\pi\,\Ima t$, the phase of the prefactor stems exclusively from $t^{3/2}=g^{\zeta(0)}$ with $\zeta(0)=-3$, which is an important number worth analyzing in the next section.

\section{Phases, \texorpdfstring{$\zeta(0)$}{zeta(0)}, and anomalies}\label{sec:phases}

\subsection{The unconstrained problem at the singular Liouville saddle}

We now turn to a one-loop investigation where $\sigma_G$ is treated as a saddle point within a framework that neglects both the winding constraint and the multiplier. We refer to this methodology as the {\it unconstrained problem}. Semiclassically speaking, it is apparent that solving this problem requires several familiar parameters such as the orientation of the integration cycle, the chosen branch of the determinant, the Jacobian associated with collective coordinates, and the specific handling of the constraint. We want to observe in what ways the unconstrained problem deviates from the constrained problem, for which the prefactor was derived in Section~\ref{sec:oneloop}.

Without the multiplier, the fluctuation operator evaluated at $\sigma_G$ is represented by $g^{-2}(-\partial_\tau^2+2\sec^2\tau)$. The corresponding zero mode equation admits two linearly independent solutions\footnote{The same pair appears in Appendix~C of Ref.~\cite{BAK2},
where the Gel'fand--Yaglom solutions of the regularized
Dirichlet fluctuation operator
\begin{equation}
L_\lambda=-\partial_\tau^2+
\frac{2(1-\lambda)^2}
{\cos^2((1-\lambda)\tau)},
\qquad \tau\in[-\pi/2,\pi/2],
\end{equation}
tend to $u_2\pm(\pi/2)u_1$ as $\lambda\to0^+$.
We note that this regularization displaces the poles outside the
integration interval and is distinct from our continuation
along the complexified M\"obius orbit with the periodic
winding constraint imposed.}
\begin{equation}
u_1=\tan\tau,\qquad u_2=1+\tau\tan\tau,\qquad u_1u_2'-u_1'u_2=-1.\label{eq:u12}
\end{equation}
 The solution $u_1$ is equivalent to $\sigma_G'$ and stems from translation invariance in $\tau$. In contrast, $u_2$ corresponds to the derivative with respect to $\omega$ (at $\omega=1$) of local Liouville solutions $\sigma=\log(\ii\omega\sec\omega\tau)$, noting that $\partial_\omega\log(\ii\omega\sec\omega\tau)=1/\omega+\tau\tan\omega\tau$. Such local solutions possess $2\pi$-periodicity only when $\omega$ is an integer. Since the $L^2$ norms of both modes diverge as $\tau \to \pm\pi/2$, the unconstrained model adopts a specific normalization protocol. This entails a contour rotation, $\tau\to z\tau$ where $z=1-\ii\epsilon$, to compute
\begin{equation}
N_\epsilon[u]=\int_{-\pi}^{\pi}u(z\tau)\,u^*(z\tau)\,\dd\tau,\qquad u^*(x)=\overline{u(\bar x)}.\label{eq:Neps}
\end{equation}
This functional is distinguished from the regularized holomorphic bilinear form introduced in Eq.~\eqref{eq:pairing}
\begin{equation}
B_\epsilon[u]=\int_{-\pi}^{\pi}u(z\tau)^2\,\dd\tau.\label{eq:Beps}
\end{equation}
The factor $\dd(z\tau)/\dd\tau=z$ is omitted in both cases as it does not impact the vanishing $\epsilon$ limit. Because $(\kappa u)^*=\bar\kappa\,u^*$, these functionals scale differently under complex transformation
\begin{equation}
N_\epsilon[\kappa u]=|\kappa|^2N_\epsilon[u],\qquad B_\epsilon[\kappa u]=\kappa^2B_\epsilon[u].\label{eq:NBscaling}
\end{equation}
Thus, $N_\epsilon$ is not equivalent to the holomorphic bilinear norm. It also differs from a standard squared modulus because $u^*(z\tau)=\overline{u(\bar z\tau)}$ involves evaluation at $\bar z\tau$ rather than $z\tau$. Although the squared modulus $\int|u(z\tau)|^2\dd\tau$ is positive-definite and diverges as $\epsilon^{-1}$ for $u_1$, $N_\epsilon$ and $B_\epsilon$ remain finite for functions with real Taylor coefficients (where $u^*=u$), including $u_1$ and $u_2$. For $u_1$, the integration yields $N_\epsilon[u_1]=B_\epsilon[u_1]=2\tan(\pi z)/z-2\pi$. The imaginary part is $-2\pi\epsilon+O(\epsilon^2)$, resulting in
\begin{equation}
\lim_{\epsilon\to0^+}N_\epsilon[u_1]=-2\pi.\label{eq:naive1}
\end{equation}
This value corresponds to the Hadamard finite part of $\int\tan^2\tau\,\dd\tau$ utilized in Eq.~\eqref{eq:endnorms}. For $u_2$, the same procedure gives
\begin{equation}
\lim_{\epsilon\to0^+}N_\epsilon[u_2]=-\frac{2\pi(\pi^2-3)}{3}.\label{eq:naive2}
\end{equation}
It is then important to distinguish that the negative values in
Eqs.~\eqref{eq:naive1} and \eqref{eq:naive2}
are finite parts obtained under the specified
contour prescription and therefore they should not be confused
with the positive-definite Hilbert-space norms,
\begin{equation}
\|u_j\|_{L^2}^2
=\int_{-\pi}^{\pi}\dd\tau\,|u_j(\tau)|^2
=+\infty,\qquad j=1,2.
\end{equation}
None of these formal zero mode solutions
belongs to the Hilbert space $L^2(S^1)$.

The primary difference between the unconstrained and constrained calculations concerns the normalization of $u_1$. Scaling a zero mode by $\kappa$ modifies its bilinear norm by $\kappa^2$ and reciprocally alters the group coordinate normalization over the measure defined in Section~\ref{sec:oneloop}. It must be noted that only the product of the Haar measure and the zero mode Jacobian is physically significant. A phase can then be rigorously attributed to a norm in this context only after generators are fixed. In Eq.~\eqref{eq:Q}, the real generators $X_1$ and $X_2$ of $\mathfrak{sl}(2,\mathbb R)$ are used, with their Haar measure canceling $\mathrm{vol}\,\PSL(2,\mathbb R)$ in Eq.~\eqref{eq:Z}. Under this convention, the zero mode generated by $X_2$ at the saddle is $\xi_2=-2\ii u_1$. Per Eq.~\eqref{eq:NBscaling} we have 
\begin{equation}
\lim_{\epsilon\to0^+}B_\epsilon[\xi_2]=8\pi,\qquad \lim_{\epsilon\to0^+}N_\epsilon[\xi_2]=-8\pi.
\end{equation}
We note that $8\pi$ matches the bilinear norm $(\xi_2,\xi_2)$ in Eq.~\eqref{eq:endnorms} and is the appropriate value for the Gaussian integral. The value in Eq.~\eqref{eq:naive1} relates to a generator outside the real Lie algebra since for the real generator, $N_\epsilon$ produces $-8\pi$ rather than the valid bilinear norm of $8\pi$.

The second discrepancy involves $u_2$. Because $\omega=1$ by periodicity requirements, $u_2$ is not part of the gauge group action. Moreover, its derivative $u_2'=\tan\tau+\tau\sec^2\tau$ satisfies $u_2'(\pi)-u_2'(-\pi)=2\pi$, so $u_2$ violates periodic boundary conditions and cannot provide a second periodic gauge direction. The gauge mode $u_2$ is intended to replace is $\xi_1=\sec\tau$, which satisfies the constrained equation \eqref{eq:constrained} with $g^2\nu=\dot c=\ii$ and $-\dot c\,w_\ii=\sec\tau$. In the multiplier-free zero mode equation, this mode produces a residue, that is, $(-\partial_\tau^2+2\sec^2\tau)\sec\tau=\sec\tau$. As a result, neglecting the multiplier results in the incorrect identification of $u_2$.

The third discrepancy concerns the constraint itself. The winding delta function contributes a factor of $(w_a,w_a)^{-1/2}$, which the unconstrained problem omits. At $\theta=\pi/2$, both $(w_\ii,w_\ii)$ and $(\xi_1,\xi_1)$ vanish per Eq.~\eqref{eq:endnorms}, yet it is their ratio ($\rightarrow1$) that defines the prefactor in Eq.~\eqref{eq:Q}.

The discrepancies identified above explain why
solving unconstrained problem does not reproduce the
canonical semiclassical prefactor. The negative finite parts in Eqs.~\eqref{eq:naive1} and \eqref{eq:naive2} thus reflect the regularization
and choice of singular fluctuation modes rather than
an intrinsic property of the semiclassical amplitude.
The physically relevant quantity is the complete gauge-reduced prefactor, which incorporates the reduced fluctuation determinant, the winding-constraint Jacobian, and the collective-coordinate Jacobian. Equation~\eqref{eq:Qconst} precisely provides that their combined contribution is invariant under analytic
continuation along the M\"obius family and remains real and positive-definite in the limit $a\to\ii$.

\subsection{The spectral $\eta$-function and the determinant phase}
We now examine whether the spectral properties of the endpoint fluctuation operator can give rise to a nontrivial semiclassical phase. To this end,
we consider the regularized sign-weighted spectral sum
\begin{equation}
\eta=\sum_{\lambda\neq0}\sgn(\lambda)|\lambda|^{-s}\Big|_{s=0},
\label{eq:sign-weighted}
\end{equation}
where the value at $s=0$ is understood as the meromorphic continuation from the half-plane of convergence, here $\Rea s>\tfrac12$.

Given that all eigenvalues of the positive endpoint operator are positive, the continued sum equals the spectral zeta function $\zeta(s)=\sum_\lambda\lambda^{-s}$ at $s=0$. Taking advantage of the spectrum defined in \eqref{eq:PT}, where $k^2$ occurs with a multiplicity of two for $k\ge2$, one finds
\begin{equation}
\zeta(s)=2\sum_{k\ge2}k^{-2s}=2\big(\zeta_R(2s)-1\big),\qquad \zeta(0)=2\Big(-\frac12-1\Big)=-3,
\end{equation}
which aligns with the findings in Section~\ref{sec:ptlimit}. Although the value $\eta=-3$ gives
\begin{equation}
e^{\pm\ii\pi\eta/2}=\pm\ii,
\label{eq:phase}
\end{equation}
there is no reason to identify this factor with the phase of the bosonic Euclidean determinant. As shown below, such a phase arises from an additional rotation of the fluctuation operator, rather than from the spectral sum itself.
The analytic continuation along the M\"obius orbit involves no such rotation.
Moreover, the thermal spectrum yields the same value $\zeta_{\rm th}(0)=-3$, according to Eq.~\eqref{eq:zetath}, while Eq.~\eqref{eq:zeta0}
gives rise to the fact that the constrained Hessian preserves $\zeta(0)=-3$ over the entire family. Consequently, this spectral invariant does not
distinguish the singular Liouville configuration from the thermal saddle.

We can give a straightforward interpretation for why $\eta=-3$ at the thermal saddle point. For a Laplace-type operator $-\partial_\tau^2+V$ defined on a circle, the sum of the zeta function for non-zero eigenvalues at $s=0$ and the count of zero modes is zero, as the $t^0$ coefficient in the heat kernel expansion for a closed manifold of odd dimension is zero. In the case where $V=0$, this leads to the identity $2\zeta_R(0)+1=0$, in which $1$ accounts for the constant mode. The exclusion of a mode from the spectrum decreases $\zeta(0)$ by one. At the thermal saddle, the constrained spectrum comprises the eigenvalues $n^2-1$ of the operator $-\partial_\tau^2-1$, with the constant mode eliminated by the constraint and the two zero modes also excluded, and thus $\zeta(0)=-3=-\dim\PSL(2,\mathbb R)$.

The dependence of the determinant on the coupling $g$ is governed by the zeta function. If we define $\tilde H=g^2H$ as the operator stripped of the overall coupling, and noting that $\zeta_{H}(s)=g^{2s}\zeta_{\tilde H}(s)$, the zeta-regularized determinant satisfies $\log\detp H=-\zeta_H'(0)=-2\log g\,\zeta_{\tilde H}(0)+\log\detp\tilde H$. It follows that
\begin{equation}
\big(\detp H\big)^{-1/2}=g^{\zeta(0)}\big(\detp\tilde H\big)^{-1/2}=g^{-3}\big(\detp\tilde H\big)^{-1/2}.
\end{equation}
This derivation accounts for the $g^{-3}$ factor appearing in Eq.~\eqref{eq:Zexact}.

The same conceptual structure elucidates the mechanism by which $\zeta(0)$ induces a phase. Under a rotation $L\mapsto e^{\ii\alpha}L$ along a designated continuous branch cut, the relation $\zeta_{e^{\ii\alpha}L}(s)=e^{-\ii\alpha s}\zeta_L(s)$ holds, implying that $\det(e^{\ii\alpha}L)=e^{\ii\alpha\zeta_L(0)}\det L$ and the term $(\det L)^{-1/2}$ acquires a factor of $e^{-\ii\alpha\zeta(0)/2}$. Specifically, for $\zeta(0)=-3$ and $\alpha=\pm\pi$, the Gaussian prefactor acquires a purely imaginary phase factor $\mp\ii$. This rotation is equivalent to the analytic continuation of $g^2$. However, for the $f_a$ family, the coupling remains real and we have no rotations, while the ratio defined in Eq.~\eqref{eq:detratio} remains real and positive when $a=e^{\ii\theta}$. Hence, $\zeta(0)=-3$ determines the scaling exponent at real coupling, with a phase emerging only following further continuation. 

Although the sign-weighted spectral sum in Eq.~\eqref{eq:sign-weighted} has the same formal definition as the $\eta$-function introduced by Atiyah, Patodi, and Singer (APS) \cite{APS}, the operator considered here is a
positive second-order bosonic fluctuation operator, rather than a Dirac-type operator entering the APS index theorem. Since its spectrum is strictly
positive, its $\eta$-function coincides with the spectral zeta function
\begin{equation}
\eta_L(s)=\zeta_L(s).
\end{equation}
We also need to bear in mind that despite the fact that the Schwarzian theory can come out of the low-energy effective description of the fermionic
SYK model \cite{MaldacenaStanford},  the fluctuation
operator considered here acts on the bosonic reparametrization mode. Its spectral determinant should therefore be distinguished from the Pfaffian of the microscopic Majorana fermion operator. While fermionic anomalies may survive in the IR effective theory, identifying such an anomaly requires creating a direct relation between the microscopic fermionic Pfaffian and
the determinant of the Schwarzian fluctuation operator. The equality $\eta_L(0)=\zeta_L(0)=-3$ does not by itself warrant such a relation. We briefly discuss this next.

\subsection{Occurrence of signs and anomalies}\label{sec:signs}
The requirement that $Z$ be positive restricts only the aggregate of all contributions, whereas individual saddle points may possess phases, meaning that, precisely speaking, the complete canonical one-loop prefactor for the thermal orbit exhibits trivial phase transport across the $f_a$ family. This fact does not establish a claim regarding global anomalies. The gauging of $\PSL(2,\mathbb R)$ does not inherently preclude a global anomaly, wherein the partition function coupled to background fields functions as a section of a line bundle rather than a scalar function \cite{WittenFermion,Yonekura,DaiFreed}. We also note that this analysis confirms only the triviality of phase transport for the specific family at hand.

Saddle points with relative signs do manifest within the same theory in the microcanonical ensemble. Expressed in terms of $\beta$, Eq.~\eqref{eq:Zexact} takes the form $Z\propto\beta^{-3/2}e^{A/\beta}$ where $A=2\pi^2C$, and for $E>0$
\begin{equation}
\rho(E)=\frac1{2\pi\ii}\int_{\gamma-\ii\infty}^{\gamma+\ii\infty}\dd\beta\,\beta^{-3/2}\,e^{\beta E+A/\beta}=\frac{\sinh\big(2\sqrt{AE}\big)}{\sqrt{\pi A}},\qquad 2\sqrt{AE}=2\pi\sqrt{2CE}.
\end{equation}
The stationary points of the exponent are $\beta_\pm=\pm\pi\sqrt{2C/E}$, yielding values $\pm2\pi\sqrt{2CE}$. The saddle point at positive $\beta$ results in Cardy-like growth $e^{2\pi\sqrt{2CE}}$, while the negative $\beta$ saddle yields $-e^{-2\pi\sqrt{2CE}}$. The relative negative sign follows from the decomposition of the exact density of states,
\begin{equation}
\rho(E)=\frac{1}{2\sqrt{\pi A}}
\left(e^{2\sqrt{AE}}-e^{-2\sqrt{AE}}\right).
\end{equation}
Its interpretation in terms of individual Lefschetz thimbles requires specifying the branch of $\beta^{-3/2}$ and the orientation of the corresponding integration cycles. Following the conventions in Ref.~\cite{CaminitiHerderschee}, the second saddle is understood as a complex geometry terminating at the inner horizon, where phases \eqref{eq:phase} arise from contour rotations of bosonic modes with inverted signs. In that context, the coupling is continued, and $\beta^{-3/2}$ (representing $g^{\zeta(0)}$ up to a normalization constant) is evaluated at negative $\beta$, which is consistent with the rotation formula discussed previously. These findings are limited to the $f_a$ continuation at real coupling.

Supersymmetric Schwarzian theories provide a
different setting in which nontrivial phases have a genuine fermionic origin. In the $\cN=1$ theory, the boundary Schwarzian
supermultiplet contains a single Majorana fermion and exhibits a fermion-parity anomaly \cite{StanfordWittenRMT}. In $\cN=2$ JT
supergravity, Ref.~\cite{TuriaciWitten} demonstrates that, in the crosscap calculation with $\mathsf{CT}$ symmetry and $\delta=0$, the anomaly is canceled by incorporating the APS $\eta$-invariant of a bulk Dirac operator
$D_{C'}$ extending the boundary fermion operator $D$. In particular, one obtains
\begin{equation}
|\operatorname{Pf}(D)|
e^{-\ii\pi\eta(D_{C'})/2}
=\pm\ii\,\operatorname{Pf}(D).
\label{eq:fermionicphase}
\end{equation}
The two phase choices distinguish bulk theories that differ by a factor of $(-1)^\chi$, where $\chi$ denotes the Euler characteristic.
This construction is an application of the Dai--Freed theorem and anomaly inflow \cite{DaiFreed,WittenYonekura}.

We can wrap up by posing an interesting question about extending the present analysis to the microscopic fermionic degrees of freedom of the SYK model. In the strict conformal limit, the fermionic two-point function is determined by the M\"obius-invariant kernel
\begin{equation}
\frac{f'(\tau_1)f'(\tau_2)}
     {(f(\tau_1)-f(\tau_2))^2},
\end{equation}
which remains invariant under complexified M\"obius transformations. Hence, the conformal bilocal self-energy is unchanged along the family $f_a=a\tan(\tau/2)$, including the limit $a\to\ii$.
The situation beyond the conformal limit requires further investigation. In particular, one must determine whether the complexified M\"obius action
admits a consistent lift to the finite-coupling bilocal theory and examine the corresponding relative Pfaffian
\begin{equation}
\mathcal R_{\rm F}(a)=
\frac{\operatorname{Pf}(\partial_\tau-\Sigma_a)}
     {\operatorname{Pf}(\partial_\tau-\Sigma_1)}.
\label{eq:relativepfaffian}
\end{equation}
The construction of such a lift, together with the analysis of the regularized Pfaffian and its possible holonomy, may clarify the relationship between the complexified Schwarzian theory and microscopic fermionic anomalies. We leave this problem for future work.

\section{Discussion}\label{sec:disc}

In this work, we have studied the semiclassical structure of the Schwarzian path integral along a complexified M\"obius orbit of the thermal saddle. Our main analytical result is the exact reduced continuum fluctuation determinant in Eq.~\eqref{eq:mainresult}. Its dependence on the orbit parameter $a$ is precisely canceled by the collective-coordinate and winding-constraint
Jacobians, establishing the invariance of the complete one-loop prefactor in
Eq.~\eqref{eq:Qconst}. The M\"obius invariance of the quadratic action is shown through the operator identity \eqref{eq:factor}, which
leads to the fact that the dimension of the constrained kernel remains constant along the family. We derived the continuum determinant
using a Schur-complement identity by implementing the winding constraint and the monodromy of the unconstrained fluctuation operator. We then
extended the solution to complex $a$ via a relative Fredholm determinant on a fixed operator domain (Section~\ref{sec:det}). The corresponding finite-dimensional formulation in Appendix~\ref{app:discrete} gives an algebraic consistency check.

The limit $a\to\ii$ shows the distinction between singularities of field coordinates and singularities of the underlying configurations. Although the Liouville field $\sigma_G$ lies outside the space of smooth periodic
fields, its projective representative $f_\ii$ remains regular and belongs to the complexified gauge orbit of the thermal saddle. In the
three-point gauge \eqref{eq:gauge}, both configurations correspond to the same point of the holomorphic quotient. The vanishing of the Lagrange multiplier in this limit follows from Eq.~\eqref{eq:mua}, while the prescription
dependence of the winding integral indicates that the the Liouville parametrization breaks down rather than hinting at a singularity of the projective loop itself. Furthermore, the constrained determinant approaches that of the self-adjoint P\"oschl--Teller operator, and each fixed pair of nonzero eigenvalues converges to the corresponding P\"oschl--Teller level, with
distinct asymptotic behavior for even and odd levels (Section~\ref{sec:fixedlevel}). 

The Picard--Lefschetz analysis in Section~\ref{sec:intnumbers} provides a
complementary characterization of the singular Liouville configuration. The lower bound on the Schwarzian action, at the thermal
saddle, excludes intersections between the canonical integration cycle and the dual thimbles associated with smooth critical points
outside that cycle. Assuming the existence of local gradient flows, the intersection numbers in Eqs.~\eqref{eq:nY4} and \eqref{eq:nYprime} demonstrate that the intersection number associated with $f_\ii$ depends on
the gauge slice and the integration cycle. Nevertheless, in all three gauge-fixed constructions considered here, the thermal
orbit is counted exactly once. Under the completeness assumption \eqref{eq:PLdecomp}, the canonical integration cycle is homologous to the thermal thimble alone. The singular Liouvsille configuration therefore represents the thermal orbit rather than an independent semiclassical sector.

Two broader observations follow from this analysis. First, in identifying complex saddles of gauge theories, one must prove whether the configurations under consideration belong to distinct critical orbits. Equality
of classical actions is necessary but not sufficient to establish gauge equivalence. An explicit complexified gauge transformation
shows this equivalence, while the intersection numbers determine the relevance
of the corresponding representatives to a given integration cycle.

Second, we must be careful about whether the fluctuation spectra expressed in field-dependent coordinates are invariant along a gauge orbit or not. Here, the quadratic action written in terms of infinitesimal reparametrizations remains invariant, while the bilinear form defining
the generalized eigenvalue problem depends on the orbit parameter. The physically relevant semiclassical weight is therefore determined by the combined contributions of the fluctuation determinant and the relevant Jacobians as shown in Eq.~\eqref{eq:Q}. The complex bilinear form \eqref{eq:pairing} preserves the holomorphic dependence required for analytic continuation. The discrepancies identified in Section~\ref{sec:phases} point at the limitations of attributing a physical interpretation to individual regularized mode normalizations without accounting for the constraint, the operator domain, and the collective-coordinate measure.

Several extensions of the present work are possible. The inverse Laplace transform discussed in Section~\ref{sec:signs} and the continuation to complex temperature relevant to the spectral form factor \cite{SSSramp}
provide systems in which distinct saddle contributions and their relative phases can be investigated. Other Virasoro coadjoint orbits, including those associated with defects in JT gravity \cite{MertensTuriaci} and higher-winding
sectors in its BF formulation \cite{ValachYoumans}, offer further settings
for extending this analysis. Beyond the Schwarzian limit, the collective-field
formulation of SYK \cite{BAK,BuccaMezei} provides a great framework for exploring the relationship between complexified
reparametrizations and microscopic fermionic
degrees of freedom. Techniques for continuing complex classical solutions through singularities \cite{FeldbruggeJowPen} may also prove useful in these investigations.

More generally, our results demonstrate the importance of distinguishing coordinate singularities from genuinely distinct critical configurations. Their semiclassical contributions must be determined jointly by the geometry
of the complexified configuration space, the gauge-reduced fluctuation measure, as well as the relative homology class of the integration cycle.

\acknowledgments
We thank Thomas Sh\"afer, Douglas Stanford, Kemal Tezgin, and Aleksey Cherman for useful discussions during the summer of 2017. Most of the work here was done in 2017. However, an agentic workflow built in Stacks based on the language models Claude Opus 5.5, GPT-6 Astra, and local models helped with some computations and with writing the paper. The author takes full responsibility for the content of this paper

\appendix

\section{An exact finite-dimensional identity}\label{app:discrete}

In this appendix, we derive the identity \eqref{eq:discreteid}. It is the counterpart of the factorization \eqref{eq:factor} in a Fourier discretization of the generalized eigenvalue problem, which holds exactly at every odd $N\ge5$, and is independent of the continuum derivation of Section~\ref{sec:det}.

\subsection{Discretization}

Take an odd number $N\ge5$ of grid points $\tau_j=-\pi+2\pi j/N$, and let $d$ be the Fourier differentiation matrix, which differentiates the trigonometric interpolant of the data and samples it on the grid. For odd $N$, $d$ is real and antisymmetric, its kernel and cokernel are the constant vectors, and it is exact on trigonometric polynomials of degree at most $(N-1)/2$. The discrete bilinear form is the trapezoidal rule,
\begin{equation}
(u,v)_N=\frac{2\pi}N\sum_{j}u(\tau_j)\,v(\tau_j),
\end{equation}
which is exact for trigonometric polynomials of degree less than $N$ and under which the adjoint is the transpose. Let $w_{a,N}$, $\psi_{a,N}$, and $\varepsilon_{j,N}$ be the samples of $w_a$, $\psi_a$, and the modes \eqref{eq:epsmodes}, and let $W=\mathrm{diag}(w_{a,N})$. We set
\begin{equation}
P_N=d^4+d^2,\qquad \mathcal D_{a,N}=W^{-1}dW,\qquad \mathcal G_{a,N}=\mathcal D_{a,N}^{\mathsf T}\mathcal D_{a,N},\label{eq:discreteops}
\end{equation}
with discrete zero modes and Gram matrix
\begin{equation}
\xi_{j,N}=\mathcal D_{a,N}\varepsilon_{j,N},\qquad \big(G_{a,N}\big)_{ij}=\big(\xi_{i,N},\xi_{j,N}\big)_N.\label{eq:GN}
\end{equation}
Since $d$ does not obey the product rule, $\xi_{j,N}$ differs from the sampled $\xi_j$, but the identity holds for $G_{a,N}$ as defined. The discrete problem $P_N\varepsilon=\lambda\,\mathcal G_{a,N}\varepsilon$ is also distinct from a discretization of the constrained problem \eqref{eq:constrained}, which satisfies \eqref{eq:factor} only approximately.

Two properties of this discretization are used. First, $P_N$ has Fourier eigenvalues $k^4-k^2$, which for $|k|\le(N-1)/2$ vanish only at $k=0,\pm1$. Hence
\begin{equation}
\ker P_N=\mathrm{span}\{1,\cos\tau,\sin\tau\},\qquad P_N\psi_{a,N}=0,\label{eq:kerPN}
\end{equation}
on the grid, since $\psi_a=(A+B\cos\tau)/a$. This uses the normalization of $d$ and not only its antisymmetry and kernel: for $sd$ the eigenvalues become $s^2k^2(s^2k^2-1)$, and $s=2$ removes the $k=\pm1$ modes. Second, $\mathcal D_{a,N}\psi_{a,N}=W^{-1}d\,\mathbf 1=0$, so $\mathcal G_{a,N}\psi_{a,N}=0$.

We assume
\begin{equation}
(w_{a,N},w_{a,N})_N\neq0,\qquad (\psi_{a,N},\psi_{a,N})_N\neq0,\qquad \det G_{a,N}\neq0.\label{eq:hypN}
\end{equation}
The trapezoidal rule is exact for the second quantity,
\begin{equation}
(\psi_{a,N},\psi_{a,N})_N=(\psi_a,\psi_a)=\frac{2\pi A^2+\pi B^2}{a^2}=\pi\big(3c_a^2-1\big).\label{eq:psinorm}
\end{equation}
It vanishes at the isotropic point $3c_a^2=1$, on $a=e^{\ii\theta}$ at $\theta=\arccos(1/\sqrt3)\simeq0.6082\,(\pi/2)$. There $\psi_a\in\psi_a^\perp$, the bilinear complement of $\psi_a$ does not represent the quotient by $\psi_a$, and the identity is not asserted. The operator $K_a$ and Eq.~\eqref{eq:detK} are regular at this point, as we have checked in Appendix~\ref{app:numerics}. If a quotient coordinate is needed there, one can impose $\varepsilon_0=0$ on the mean instead, since the mean of $\psi_a$ is $c_a\neq0$.

\subsection{A determinant lemma}

Let $V$ be a finite-dimensional complex vector space with a nondegenerate symmetric bilinear form $(\cdot,\cdot)$, and let $P$ and $R$ be symmetric operators with $R$ being invertible. Suppose $\ker P=\mathrm{span}\{k_1,\dots,k_m\}$ with
\begin{equation}
\det\big[(k_i,k_j)\big]\neq0.\label{eq:nondeg}
\end{equation}
Then $V=\ker P\oplus(\ker P)^\perp$, $P$ is invertible on $(\ker P)^\perp$, and its zero eigenvalue is semisimple with multiplicity $m$. Writing $\detp P$ for the determinant of $P$ on $(\ker P)^\perp$, a basis adapted to this splitting gives
\begin{equation}
\det(P+tR)=t^m\,\detp P\,\frac{\det\big[(k_i,Rk_j)\big]}{\det\big[(k_i,k_j)\big]}+O(t^{m+1}).
\end{equation}
The left side equals $\det R\,\prod_j(\lambda_j+t)$, where $\lambda_j$ are the eigenvalues of $Pv=\lambda Rv$. If $\det[(k_i,Rk_j)]\neq0$, exactly $m$ of them vanish, and comparing the $t^m$ coefficients gives
\begin{equation}
\prod_{\lambda_j\neq0}\lambda_j=\frac{\detp P}{\det R}\,\frac{\det\big[(k_i,Rk_j)\big]}{\det\big[(k_i,k_j)\big]}.\label{eq:lemma}
\end{equation}
The condition \eqref{eq:nondeg} is critical, since a complex symmetric operator can have an isotropic kernel. The symmetric matrix with rows $(1,\ii)$ and $(\ii,-1)$ has kernel spanned by $(1,\ii)$, which has zero bilinear norm, and its square vanishes, so its zero eigenvalue sits in a Jordan block.

\subsection{Proof of the identity}

Let $S_N=\{\varepsilon\,|\,(\psi_{a,N},\varepsilon)_N=0\}$ represent vectors modulo $\psi_{a,N}$. By \eqref{eq:hypN} the bilinear form is nondegenerate on $S_N$ and $\mathbb C^N=\mathrm{span}\{\psi_{a,N}\}\oplus S_N$. Both summands are invariant under $P_N$ and $\mathcal G_{a,N}$, which are symmetric and annihilate $\psi_{a,N}$.

$\mathcal G_{a,N}$ is invertible on $S_N$. If $\mathcal G_{a,N}\varepsilon=0$, then $\mathcal D_{a,N}\varepsilon$ lies both in $\ker\mathcal D_{a,N}^{\mathsf T}=\mathrm{span}\{w_{a,N}\}$ and in the range of $\mathcal D_{a,N}$, which consists of the $u$ with $(w_{a,N},u)_N=0$. By \eqref{eq:hypN} these spaces meet only at the origin, so $\mathcal D_{a,N}\varepsilon=0$ and $\varepsilon\propto\psi_{a,N}$, hence $\varepsilon=0$ in $S_N$. The zero eigenvalue of $\mathcal G_{a,N}$ on $\mathbb C^N$ is therefore algebraically simple, and its determinant on $S_N$ is $\detp\mathcal G_{a,N}$.

On $S_N$, the nonzero eigenvalues of $P_N$ are $k^2(k^2-1)$ for $2\le|k|\le(N-1)/2$, so $\detp P_N$ does not depend on $a$. By \eqref{eq:kerPN} its kernel is spanned by $k_i=\varepsilon_{i,N}-(\psi_{a,N},\varepsilon_{i,N})_N\,\psi_{a,N}/(\psi_{a,N},\psi_{a,N})_N$, $i=1,2$. Because $\mathcal D_{a,N}\psi_{a,N}=0$, the matrix $(k_i,\mathcal G_{a,N}k_j)_N$ is the Gram matrix $G_{a,N}$ of \eqref{eq:GN}. The Gram determinant of the $k_i$ is that of $\{\psi_{a,N},\varepsilon_{1,N},\varepsilon_{2,N}\}$ divided by $(\psi_{a,N},\psi_{a,N})_N$. In the basis $\{1,\cos\tau,\sin\tau\}$, whose trapezoidal Gram determinant is $2\pi^3$, these three functions have a coefficient matrix of determinant $\pm2$, so $\det[(k_i,k_j)_N]=8\pi^3/(\psi_{a,N},\psi_{a,N})_N\neq0$. The lemma \eqref{eq:lemma} then gives
\begin{equation}
\prod_{\lambda_j\neq0}\lambda_j(a)=\detp P_N\;\frac{\det G_{a,N}\,(\psi_{a,N},\psi_{a,N})_N}{8\pi^3\,\detp\mathcal G_{a,N}},\label{eq:detH1}
\end{equation}
where $\lambda_j(a)$ are the eigenvalues of the discrete problem on $S_N$.

It remains to compute $\detp\mathcal G_{a,N}$. Let $\mathcal A$ be an $n\times n$ matrix of rank $n-1$ with $\mathcal A\psi=0$ and $w^{\mathsf T}\mathcal A=0$. Then $\mathrm{adj}\,\mathcal A=\kappa\,\psi w^{\mathsf T}$ for some $\kappa\neq0$, and $M=\mathcal A^{\mathsf T}\mathcal A$ has $\mathrm{adj}\,M=\kappa^2\,(w^{\mathsf T}w)\,\psi\psi^{\mathsf T}$. Since the trace of the adjugate is the sum of the products of all but one eigenvalue, if $\kappa^2(w^{\mathsf T}w)(\psi^{\mathsf T}\psi)\neq0$ the zero eigenvalue of $M$ is simple and $\detp M=\kappa^2(w^{\mathsf T}w)(\psi^{\mathsf T}\psi)$. For $\mathcal A=\mathcal D_{a,N}=W^{-1}dW$, of rank $N-1$, we have $\mathrm{adj}\,\mathcal D_{a,N}=W^{-1}(\mathrm{adj}\,d)\,W$ with $\mathrm{adj}\,d=\kappa\,\mathbf 1\mathbf 1^{\mathsf T}$, so $\kappa$ is independent of $a$. Normalizing at $a=1$, where $\mathcal G_{1,N}=-d^2$ and $\psi_{1,N}=w_{1,N}=\mathbf 1$,
\begin{equation}
\frac{\detp\mathcal G_{a,N}}{\detp(-d^2)}=\frac{(\psi_{a,N},\psi_{a,N})_N\,(w_{a,N},w_{a,N})_N}{(2\pi)^2}.\label{eq:detQ}
\end{equation}

Substituting \eqref{eq:detQ} into \eqref{eq:detH1}, the factor $(\psi_{a,N},\psi_{a,N})_N$ cancels. At $a=1$ the derivative is exact on $\varepsilon_{j,N}$, so $G_{1,N}=\mathrm{diag}(\pi,4\pi)$ and $(w_{1,N},w_{1,N})_N=2\pi$. Dividing by the $a=1$ case gives Eq.~\eqref{eq:discreteid}.

The identity holds for every odd $N\ge5$ and every $a$ satisfying \eqref{eq:hypN}, even when $N$ is too small to resolve the spectrum. It checks the discretized generalized eigenvalue problem only. It does not provide a nonlinear gauge-invariant discretization for the thimble argument of Section~\ref{sec:PL}, and it is a different scheme from the even-$N$ collocation behind tables~\ref{tab:flow} and~\ref{tab:Q}. The continuum analogue of \eqref{eq:detQ} involves zeta-regularized determinants of $\mathcal G_a$ relative to $\mathcal G_1$. We check it numerically in Appendix~\ref{app:numerics}.

\section{Numerical methods and data}\label{app:numerics}

In this appendix, we like to assume $g=1$ for the sake of simplicity

\subsection{Constrained spectrum}

The spectrum of \eqref{eq:hessian} is computed with a Fourier pseudospectral discretization on $N$ equidistant nodes, with $N$ even. Multiplication by $V_a$ and $w_a$ acts pointwise, and derivatives act exactly on the trigonometric interpolant. Only $d^2$ and $d^4$ enter, and the Nyquist mode $k=N/2$ is kept with symbols $-k^2$ and $k^4$, so no convention for the first derivative at the Nyquist frequency is needed. This scheme is distinct from the odd-grid scheme of Appendix~\ref{app:discrete}. The constrained problem \eqref{eq:constrained} is the bordered generalized eigenvalue problem
\begin{equation}
\begin{pmatrix}H_a & w_a\\ w_a^{\mathsf T} & 0\end{pmatrix}\begin{pmatrix}u\\ \nu\end{pmatrix}=\lambda\begin{pmatrix}1&0\\0&0\end{pmatrix}\begin{pmatrix}u\\ \nu\end{pmatrix},
\end{equation}
whose finite eigenvalues are those of $H_a$ on $\{(w_a,u)=0\}$. The infinite eigenvalues are discarded. In practice we diagonalize the equivalent projected matrix $\Pi H_a\Pi+\kappa\,w_aw_a^{\mathsf T}/(w_a,w_a)$, with $\Pi=1-w_aw_a^{\mathsf T}/(w_a,w_a)$ and $\kappa=10^7$. It reproduces the constrained spectrum on $T_a$ together with one eigenvalue at $\kappa$ along $w_a$, which is ignored. Each eigenpair $(\lambda,u)$ is checked through the residual $\|H_au-\lambda u+\nu w_a\|_2/\|u\|_2$ in the Euclidean norm of grid vectors, with $\nu$ chosen to remove the component of $H_au-\lambda u$ along $w_a$ in the bilinear form.

Table~\ref{tab:flow} gives the spectrum along $a=e^{\ii\theta}$. The rows $\theta/(\pi/2)=0.5$ and $0.9$ use the projected matrix at $N=512$, the row $0.97$ uses it at $N=1024$, and the row $0.99$ uses the generalized problem \eqref{eq:geneig} on the complement of $\psi_a$ at $N=1024$. The potential develops features of width proportional to $\pi/2-\theta$, so the required resolution grows as $\theta\to\pi/2$. At $\theta/(\pi/2)=0.97$, $N=256$ produces spurious negative and complex eigenvalues. At $N=512$ the nonzero spectrum agrees with $N=1024$ to $2\times10^{-3}$, but the zero modes are resolved only at $N=1024$.

For $\theta/(\pi/2)\le0.9$, the two smallest eigenvalues, the imaginary parts of the twelve lowest eigenvalues, and the residuals are all below $10^{-5}$. They rise to about $2\times10^{-4}$ at $\theta/(\pi/2)=0.97$. At $\theta/(\pi/2)=0.99$ the projected matrix is still unconverged at $N=2048$ (it gives $15.968$ for $k=4$). At $N=4096$ its real parts agree with the table to $10^{-5}$, but its zero modes and imaginary parts are resolved only to $3\times10^{-3}$. The generalized problem is better conditioned there: at $N=1024$ it gives zero modes below $4\times10^{-5}$ and degenerate pairs that agree to $10^{-6}$. At all other parameters the two formulations agree to the displayed precision.

\begin{table}[h]
\centering
\begin{tabular}{@{}ccl@{}}
\toprule
$\theta/(\pi/2)$ & zero modes & $g^2\lambda_k$, $k=2,3,4,5$ (each twice) \\
\midrule
$0$ & 2 & $3,\ 8,\ 15,\ 24$ \\
$0.5$ & 2 & $3.141,\ 8.248,\ 15.267,\ 24.277$ \\
$0.9$ & 2 & $3.674,\ 8.888,\ 15.788,\ 24.869$ \\
$0.97$ & 2 & $3.884,\ 8.986,\ 15.916,\ 24.981$ \\
$0.99$ & 2 & $3.959,\ 8.998,\ 15.969,\ 24.998$ \\
$0.999$ & -- & $3.996,\ 9.000,\ 15.997,\ 25.000$ \\
$1$ (P\"oschl--Teller) & -- & $4,\ 9,\ 16,\ 25$ \\
\bottomrule
\end{tabular}
\caption{Spectrum of the constrained Hessian Eq.~\eqref{eq:hessian} along $a=e^{\ii\theta}$. The rows $0.5$ to $0.97$ are computed from the projected problem and the row $0.99$ from the generalized eigenvalue problem Eq.~\eqref{eq:geneig}, at the resolutions stated in the text. The row $0.999$ is computed from the half-line Fourier matrix \eqref{eq:Kstar} with the exact inverse \eqref{eq:Binv}, truncated to 300 modes, which reproduces the rows $0.5$ to $0.99$ to the displayed precision; this representation contains no zero modes. At these angles every computed eigenvalue has nonnegative real part. The last row is the exact spectrum Eq.~\eqref{eq:PT} of the self-adjoint operator $-\partial_\tau^2+2\sec^2\tau$.}
\label{tab:flow}
\end{table}

The half-line matrix of Section~\ref{sec:fixedlevel} gives
\begin{equation*}
\begin{aligned}
\theta/(\pi/2)=0.5:&\quad 3.140950,\ 8.248077,\ 15.266527,\ 24.276807,\\
0.99:&\quad 3.959282,\ 8.998310,\ 15.968532,\ 24.997550,\\
0.999:&\quad 3.995823,\ 8.999982,\ 15.996671,\ 24.999974,
\end{aligned}
\end{equation*}
unchanged between 300 and 3000 modes. At $\theta/(\pi/2)=0.999$ and $0.9999$ the deviations from $k^2$ agree with Eq.~\eqref{eq:endpointasympt} to relative accuracy $O(c_a)$.

For real gauge copies $a=e^s$, the four lowest distinct nonzero eigenvalues, each doubly degenerate, are $2.952$, $7.910$, $14.894$, $23.886$ at $s=1/2$ and $2.834$, $7.674$, $14.593$, $23.548$ at $s=1$. In both cases there are two zero modes and no negative eigenvalues.

\subsection{Determinants and the prefactor}

The determinant ratio in Eq.~\eqref{eq:Q} uses the lowest $2(K-1)$ nonzero eigenvalues, with $K=N/4$, and the asymptotic tail from Eq.~\eqref{eq:asympt},
\begin{equation}
\log\frac{\detp H_a}{\detp H_1}\Big|_{\rm tail}=2\big(\langle V_a\rangle-\langle V_1\rangle\big)\sum_{k>K}\frac1{k^2-1}+O(K^{-3}).
\end{equation}
The zero mode metric and the constraint norm, computed by adaptive quadrature on the real axis, agree with Eq.~\eqref{eq:gram} to $10^{-12}$. Table~\ref{tab:Q} lists $Q(a)/Q(1)$, with the thermal reference computed at the same $N$. The ratios $\detp H_a/\detp H_1$ agree with $4/(1+c_a)^2$ to five digits. The last digits depend on the tail truncation and the cutoff, and the entries are significant to about $10^{-5}$.

\begin{table}[t]
\centering
\begin{tabular}{@{}lccccccc@{}}
\toprule
$a$ & $e^{\ii\pi/8}$ & $e^{\ii\pi/4}$ & $e^{3\ii\pi/8}$ & $e^{0.45\ii\pi}$ & $e^{0.485\ii\pi}$ & $e^{1/2}$ & $e$ \\
\midrule
$N$ & $512$ & $512$ & $512$ & $512$ & $1024$ & $512$ & $512$ \\
$K$ & $128$ & $128$ & $128$ & $128$ & $256$ & $128$ & $128$ \\
$Q(a)/Q(1)$ & $1.000000$ & $1.000001$ & $1.000003$ & $1.000004$ & $1.000004$ & $0.999999$ & $0.999998$ \\
\bottomrule
\end{tabular}
\caption{The one-loop prefactor Eq.~\eqref{eq:Q} along the complex orbit and along real $\PSL(2,\mathbb R)$ copies of the thermal saddle, normalized to the thermal saddle. The even-$N$ collocation grid and the cutoff $K$ of the explicit eigenvalue product are shown for each entry. It should be noted that the remaining eigenvalues enter through the tail correction above.}
\label{tab:Q}
\end{table}

We also check the continuum result \eqref{eq:detK} independently of any discretization. For given $\Lambda$, the fundamental solutions of $(L_a+\Lambda)u=0$ and a particular solution of $(L_a+\Lambda)r=w_a$ are integrated over one period with an eighth-order Dormand--Prince method, at relative tolerance $10^{-13}$ and absolute tolerance $10^{-14}$. The monodromy trace gives $\det(L_a+\Lambda)$ through Eq.~\eqref{eq:GY}, and periodicity of $r$ gives $F_a(\Lambda)$. The product $\det(L_a+\Lambda)F_a(\Lambda)$ is analytic in $\Lambda$, and its $\Lambda^2$ coefficient is extracted from a 32-point trapezoidal Cauchy integral on $|\Lambda|=1/2$. At $a=e^{\ii\pi/4}$, at the isotropic point $a=3^{-1/2}+\ii(2/3)^{1/2}$, and at $a=(13+4\ii)/10$, the result matches $4\pi^2/(1+c_a)^2$, including its phase, to relative precision $2\times10^{-12}$ or better. The precision degrades slightly only at $a=e^{9\ii\pi/20}$, where the potential is steepest.

\subsection{The finite-dimensional identity}

Equation~\eqref{eq:discreteid} is checked with the operators \eqref{eq:discreteops} and the Gram matrix \eqref{eq:GN}, solving the discrete generalized problem on the bilinear complement of $\psi_{a,N}$ and discarding the two near-zero eigenvalues. For $N\in\{65,129,257\}$ and $a\in\{e^{\ii\pi/4},e^{0.45\ii\pi},e\}$, the ratio of eigenvalue products matches the right-hand side to relative accuracy $2\times10^{-8}$. At $N=65$ and $a=e^{0.45\ii\pi}$, where the spectrum is under-resolved, both sides equal $4.0589056811+2.8108522828\,\ii$, far from the continuum value $4/(1+c_a)^2=2.99101051$. At $N=129$ and $257$ both sides approach the continuum value. If $G_{a,N}$ is replaced by the trapezoidal Gram matrix of the sampled continuum modes \eqref{eq:zeromodes}, the identity fails at finite $N$, although both versions converge to $4/(1+c_a)^2$ as $N\to\infty$.

The continuum limit of Eq.~\eqref{eq:detQ}, $\detp\mathcal G_a/\detp(-\partial_\tau^2)=c_a(3c_a^2-1)/2$ for $3c_a^2\neq1$, is confirmed from the discretized spectrum of $\mathcal G_a$ at $N=1024$, with the eigenvalues above $k=N/4$ approximated by $k^2+\langle\sigma_a'^2\rangle$. At $a=e^{1/2}$ and $a=e^{0.3\ii\pi}$ it holds to at least five digits. At the isotropic point $3c_a^2=1$, $\ker\mathcal G_a=\mathbb C\psi_a$ because $(w_a,w_a)\neq0$, but $(\psi_a,\psi_a)=0$. Then $\mathcal G_av=\psi_a$ is solvable and the zero eigenvalue has a generalized eigenvector, so a determinant that omits all algebraic zero eigenvalues differs from the continued value $c_a(3c_a^2-1)/2=0$, and the two must be distinguished. Neither $K_a$ nor Eq.~\eqref{eq:detK} is affected.

\subsection{Quadratures}

The quadrature of the winding and the action, Eqs.~\eqref{eq:Sa} and \eqref{eq:Ca}, gives $\cC=2\pi$ and $S=-\pi/g^2$ for $\theta/(\pi/2)\le0.999$, and $\cC=-2\pi$ for $\theta/(\pi/2)>1$. At $\theta=\pi/2$, the winding on the rotated contour $\tau\to z\tau$ with $z=1-\ii\epsilon$, including the Jacobian, is $2\pi-2\arctan(\sinh\pi\epsilon)$, which quadrature confirms for small $\epsilon$. The shifted contour $\tau\to\tau-\ii\epsilon$ gives $\cC=0$. For the multiplier-free solutions, quadrature gives $\cC=0$ with winding number $\mp1$.

The functionals $N_\epsilon$ and $B_\epsilon$ of Eqs.~\eqref{eq:pairing} and \eqref{eq:Beps} are computed on the real axis. For $u_1$ the quadrature matches $2\tan(\pi z)/z-2\pi$, with real limit $-2\pi$. For $u_2$ the real part at $\epsilon=10^{-4}$ reproduces $-2\pi(\pi^2-3)/3$. For $\xi_2=-2\ii u_1$ the real parts of $B_\epsilon$ and $N_\epsilon$ are $\pm8\pi$. Finally, the partial product $\prod_{k=2}^{K}k^2/(k^2-1)$ agrees with $2K/(K+1)$, and the zeta-function values of Section~\ref{sec:ptlimit} are verified to thirty digits.

\end{document}